\documentclass[11pt,a4paper]{article}
\usepackage[T1]{fontenc}
\usepackage[utf8]{inputenc}
\usepackage{lmodern}
\usepackage[top=1in,bottom=1in,left=0.85in,right=0.85in]{geometry}
\usepackage{amsmath,amssymb,amsthm,bm}
\usepackage{graphicx}
\usepackage{multirow}
\usepackage{enumerate}
\usepackage[round,authoryear]{natbib}
\usepackage{tikz}
\usetikzlibrary{arrows.meta}
\usepackage[hidelinks]{hyperref}

\graphicspath{{pic/}}
\theoremstyle{plain}
\newtheorem{theorem}{Theorem}
\newtheorem{proposition}[theorem]{Proposition}
\newtheorem{lemma}[theorem]{Lemma}

\theoremstyle{definition}

\allowdisplaybreaks[1]
\hypersetup{
  pdftitle={Dimension-specific numerical integration variance for general orthogonal array-based designs},
  pdfauthor={Xu He}
}

\title{Dimension-specific numerical integration variance for general orthogonal array-based designs}
\author{Xu He\thanks{Address for correspondence: Xu He,
No. 55 Zhongguancun East Road, Beijing, 100190, China.
\href{mailto:hexu@amss.ac.cn}{Email: hexu@amss.ac.cn}.
ORCID: \href{https://orcid.org/0000-0002-3187-7046}{0000-0002-3187-7046}.}\\[0.5em]
{\small State Key Laboratory of Mathematical Science,}\\
{\small Academy of Mathematics and Systems Science,}\\
{\small Chinese Academy of Sciences, Beijing, China}}
\date{}

\begin{document}
\maketitle
\begin{abstract}
Orthogonal array-based designs are widely used for multivariate numerical
integration, but their stratification properties alone do not fully
characterize their integration performance. We develop a framework for
deriving asymptotic integration variances for general orthogonal
array-based designs, including constructions with coincidence defects.
For smooth integrands, the variance is decomposed into dimension-specific
components, and the convergence rate of each component is obtained for
several classes of designs. These results distinguish design families
with the same strength and yield partial rankings based on their
numerical integration capability. In particular, we show that nested
and independent permutations of strong orthogonal arrays can produce
designs with the same prescribed stratification properties but different
convergence rates. Nested permutations can yield substantially faster
convergence, demonstrating the importance of the randomization rule
in the construction of strong orthogonal array-based designs.
\end{abstract}

\section{Introduction}\label{sec:intro}

Space-filling designs are experimental designs that aim to cover a multidimensional input space using as few uniformly distributed points as possible. 
Such designs support accurate modeling, optimization, and uncertainty quantification of computer simulations and computationally expensive functions. 
For instance, an \(n\)-point design for the input space \([0,1]^d\) is called a Latin hypercube design (LHD)~\citep{McKay:1979} if, when projected onto any univariate margin, each of the \(n\) equally spaced intervals, \([0,1/n), \ldots, [(n-1)/n,1)\), contains exactly one design point. 
From a stratified sampling perspective, it enables simultaneous optimal stratification for each individual input. 
As such, it can uniformly cover a high-dimensional space using a limited number of points. 

An \(n\)-point design for the input space \([0,1]^d\) is said to possess \(l \times m\) stratification if, when projected onto any bivariate margin, for any \(0\leq i <l\) and \(0 \leq j <m\), the rectangle \([i/l, (i+1)/l) \times [j/m, (j+1)/m )\) contains exactly \(n/(lm)\) points. 
We can similarly define univariate and higher-dimensional stratifications as well as stratifications for other rectangular regions. 
By this definition, LHDs possess \( n \) stratification. 
Orthogonal array-based designs (OAD) possess richer multivariate stratification properties than ordinary LHDs. 
For example, based on the Rao-Hamming construction of strength-2 orthogonal arrays, randomized orthogonal array designs (ROAD) possess $n^{1/3} \times n^{1/3}$ stratifications~\citep{Hedayat:Sloane:Stufken:1999}, and orthogonal array-based Latin hypercube designs (OALHD) possess both $n$ and   $n^{1/3} \times n^{1/3}$ stratifications~\citep{Tang:1993}. 
Recently, multiple types of strong orthogonal arrays (SOA) have been proposed, which possess additional stratification properties. 
For instance, based on the Rao-Hamming construction of strength-2 orthogonal arrays, SOA-based designs (SOAD) of strength 2 plus possess additional \(n^{2/3} \times n^{1/3}\) stratifications; 
and SOADs of strength 3 plus possess \(n^{1/2} \times n^{1/4}\) stratification in addition to the $n$ and \(n^{1/4} \times n^{1/4} \times n^{1/4}\) stratifications of OALHDs~\citep{He:2013,He:2014,Zhou:2019}. 

Numerical integration is the most fundamental problem at which a space-filling design should excel. 
Suppose we want to estimate the mean outcome of a computationally expensive black-box function \(f(x)\), \(\mu = \int_{[0,1]^d} f(x) dx\), using the average of \(n\) outputs, \(\hat \mu = \sum_{i=1}^n f(x_i) /n\). 
Define \(f_U\) for any set \(U \subseteq \{1,\ldots,d\}\) in increasing order of \(|U|\) by 
\[ f_U(x) = \int \left\{ f(x) - \sum_{V\subsetneq U} f_V(x) \right\} \prod_{k \notin U} dx_k. \]
Then $f(x)$ can be decomposed into dimension-specific components 
\[ f(x) = \sum_{U \subseteq \{1,\ldots,d\}} f_U(x) ,\]
where \(\mu = f_\emptyset \), 
\( \int f_U(x) \prod_{k \in V} dx_k = 0 \) if \(U \cap V \neq \emptyset\), 
and \( \int f_U(x) f_V(x) dx = 0 \) unless \(U=V\). 
Furthermore, for any nonempty $U$, let \( \sigma_U^2 = \int f_U(x)^2 \prod_{k \in U} dx_k \) denote the variance of \(f_U(x)\) and \( \sigma^2 = \int ( f(x) - \mu )^2 dx \) denote the total variance. 
Then the total variance can be decomposed into dimension-specific variances via 
\[ \sigma^2 = \sum_{\emptyset \subsetneq U \subseteq \{1,\ldots,d\}} \sigma_U^2. \]

It is well known that, with Monte Carlo samples (MC), \(\text{var}(\hat \mu) = n^{-1} \sigma^2\). 
On the other hand, 
\cite{Owen:1994:AOS} showed that using OADs of strength \(t\) that do not have coincidence defect, 
\begin{equation}\label{eqn:fanova}
 \text{var}(\hat\mu) = n^{-1} \sum_{|U|>t} \sigma_U^2 + o(n^{-1}).  
\end{equation}
Compared with the variance for MC, the \(n^{-1} \sum_{1\leq |U|\leq t} \sigma_U^2\) contribution is reduced from order $n^{-1}$ to order $o(n^{-1})$. 
Although the rate remains $n^{-1}$, the effect hierarchy principle~\citep{Wu:book} suggests that the $\sigma^2_U$'s with small $|U|$ are likely to account for most of $\sigma^2$.  
Consequently, in practice we usually find a dramatic reduction in estimation variance when using OADs. 
Although \eqref{eqn:fanova} demonstrates the superiority of higher-strength OADs over lower-strength OADs, it has several limitations. 
First, it is not precise enough to distinguish OADs of the same strength. 
For instance, it does not show the benefit of expanding ROADs to OALHDs. 
Second, it does not apply to OADs having coincidence defect, which constitute a large proportion of OADs. 
Third, it does not apply to SOADs, which intuitively should lead to a further reduction in integration variance.  
Lastly, it does not give the exact rate of convergence if the dimension of the input space does not exceed the strength. 

As many types of advanced OADs and SOADs have been proposed, determining which types of designs are preferable is an important problem. 
To address this problem, 
a projection space-filling criterion~\citep{Shi:2024}, a minimum aberration-type criterion~\citep{Tian:2022}, the stratification pattern enumerator~\citep{Tian:2024}, and the stratified $L_2$-discrepancy~\citep{Tian:2026} have been proposed to rank general orthogonal array-based designs based on their stratification properties. 
Although these four stratification criteria give partial rankings of OADs and SOADs, 
it is still unclear how stratification properties translate into numerical integration accuracy. 
Wrap-around discrepancy (WD) and centered discrepancy (CD) are also commonly used to assess the numerical integration performance of space-filling designs. 
The key theoretical result is that the absolute integration error is bounded above by the product of the discrepancy of the design and the total variability of the function. 
However, since this is only an upper bound, a design with lower discrepancy is not necessarily better than one with higher discrepancy, and discrepancy measures are primarily used to score an individual design rather than a family of designs.

In this paper, we propose a new framework for quantifying the numerical integration performance of OADs and SOADs, 
showing how stratification, coincidence defects, and randomization jointly determine integration variance.
First, we show that the integration variance can be decomposed into dimension-specific components, each of which depends on $f(\cdot)$ only through the corresponding $f_U(\cdot)$. 
Second, we provide the exact convergence rate of each component.
We then obtain dimension-specific variance formulas for various OADs and SOADs, including those with coincidence defects, which overcome the four limitations of \eqref{eqn:fanova}. 
By comparing these formulas, we obtain new rankings of types of designs, which are more accurate and useful than the four stratification criteria and the wrap-around discrepancy for the purpose of numerical integration.  
Importantly, we find that SOADs based on nested permutations lead to dramatically faster convergence rates than those based on independent permutations or no permutations, a phenomenon that has not previously been discovered. 
We therefore recommend the use of nested permutations for SOADs. 
Also surprisingly, SOADs of strength 2 plus have the $n^{-2/3}$ rate for components with $p\geq 3$, which is even slower than the $n^{-1}$ rate for Monte Carlo sampling. 
This is the only case we find in which \eqref{eqn:fanova} does not apply due to strong coincidence defect. 

The rest of the paper is organized as follows. 
Section~\ref{sec:review} reviews the definitions and constructions of OADs and SOAs.
Section~\ref{sec:inte} specifies the two permutation rules and presents dimension-specific integration variance formulas. 
Section~\ref{sec:ranking} uses these formulas to rank designs. 
Section~\ref{sec:conclusion} concludes with a discussion of the limitations of our work.

\section{OADs and SOAs} \label{sec:review}


In this section, we review the definitions and constructions of OADs and SOAs. 
For $U \subseteq \{1,\ldots,d\}$ and a matrix $X$, let $X_U$ denote its submatrix consisting of the $|U|$ columns whose indices are in $U$. 
Let $\eta_{i,U}$ denote the number of rows in $X_U$ that are identical to the $i$th row of $X_U$, excluding the $i$th row itself. 
An orthogonal array (OA) with $n$ runs, $d$ factors, $s$ levels, and strength $t$, denoted by \text{OA}$(n,d,s,t)$, is an $n \times d$ matrix $X$ with symbols $0,\ldots,s-1$ such that $\eta_{i,U} = n/s^{|U|}-1$ for any $i = 1,\ldots,n$ and $|U| \leq t$. 

The definition of OA does not specify the $\eta_{i,U}$'s for $|U|>t$. 
Let \[ \bar\eta_p(X) = \sum_{U \subseteq \{1,\ldots,d\}, \, |U|=p} \sum_{i=1}^n \eta_{i,U} /n \left(\frac{d!}{p!(d-p)!}\right)^{-1} \] denote the average number of coincident rows in $p$-dimensional subarrays of $X$. 
An OA $X$ is said to have $p$-dimensional coincidence defect if $\bar\eta_{p}(X)>0$, i.e., $X_U$ has identical rows for at least one $U$ with $|U|=p$.   
This is possible when $n>s^t$ and $p>t$. 
Popular OAs with coincidence defects include the \text{OA}$(s^3, s^2+s+1, s, 2)$'s from the Rao-Hamming construction and the \text{OA}$(s^4, s^2+1, s, 3)$'s from the ovoid construction. 
We will see in Section~\ref{sec:inte} that the numerical integration variance of $X$-based designs is related to their $\bar\eta_{p}(X)$'s. 

A LHD with $n$ runs is obtained by 
\[ D_{i,k} = \pi_k(i-1)/n + \epsilon_{i,k}/n \]
for $i = 1,\ldots,n$ and $k=1,\ldots,d$, where the $\pi_k(\cdot)$'s are independently and uniformly generated permutations on $\{0,\ldots,n-1\}$, and the $\epsilon_{i,k}$'s are random numbers independently generated from the uniform distribution in $[0,1)$. 
Based on an \text{OA}$(n,d,s,t)$, a randomized orthogonal array design (ROAD) $D$ is obtained by 
\[ D_{i,k} = \pi_k(x_{i,k})/s + \epsilon_{i,k}/s \]
for $i = 1,\ldots,n$ and $k=1,\ldots,d$ followed by random shuffling of the rows and columns of $D$, 
where $D_{i,k}$ denotes the $(i,k)$-th entry of $D$, $x_{i,k}$ denotes the $(i,k)$-th entry of the orthogonal array, the $\pi_k(\cdot)$'s are independently and uniformly generated permutations on $\{0,\ldots,s-1\}$, and the $\epsilon_{i,k}$'s are random numbers independently generated from the uniform distribution in $[0,1)$. 
An orthogonal array-based Latin hypercube design (OALHD) $D$ is obtained by 
\[ D_{i,k} = \pi_k(x_{i,k})/s + \psi_{i,k}/n + \epsilon_{i,k}/n \]
for $i = 1,\ldots,n$ and $k=1,\ldots,d$ followed by random shuffling of the rows and columns of $D$,  
where the $\pi_k(\cdot)$'s are independently and uniformly generated permutations on $\{0,\ldots,s-1\}$, for each $k=1,\ldots,d$ and $j=0,\ldots,s-1$, the $n/s$ $\psi_{i,k}$'s satisfying $x_{i,k} = j$ are independently and uniformly generated permutations on $\{0,\ldots,n/s-1\}$, and the $\epsilon_{i,k}$'s are random numbers independently generated from the uniform distribution in $[0,1)$. 
Compared with OADs, OALHDs possess additional one-dimensional $n$ stratification. 
Because OADs and OALHDs have randomly shuffled symbols, columns, and rows, each row $D_i$ is uniformly distributed in $[0,1]^d$, making $\hat\mu$ an unbiased estimator of $\mu$, and each entry $D_{i,k}$ is independent of the random vector \( (D_{j,l}:1\le j\le n,\ l\ne k) \), a property we will use in Section~\ref{sec:inte}. 

Based on an \text{OA}$(s^3, s^2+s+1, s, 2)$ from the Rao-Hamming construction with $s>2$, \cite{He:2018} proposed strong orthogonal arrays of strength 2 plus (SOA2), which are $s^3 \times (2s)$ arrays with symbols $\{0,\ldots,s^2-1\}$ that possess $s^2 \times s$ stratification. 
Such arrays can be obtained by $\bar X = Xs + \tilde X$, 
where $X$ and $\tilde X$ are $s^3 \times (2s)$ arrays with symbols $\{0,\ldots,s-1\}$ constructed as follows. 
Let $\mathbb F_s$ denote the finite field of $s$ elements, and $\text{PG}(2,s)$ denote the set consisting of nonzero elements of $\mathbb F_s^3$ whose first nonzero element is 1. 
For $\textbf{a} = (a_1,\ldots,a_p) \in \mathbb{F}_s^p$, let $L(\textbf{a})$ be the column vector of length $s^p$ whose $(1+\sum_{t=1}^p z_t s^{t-1})$-th entry is $\sum_{t=1}^p z_t a_t$ for $0\leq z_1,\ldots,z_p\leq s-1$ using arithmetic in the finite field. 
Then the columns of $X$ from the Rao-Hamming construction are $L(\textbf{a})$'s with $\textbf{a} \in \text{PG}(2,s)$. 
From the construction, the columns of $X$ for the SOA2 consist of $L(\textbf{a})$'s with $\textbf{a} \in \text{PG}(2,s)$ such that $\textbf{a}$ can be expressed as either $(0,1,s-1)$, or $(1,z,s-1)$ with $0\leq z<s-1$, or $(1,s-1,z)$ with $0\leq z\leq s-1$, which form a subset of those from the Rao--Hamming construction. 
The corresponding columns of $\tilde X$ are $L(0,1,0)$, $L(1,0,0)$, $(s-2)$ copies of $L(0,0,1)$, $L(1,0,0)$, $(s-2)$ copies of $L(0,1,0)$, and $L(1,0,0)$, respectively. 
Compared to \text{OA}$(s^3, s^2+s+1, s, 2)$, SOA2 achieves additional $s^2 \times s$ stratification at the cost of fewer columns.  

Based on an \text{OA}$(s^4, s^2+1, s, 3)$ from the ovoid construction, \cite{He:2013,He:2014} proposed strong orthogonal arrays of strength 3 plus (SOA3), which are $s^4 \times s^2$ arrays with symbols $\{0,\ldots,s^3-1\}$ that possess $s^3$, $s^2 \times s$, and $s \times s \times s$ stratifications. Its $(i,k)$-th element can be obtained by 
\[ \bar x_{i,k} = x_{i,k} s^2 + x_{i,s^2+1} s + x_{i,\tilde k}, \]
where $\tilde k = k+1$ if $k<s^2$ and $\tilde k = 1$ if $k=s^2$. 
The columns of $X$ are $L(\textbf{a})$'s with $\textbf{a} \in \text{PG}(3,s)$ such that $a_2 a_3+a_4^2+z a_4 a_1+a_1^2=0$, where $z \in \mathbb F_s$ is chosen so that $a_4^2+z a_4+1=0$ has no root in $\mathbb F_s$. 
Compared to \text{OA}$(s^4, s^2+1, s, 3)$, SOA3 achieves additional $s^2 \times s$ stratification at the cost of having one fewer column. 

%
%
%

\section{Integration variance of OADs and SOADs}\label{sec:inte}


\subsection{Construction of SOADs with two permutation rules}\label{sec:SOAD}

Before presenting the framework for quantifying the numerical integration performance of LHDs, OADs, and SOADs, 
we first give two permutation rules, namely, the nested permutation rule (NP) and the independent permutation rule (IP), to obtain SOADs in $[0,1]^d$. 

Using nested permutations, the SOAD based on the Rao-Hamming \text{OA}$(s^3,s^2+s+1,s,2)$ (SOA2NPD) can be constructed via
\[ D_{i,k} = \pi_k(x_{i,k})/s + \tilde \pi_{x_{i,k},k}(\tilde x_{i,k})/s^2 + \psi_{i,k}/n + \epsilon_{i,k}/n \]
for $i = 1,\ldots,n$ and $k=1,\ldots,d$ followed by random shuffling of the rows and columns of $D$,  
where $n=s^3$, $d=2s$, 
$x_{i,k}$ and $\tilde x_{i,k}$ are the $(i,k)$-th entries of $X$ and $\tilde X$, respectively,  
the $\pi_k(\cdot)$'s and the $\tilde \pi_{x_{i,k},k}(\cdot)$'s are independently and uniformly generated permutations on $\{0,\ldots,s-1\}$, for each $k=1,\ldots,d$ and $j_1,j_2=0,\ldots,s-1$, the $s$ $\psi_{i,k}$'s satisfying $x_{i,k} = j_1$ and $\tilde x_{i,k} = j_2$ are independently and uniformly generated permutations on $\{0,\ldots,s-1\}$, 
and the $\epsilon_{i,k}$'s are random numbers independently generated from the uniform distribution in $[0,1)$. 
Using independent permutations, a SOA2IPD is obtained via
\[ D_{i,k} = \pi_k(x_{i,k})/s + \tilde \pi_k(\tilde x_{i,k})/s^2 + \psi_{i,k}/n + \epsilon_{i,k}/n \]
for $i = 1,\ldots,n$ and $k=1,\ldots,d$ followed by random shuffling of the rows and columns of $D$,  
where the $\pi_k(\cdot)$'s and the $\tilde \pi_k(\cdot)$'s are independently and uniformly generated permutations on $\{0,\ldots,s-1\}$, for each $k=1,\ldots,d$ and $j=0,\ldots,s^2-1$, the $s$ $\psi_{i,k}$'s satisfying $x_{i,k} s + \tilde x_{i,k} = j$ are independently and uniformly generated permutations on $\{0,\ldots,s-1\}$, 
and the $\epsilon_{i,k}$'s are random numbers independently generated from the uniform distribution in $[0,1)$. 

Since $X$ for SOA2D is a subarray of $2s$ columns of the Rao--Hamming array, we define the average number of coincident rows among the $2s$ columns, 
\[ \tilde\eta_p(X) = \sum_{U \subseteq \{1,\ldots,2s\}, \, |U|=p} \sum_{i=1}^n \eta_{i,U} /n \left( \frac{(2s)!}{p!(2s-p)!} \right)^{-1}. \] 
Let $\omega_{i,U}$ denote the number of rows in $\tilde X_U$ that are identical to the $i$th row of $\tilde X_U$, excluding the $i$th row itself, 
and let \[ \bar\omega_p = \sum_{U \subseteq \{1,\ldots,d\}, \, |U|=p} \sum_{i=1}^n \omega_{i,U} /n \left( \frac{d!}{p!(d-p)!} \right)^{-1} \] denote the average number of coincident rows in $p$-dimensional subarrays of $\tilde X$. 
We will use $\tilde\eta_p(X)$ and $\bar \omega_2$ to derive variance formulas of SOA2Ds. 

Using nested permutations, the SOAD based on the ovoid \text{OA}$(s^4,s^2+1,s,3)$ (SOA3NPD) can be constructed via
\[ D_{i,k} = \pi_k(x_{i,k})/s + \tilde \pi_{x_{i,k},k}(x_{i,s^2+1})/s^2 + \bar \pi_{x_{i,k},x_{i,s^2+1},k}(x_{i,\tilde k})/s^3 + \psi_{i,k}/n + \epsilon_{i,k}/n \]
for $i = 1,\ldots,n$ and $k=1,\ldots,s^2$ followed by random shuffling of the rows and columns of $D$,  
where $\tilde k = k+1$ if $k<s^2$ and $\tilde k = 1$ if $k=s^2$, the $\pi_k(\cdot)$'s, the $\tilde \pi_{x_{i,k},k}(\cdot)$'s, and the $\bar \pi_{x_{i,k},x_{i,s^2+1},k}(\cdot)$'s are independently and uniformly generated permutations on $\{0,\ldots,s-1\}$, 
for each $k=1,\ldots,s^2$ and $j_1,j_2,j_3=0,\ldots,s-1$, the $s$ $\psi_{i,k}$'s satisfying $x_{i,k} = j_1$, $x_{i,s^2+1} = j_2$, and $x_{i,\tilde k} = j_3$ are independently and uniformly generated permutations on $\{0,\ldots,s-1\}$, 
and the $\epsilon_{i,k}$'s are random numbers independently generated from the uniform distribution in $[0,1)$. 
Using independent permutations, a SOAD of strength 3+ (SOA3IPD) $D$ is obtained by 
\[ D_{i,k} = \pi_k(x_{i,k})/s + \tilde \pi_k(x_{i,s^2+1})/s^2 + \bar \pi_k(x_{i,\tilde k})/s^3 + \psi_{i,k}/n + \epsilon_{i,k}/n \]
for $i = 1,\ldots,n$ and $k=1,\ldots,s^2$ followed by random shuffling of the rows and columns of $D$,  
where $\tilde k = k+1$ if $k<s^2$ and $\tilde k = 1$ if $k=s^2$, the $\pi_k(\cdot)$'s, the $\tilde \pi_k(\cdot)$'s, and the $\bar \pi_k(\cdot)$'s are independently and uniformly generated permutations on $\{0,\ldots,s-1\}$, 
for each $k=1,\ldots,s^2$ and $j=0,\ldots,s^3-1$, the $s$ $\psi_{i,k}$'s satisfying $x_{i,k} s^2 + x_{i,s^2+1} s + x_{i,\tilde k} = j$ are independently and uniformly generated permutations on $\{0,\ldots,s-1\}$, 
and the $\epsilon_{i,k}$'s are random numbers independently generated from the uniform distribution in $[0,1)$.  

Since the $(s^2+1)$th column of $X$ is special in the construction of SOA3D, we define two average numbers of coincident rows for projections that include and exclude the $(s^2+1)$th column, 
\[ \tilde\eta_p(X) = \sum_{U \subseteq \{1,\ldots,s^2+1\}, \, |U|=p, \, s^2+1 \in U} \sum_{i=1}^n \eta_{i,U} /n \left( \frac{(s^2)!}{(p-1)!(s^2-p+1)!} \right)^{-1}, \] 
\[ \hat\eta_p(X) = \sum_{U \subseteq \{1,\ldots,s^2\}, \, |U|=p} \sum_{i=1}^n \eta_{i,U} /n \left( \frac{(s^2)!}{p!(s^2-p)!} \right)^{-1}. \] 

To our knowledge, little attention has been paid to the permutation rule, and no previous result indicates which permutation rule should be adopted.  
In particular, in \cite{He:2013,He:2014} and \cite{He:2018}, which propose the constructions of SOA2 and SOA3, the choice of permutation rule is not addressed. 
The only explicit specification we find is in \cite{Ai:2016}, in which IP is used to generate SOA3Ds. 
Indeed, under both rules, the SOADs have the same stratification properties: SOA2Ds have $n$ and $s^2 \times s$ stratifications while SOA3Ds have $n$, $s^2 \times s$, and $s \times s \times s$ stratifications. 
Furthermore, rows from both designs are uniformly distributed in $[0,1]^d$, and each entry $D_{i,k}$ is independent of the random vector \( (D_{j,l}:1\le j\le n,\ l\ne k) \). 
These stratification and marginal distribution properties do not distinguish the two permutation rules.
However, we will see in Theorems~\ref{thm:var:SOAD:RH}--\ref{thm:var:SOAD:ovoid},~\ref{thm:var:SOAD:RH:IP}--\ref{thm:var:SOAD:ovoid:IP} that independent permutations result in much poorer designs in terms of numerical integration accuracy. 

%
%
%
%

\subsection{A general formula for integration variance}\label{sec:var:general}

Our theory is based on a new decomposition of the integration variance. 
For any nonempty \(U \subseteq \{1,\ldots,d\}\), let \(\rho_U =  E ( \sum_{i=1}^n \sum_{j=1}^n f_U(D_i) f_U(D_j) /n^2 )\) 
and \(\bar \rho_p = \sum_{|U|=p} \rho_U\). 
Proposition~\ref{prop:decom} below shows that \(\hat\mu\) is unbiased and its variance can be decomposed into components with different \(p\). 

\begin{proposition}\label{prop:decom}
Suppose \(\hat\mu\) is obtained from a space-filling design whose entries are $D_{i,k}$'s, each row marginally follows the uniform distribution on \([0,1]^d\), each entry $D_{i,k}$ is independent of the random vector \( (D_{j,l}:1\le j\le n,\ l\ne k) \), 
and \(f\) is square-integrable on \([0,1]^d\). 
Then
\[ E \hat\mu = \mu, \quad \text{var}(\hat\mu) = \sum_{|U|>0} \rho_U = \sum_{p > 0} \bar \rho_p .\]  
\end{proposition}

All proofs are deferred to Appendix~\ref{app:proofs}. 
Proposition~\ref{prop:decom} applies to all LHDs, OADs, and SOADs introduced. 
By Proposition~\ref{prop:decom}, to compare 
different space-filling designs, it suffices to compare their associated \(\bar \rho_p\)'s. 
We find that \(\rho_U\) is sometimes related to \(\sigma^2_U\), \(\tau^2_U\), and $\gamma^2_U\) defined below. 
Assuming \(s_1,\ldots,s_d\) are integers dividing \(n\) and \(s_k = 1\) for \(k \notin U\), let 
\[ \tilde \sigma_{U,s_1,\ldots,s_d}^2 = \prod_{k=1}^d s_k  \int_{[0,1]^d} \int_{\lfloor x_k s_k \rfloor = \lfloor y_k s_k \rfloor \text{ for } k=1,\ldots,d, \, s_k \neq \infty} f_U(x) f_U(y) dy dx. \]
When $U = \{1,\ldots,|U|\}$, write $\tilde \sigma_{U,s_1,\ldots,s_d}^2$ as $\tilde \sigma_{U,s_1,\ldots,s_{|U|}}^2$. 
For \(k,l \in U\), let 
\[ \tau^2_{U,k} =  \int_{[0,1]^{|U|}} f_{U,k}^{\prime} (x)^2 dx /12 \geq 0, 
\quad \tau^2_U = \sum_{k \in U} \tau_{U,k}^2, \quad \bar \tau^2_p = \sum_{|U|=p} \tau^2_U,\]
\[ \gamma^2_{U,k,l} = \int_{[0,1]^{|U|}} f_{U,k,l}^{\prime\prime}(x)^2 dx /144,
\quad \gamma^2_U = \sum_{k,l\in U, k<l} \gamma^2_{U,k,l}, \quad \bar \gamma^2_p = \sum_{|U|=p} \gamma^2_U . \]
Let \(\bar \sigma^2_p = \sum_{|U|=p} \sigma^2_U\). 
Lemma~\ref{lem:tilde:4} below shows that \( \tilde \sigma_{U,s_1,\ldots,s_d}^2 \) is slightly smaller than \( \sigma_U^2 \);
the larger the \(s_k\)'s, the closer \( \tilde \sigma_{U,s_1,\ldots,s_d}^2 \) is to \( \sigma_U^2 \); 
\(\sigma_{U}^2\) can be regarded as \(\tilde \sigma_{U,s_1,\ldots,s_d}^2\) with the \(s_k\)'s with $k \in U$ tending to infinity. 


\begin{lemma}\label{lem:tilde:4}
Assume the fourth derivatives of \(f(\cdot)\) are bounded. 
Then 
\begin{eqnarray*}
 \tilde \sigma_{U,s_1,\ldots,s_d}^2 
&=& \sigma_U^2  - \sum_{k \in U} s_k^{-2} \tau^2_{U,k}
+ O\left( \left(\min_{k \in U}s_k\right)^{-4}\right) \\
&=& \sigma_U^2  - \sum_{k \in U} s_k^{-2} \tau^2_{U,k}
+\sum_{k\in U}s_k^{-4}
 \left\{ \frac1{180}\int (f_{U,k,k}^{\prime\prime})^2 +\frac1{360}\int f_{U,k}^\prime f_{U,k,k,k}^{\prime\prime\prime} \right\} \\
&& \quad  + \sum_{k,l \in U, k<l} s_k^{-2} s_l^{-2} \gamma^2_{U,k,l} +o\left( \left(\min_{k \in U}s_k\right)^{-4}\right) 
\end{eqnarray*}
when $s_k > 1$ for all $k \in U$ and $\tilde \sigma_{U,s_1,\ldots,s_d}^2 = 0$ otherwise. 
\end{lemma}


Suppose a design $D$ has permutation levels $m_1,\ldots,m_g$. 
For a LHD, $g=1$ and $m_1=n$. 
For an OAD, $g=1$ and $m_1=s$. 
For an OALHD, $g=2$, $m_1=s$, and $m_2=n$. 
For a SOA2D, $g=3$ and $m_z = s^z$. 
For a SOA3D, $g=4$ and $m_z = s^z$. 
Let $m_0=1$, $m_{g+1} = +\infty$, 
and $\tilde D$ denote the design before the columns are randomly shuffled. 
For $\bm{z} = (z_1,\ldots,z_d)$ such that $0 \leq z_k \leq g$ for $k \in U$ and $z_k=0$ for $k \notin U$, 
let $\tilde c_U(z_1,\ldots,z_d)$ denote the number of row pairs $(i,j)$ of $\tilde D_U$, $i\neq j$, 
such that 
\( ( \lfloor \tilde D_{i,k} m_{z_k} \rfloor = \lfloor \tilde D_{j,k} m_{z_k} \rfloor, \lfloor \tilde D_{i,k} m_{z_k+1} \rfloor \neq \lfloor \tilde D_{j,k} m_{z_k+1} \rfloor ) \) 
for any $k \in U$ such that $z_k \neq g$
and \( \lfloor \tilde D_{i,k} m_{z_k} \rfloor = \lfloor \tilde D_{j,k} m_{z_k} \rfloor \)
for any $k \in U$ such that $z_k = g$. 
Let $a_r(\bm{z})$ be the number of $z_k$'s with $k\in U$ that are $r$, $a_0 = p - \sum_{r=1}^g a_r$, and $\bm{a}(\bm{z}) = (a_1,\ldots,a_g)$. 
Let $c_p(\bm{a})$ denote the average of $\tilde c_U(z_1,\ldots,z_d)$ with $|U|=p$ and exactly $a_r$ values of $z_k$ with $k \in U$ equal to $r$ for $r=1,\ldots,g$. 
Then $c_p(\bm{a})$ gives the average number of row pairs $(i,j)$ of $D_U$ for any $U$ 
such that $|U|=p$ and
\( ( \lfloor D_{i,k} m_{z_k} \rfloor = \lfloor D_{j,k} m_{z_k} \rfloor, \lfloor D_{i,k} m_{z_k+1} \rfloor \neq \lfloor D_{j,k} m_{z_k+1} \rfloor ) \) holds for $a_r$ values of $k$ in $U$. 
Lemma~\ref{lem:inte} below gives the general formula for $\rho_U$ based on $c_p(\cdot)$. 

\begin{lemma}\label{lem:inte}
Suppose $D$ is a LHD, ROAD, OALHD, SOA2NPD, or SOA3NPD. 
Then  
\[ \rho_U = \sigma^2_U/n + 
\sum_{0 \leq z_k \leq g \text{ for } k \in U, \text{ } z_k = 0 \text{ for } k \notin U} c_p(\bm{a}) 
\prod_{r=0}^g (m_{r}^{-1} - m_{r+1}^{-1})^{-a_r} \]
\[ \sum_{y_k \in \{0,1\}, \text{ } y_k = 0 \text{ for } k \notin U \text{ or } z_k=g} (-1)^{\sum_{k \in U} y_k} \left( \prod_{k \in U} m_{z_k+y_k} \right)^{-1} \tilde \sigma^2_{U,m_{z_1+y_1},\ldots,m_{z_d+y_d}} /n^2. \]  
\end{lemma}

Using Lemma~\ref{lem:inte}, we can obtain the $\bar \rho_p$'s and $\text{var}(\hat\mu)$ for LHDs, OADs, and SOADs with nested permutations in three steps. 
First, compute the $\tilde c_U(\bm{z})$'s and $c_p(\bm{a})$'s from the construction rule or empirical inspection. 
Second, compute the $\rho_U$'s and $\bar \rho_p$'s using Lemma~\ref{lem:inte}. 
Third, substitute the formula for the $\tilde \sigma^2_{U,\bm{s}}$'s given in Lemma~\ref{lem:tilde:4}. 

\subsection{Integration variance for OADs and SOADs with nested permutations}\label{sec:var}

In this subsection, we apply Proposition~\ref{prop:decom} and Lemmas~\ref{lem:tilde:4}--\ref{lem:inte} to obtain integration variance formulas for LHDs, OADs, and SOADs with nested permutations. 
First, Theorems~\ref{thm:var:LH}--\ref{thm:var:OALH:nc} give the variance formulas for LHDs and OADs when the OA is free of coincidence defect. 
Such OAs include \text{OA}$(s^t,s+1,s,t)$ from Bush's construction and \text{OA}$(2s^t,2s,s,2)$ from Bose-Bush's construction after removing one column~\citep{Owen:1994:AOS}. 
Throughout this section, we assume the fourth derivatives of \(f(\cdot)\) are bounded, the number of dimensions $d$ for the experimental design $D$ increases as $n$ goes to infinity while the $f(\cdot)$ and its number of inputs, $\hat d$, are fixed, and $d \geq \hat d$. 
When $d > \hat d$, we assume the first $\hat d$ columns of $D$, which have been randomly shuffled, are used. 

\begin{theorem}\label{thm:var:LH}
Suppose $D$ is a LHD of \(n\) runs. 
Then as $n$ goes to infinity, 
\(\bar \rho_1 = n^{-3} \bar \tau^2_1 + O(n^{-5})\), 
\(\bar \rho_p = n^{-1} \bar \sigma^2_p + O(n^{-p})\) for \(p \geq 2\), 
and 
\[ \text{var}(\hat\mu)  
= n^{-3} \bar \tau^2_1 + n^{-1} \sum_{p\geq 2} \bar \sigma^2_p + O(n^{-2}). \]
\end{theorem}

\begin{theorem}\label{thm:var:OA:nc}
Suppose $D$ is a ROAD from \text{OA}$(n,d,s,t)$ without coincidence defect and $t\geq 2$.  
Then as $n$ goes to infinity while $\lambda = n/s^t$ is fixed, 
\(\bar \rho_p = s^{-2} n^{-1} \bar \tau^2_p + O(s^{-4}n^{-1})\) for \(p \leq t\), 
\(\bar \rho_p = n^{-1} \bar \sigma^2_p + O(s^{-1}n^{-1}) \) for \(p > t\), 
and 
\[ \text{var}(\hat\mu)  
= s^{-2} n^{-1} \sum_{1 \leq p \leq t} \bar \tau^2_p + n^{-1} \sum_{p>t} \bar \sigma^2_p + O(s^{-1}n^{-1}). \]
\end{theorem}

\begin{theorem}\label{thm:var:OALH:nc}
Suppose $D$ is an OALHD from \text{OA}$(n,d,s,t)$ without coincidence defect and $t\geq 2$.  
Then as $n$ goes to infinity while $\lambda = n/s^t$ is fixed, 
\(\bar \rho_1 = n^{-3} \bar \tau^2_1 + O(n^{-5})\), 
\(\bar \rho_p = s^{-2} n^{-1} \bar \tau^2_p + O(s^{-3}n^{-1})\) for \(1 < p \leq t\), 
\(\bar \rho_p = n^{-1} \bar \sigma^2_p + O(s^{-1}n^{-1}) \) for \(p > t\), 
and 
\[ \text{var}(\hat\mu)  
= n^{-3} \bar \tau^2_1 + s^{-2} n^{-1} \sum_{2 \leq p \leq t} \bar \tau^2_p + n^{-1} \sum_{p>t} \bar \sigma^2_p + O(s^{-1}n^{-1}). \]
\end{theorem}

Lemma~\ref{lem:inte} can also be used to derive variance formulas for OADs whose OA has coincidence defect. 
Here we focus on \text{OA}$(n,d,s,t)$ with $n=s^{t+1}$. 
Theorems~\ref{thm:var:OA:wc}--\ref{thm:var:OALH:wc} below give variance formulas for such OADs based on assumptions on the $\bar \eta_p$'s. 
Lemmas~\ref{lem:eta:RH}--\ref{lem:eta:ovoid} show that these assumptions are fulfilled for \text{OA}$(s^3,s^2+s+1,s,2)$ from the Rao-Hamming construction and \text{OA}$(s^4, s^2+1, s, 3)$ from the ovoid construction. 
Finally, we give variance formulas for SOA2NPD and SOA3NPD in Theorems~\ref{thm:var:SOAD:RH}--\ref{thm:var:SOAD:ovoid}. 

\begin{theorem}\label{thm:var:OA:wc}
Suppose $D$ is a ROAD from \text{OA}$(n,d,s,t)$ with $n=s^{t+1}$, $t\geq 2$, $\bar \eta_{t+1}(X) = 1 +o(1)$, and $\bar \eta_{t+2}(X) = o(1)$. 
Then as $n$ goes to infinity, 
\(\bar \rho_p = s^{-2} n^{-1} \bar \tau^2_p + O(s^{-3}n^{-1})\) for \(p \leq t\), 
\(\bar \rho_p = n^{-1} \bar \sigma^2_p + o(n^{-1}) \) for \(p \geq t+1\), 
and 
\[ \text{var}(\hat\mu)  
= s^{-2} n^{-1} \sum_{1 \leq p \leq t} \bar \tau^2_p + n^{-1} \sum_{p>t} \bar \sigma^2_p + o(n^{-1}). \]
\end{theorem}

\begin{theorem}\label{thm:var:OALH:wc}
Suppose $D$ is an OALHD from \text{OA}$(n,d,s,t)$, $n=s^{t+1}$, $t\geq 2$, $\bar \eta_{t+1}(X) = 1 +o(1)$, and $\bar \eta_{t+2}(X) = o(1)$. 
Then as $n$ goes to infinity, 
\(\bar \rho_1 = n^{-3} \bar \tau^2_1 + O(n^{-5})\), 
\(\bar \rho_p = s^{-2} n^{-1} \bar \tau^2_p + O(s^{-3}n^{-1})\) for \(2 \leq p \leq t\), 
\(\bar \rho_p = n^{-1} \bar \sigma^2_p + o(n^{-1}) \) for \(p \geq t+1\), 
and 
\[ \text{var}(\hat\mu)  
= n^{-3} \bar \tau^2_1 + s^{-2} n^{-1} \sum_{2 \leq p \leq t} \bar \tau^2_p + n^{-1} \sum_{p>t} \bar \sigma^2_p + o(n^{-1}). \]
\end{theorem}

\begin{lemma}\label{lem:eta:RH}
Let $X$ be the \text{OA}$(s^3,s^2+s+1,s,2)$ from the Rao--Hamming construction. Then
\( \bar\eta_3(X)=1+O(s^{-1}) \), \( \bar\eta_4(X)=O(s^{-1}) \), and \( \tilde\eta_p(X) = 2^{1-p} s + O(1) \)
for $p\geq 3$. 
\end{lemma}

\begin{lemma}\label{lem:eta:ovoid}
Let $X$ be the \text{OA}$(s^4,s^2+1,s,3)$ from the ovoid construction. Then
\( \bar\eta_4(X)=\widehat\eta_4(X)=\widetilde\eta_4(X)=1+O(s^{-1}) \) 
and \( \bar\eta_5(X)=\widehat\eta_5(X)=\widetilde\eta_5(X)
=O(s^{-1}) \).
\end{lemma}


\begin{theorem}\label{thm:var:SOAD:RH}
Suppose $D$ is a SOA2NPD.  
Then as $n$ goes to infinity,  
\( \bar \rho_1 = n^{-3} \bar \tau^2_1 + O(n^{-5}) \),  
\( \bar \rho_2 = n^{-7/3} ( \bar \tau^2_2 + \bar \gamma^2_2 ) + o(n^{-7/3}) \), 
\( \bar \rho_p = n^{-2/3} 2^{1-p} \bar \sigma^2_p + O(n^{-1}) \) for \(p \geq 3\), 
and 
\[ \text{var}(\hat\mu) = n^{-3} \bar \tau^2_1 + n^{-7/3} (\bar \tau^2_2+\bar \gamma^2_2) + n^{-2/3} \sum_{p \geq 3} 2^{1-p} \bar \sigma^2_p + O(n^{-1}) .
\]
\end{theorem}

\begin{theorem}\label{thm:var:SOAD:ovoid}
Suppose $D$ is a SOA3NPD.
Then as $n$ goes to infinity,  
\( \bar \rho_1 = n^{-3} \bar \tau^2_1 + O(n^{-5}) \),  
\( \bar \rho_2 = n^{-7/4} \bar \gamma^2_2 + o(n^{-7/4}) \), 
\( \bar \rho_3 = n^{-3/2}\bar \tau^2_3+O(n^{-7/4}) \), 
\( \bar \rho_p = n^{-1} \bar \sigma^2_p + O(n^{-5/4}) \) for \(p \geq 4\), 
and 
\[ \text{var}(\hat\mu) = n^{-3} \bar \tau^2_1 + n^{-7/4} \bar \gamma^2_2 + n^{-3/2} \bar \tau^2_3 + n^{-1} \sum_{p \geq 4} \bar \sigma^2_p + O(n^{-5/4}) .
\]
\end{theorem}

\subsection{Integration variance for SOADs with independent permutations}\label{sec:var:IP}

Unfortunately, Lemma~\ref{lem:inte} does not apply to SOA2IPD or SOA3IPD. 
This is because Lemma~\ref{lem:inte} utilizes the property that the $(i,k)$-th and $(j,k)$-th entries of $D$, $(D_{i,k},D_{j,k})$, follow the uniform distribution in the region $[0,1)^2 \setminus \cup_{i=0}^{s-1} [i/s,(i+1)/s)^2$ given that $\lfloor D_{i,k} s \rfloor \neq \lfloor D_{j,k} s \rfloor$, which is not valid for SOA2IPD or SOA3IPD. 
Nevertheless, Theorems~\ref{thm:var:SOAD:RH:IP} and~\ref{thm:var:SOAD:ovoid:IP} give the integration variance for SOA2IPD and SOA3IPD, respectively, using more complex derivations. 
They involve the quantities 
\[ \delta_U = \sum_{\textbf{z} \in \{0,1\}^{|U|}} (-1)^{\sum_{k\in U} z_k} f_U(\textbf{z})  /12^{|U|/2}, \quad \bar\delta_p^2 = \sum_{|U|=p} \delta_U^2, \]
\[ \kappa_{U,k}^2 = \int \left\{ f^\prime_{U,k}(x) - \int_0^1 f^\prime_{U,k}(x) dx_k \right\}^2dx /12, 
\quad \kappa_U^2 = \sum_{k\in U} \kappa_{U,k}^2, \quad \bar\kappa_p^2 = \sum_{|U|=p} \kappa_U^2. \]
Besides Lemmas~\ref{lem:eta:RH}--\ref{lem:eta:ovoid}, the formula for SOA2IPD also requires coincidence properties given in Lemma~\ref{lem:omega} on $\bar\omega_2$ for SOA2. 
Note that the rate of $\bar \omega_2$ may depend on the specific construction of $\tilde X$, and the theorems and proofs presented in \citet{He:2018} do not specify the construction of $\tilde X$. 
Lemma~\ref{lem:omega} gives the rate of $\bar \omega_2$ for the construction given in Section~\ref{sec:review}, which, although consistent with an example provided in \citet{He:2018}, is only one possible construction. 
However, since SOA2IPD is not as good as SOA2NPD and is therefore not recommended, we do not investigate this issue further. 

\begin{lemma}\label{lem:omega}
For the $\widetilde X$ in the $2s$-column SOA2 construction, 
\( \bar\omega_2 
=s^2/2+O(s). \)
\end{lemma}

\begin{theorem}\label{thm:var:SOAD:RH:IP}
Suppose $D$ is a SOA2IPD. 
Then as $n$ goes to infinity,  
\( \bar \rho_1 = n^{-3} \bar \tau^2_1 + O(n^{-5}) \),  
\( \bar \rho_2 = n^{-5/3} (1/2) \bar \delta_2^2  + O(n^{-11/6}) \), 
\( \bar \rho_p = n^{-2/3} 2^{1-p} \bar \sigma^2_p + O(n^{-1}) \) for \(p \geq 3\), 
and 
\[ \text{var}(\hat\mu) = n^{-3} \bar \tau^2_1 + n^{-5/3} (1/2) \bar \delta_2^2 + n^{-2/3} \sum_{p \geq 3} 2^{1-p} \bar \sigma^2_p + O(n^{-1}) .
\]
\end{theorem}

\begin{theorem}\label{thm:var:SOAD:ovoid:IP}
Suppose $D$ is a SOA3IPD. 
Then as $n$ goes to infinity,  
\( \bar \rho_1 = n^{-3} \bar \tau^2_1 + O(n^{-5}) \),  
\( \bar \rho_2 = n^{-5/4} \bar \delta^2_2 + O(n^{-11/8}) \), 
\( \bar \rho_3 = n^{-3/2} \bar\kappa_3^2 + O(n^{-13/8}) \), 
\( \bar \rho_p = n^{-1} \bar \sigma^2_p + o(n^{-1}) \) for \(p \geq 4\), 
and 
\[ \text{var}(\hat\mu) = n^{-3} \bar \tau^2_1 + n^{-5/4} \bar \delta^2_2 + n^{-3/2} \bar \kappa^2_3 + n^{-1} \sum_{p \geq 4} \bar \sigma^2_p + o(n^{-1}) .
\]
\end{theorem}

\section{Ranking designs using the new theory}\label{sec:ranking}

\subsection{Comparison of integration variances for some types of designs}\label{sec:ranking:some}

In this section, we show how to use the results derived in Section~\ref{sec:inte} to rank different types of designs. 
To begin with, we summarize the results on $\bar\rho_p$ with $1 \leq p \leq 4$ for several popular types of designs in Table~\ref{tab:barrho}, in which designs are listed in order from the weakest to the strictest constraint on $d$. 

\begin{table}[!t]
\centering
\caption{Leading integration variance components and maximal allowed \(\hat d\)}
\vspace{.3cm}
\begin{tabular}{cccccc}
\hline
Design & \multicolumn{4}{c}{The leading variance component for} & Maximal  \\
method & \( \bar\rho_1 \)  & \( \bar\rho_2 \)  & \( \bar\rho_3 \) & \( \bar\rho_4\) & allowed \(\hat d\) \\
\hline
MC & \(n^{-1} \bar \sigma_1^2\) & \( n^{-1} \bar \sigma_2^2\) & \( n^{-1} \bar \sigma_3^2\) & \( n^{-1} \bar \sigma_4^2\) & \( \infty\) \\
LHD & \(n^{-3} \bar \tau_1^2\) & \( n^{-1} \bar \sigma_2^2\) & \( n^{-1} \bar \sigma_3^2\) & \( n^{-1} \bar \sigma_4^2\) & \( \infty\) \\
ROA2D-RH & \(n^{-5/3} \bar \tau_1^2\) & \( n^{-5/3} \bar \tau_2^2\) & \( n^{-1} \bar \sigma_3^2\) & \( n^{-1} \bar \sigma_4^2\) & \(n^{2/3}+n^{1/3}+1\) \\
OALH2D-RH & \(n^{-3} \bar \tau_1^2\) &  \( n^{-5/3} \bar \tau_2^2\) &  \( n^{-1} \bar \sigma_3^2\) & \( n^{-1} \bar \sigma_4^2\) & \(n^{2/3}+n^{1/3}+1\) \\
ROA2D-Bush & \(n^{-2} \bar \tau_1^2\) & \( n^{-2} \bar \tau_2^2\) & \( n^{-1} \bar \sigma_3^2\) & \( n^{-1} \bar \sigma_4^2\) & \(n^{1/2}+1\) \\
OALH2D-Bush & \(n^{-3} \bar \tau_1^2\) & \( n^{-2} \bar \tau_2^2\) & \( n^{-1} \bar \sigma_3^2\) & \( n^{-1} \bar \sigma_4^2\) & \(n^{1/2}+1\) \\
ROA3D-ovoid & \(n^{-3/2} \bar \tau_1^2\) & \( n^{-3/2} \bar \tau_2^2\) & \( n^{-3/2} \bar \tau_3^2\) & \( n^{-1} \bar \sigma_4^2\) & \(n^{1/2}+1\) \\
OALH3D-ovoid & \(n^{-3} \bar \tau_1^2\) &  \( n^{-3/2} \bar \tau_2^2\) &  \( n^{-3/2} \bar \tau_3^2\) & \( n^{-1} \bar \sigma_4^2\) & \(n^{1/2}+1\) \\
SOA3NPD & \(n^{-3} \bar \tau_1^2\) &  \( n^{-7/4} \bar \gamma_2^2\) &  \( n^{-3/2} \bar \tau_3^2\) & \( n^{-1} \bar \sigma_4^2\) & \(n^{1/2}\) \\
SOA3IPD & \(n^{-3} \bar \tau_1^2\) &  \(  n^{-5/4} \bar \delta_2^2\) & \( n^{-3/2} \bar \kappa_3^2\) & \( n^{-1} \bar \sigma_4^2\) & \(n^{1/2}\) \\
SOA2NPD & \(n^{-3} \bar \tau_1^2\) &  \( n^{-7/3} ( \bar \tau_2^2 + \bar\gamma^2_2 ) \) &  \( n^{-2/3} \bar \sigma_3^2 /4\) & \( n^{-2/3} \bar \sigma_4^2 /8 \) & \(2 n^{1/3}\) \\
SOA2IPD & \(n^{-3} \bar \tau_1^2\) &  \(  n^{-5/3} \bar \delta_2^2/2 \) &  \( n^{-2/3} \bar \sigma_3^2 /4\) & \( n^{-2/3} \bar \sigma_4^2 /8 \) & \(2 n^{1/3}\) \\
ROA3D-Bush & \(n^{-5/3} \bar \tau_1^2\) & \( n^{-5/3} \bar \tau_2^2\) & \( n^{-5/3} \bar \tau_3^2\) & \( n^{-1} \bar \sigma_4^2\) & \(n^{1/3}+1\) \\
OALH3D-Bush & \(n^{-3} \bar \tau_1^2\) & \( n^{-5/3} \bar \tau_2^2\) & \( n^{-5/3} \bar \tau_3^2\) & \( n^{-1} \bar \sigma_4^2\) & \(n^{1/3}+1\) \\
\hline
\end{tabular} 
\label{tab:barrho}
\end{table}

\begin{figure}[!ht]
\centering
\includegraphics[width = 0.49\textwidth]{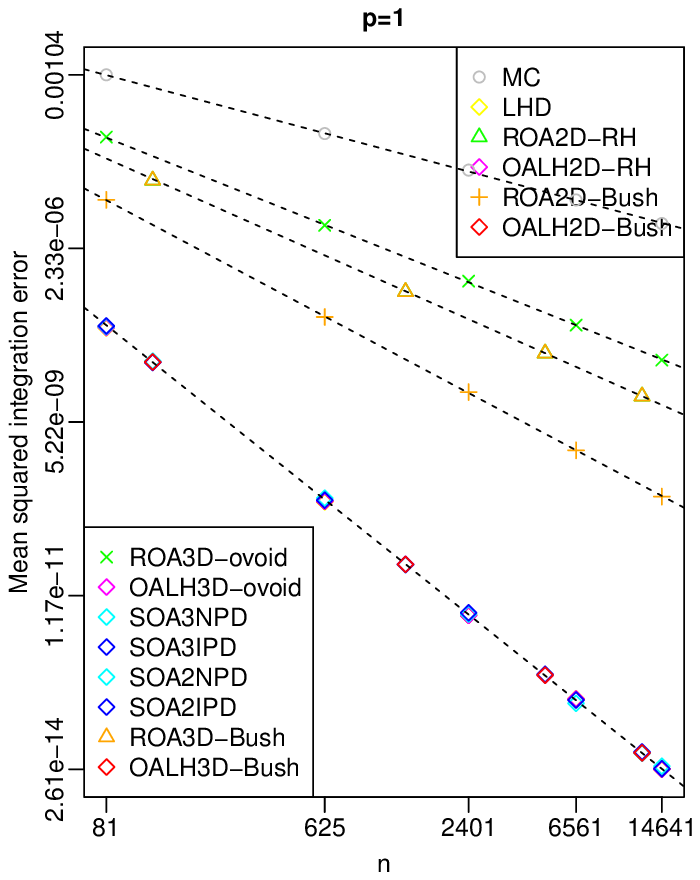}
\includegraphics[width = 0.49\textwidth]{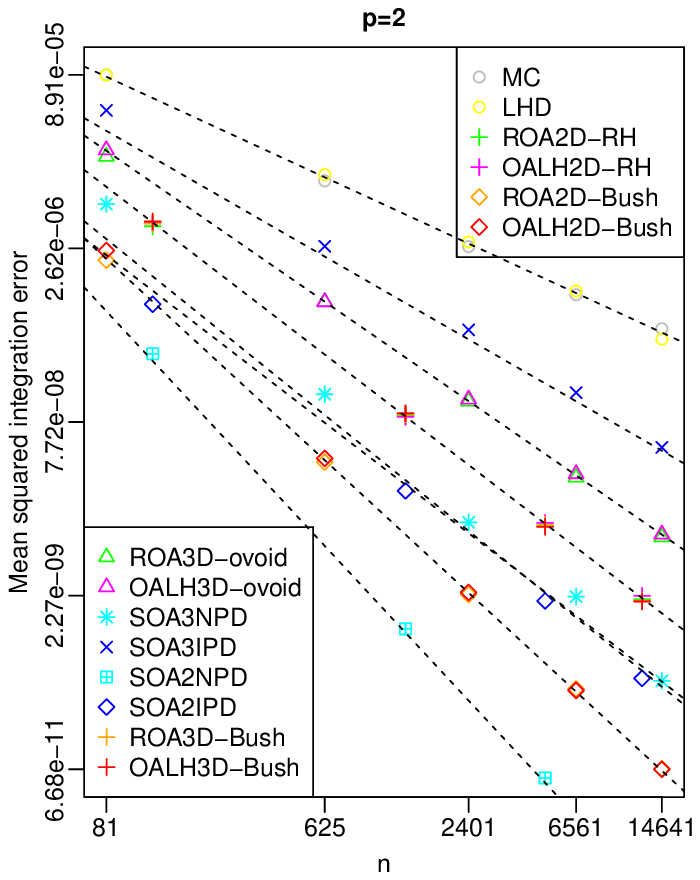}

\includegraphics[width = 0.49\textwidth]{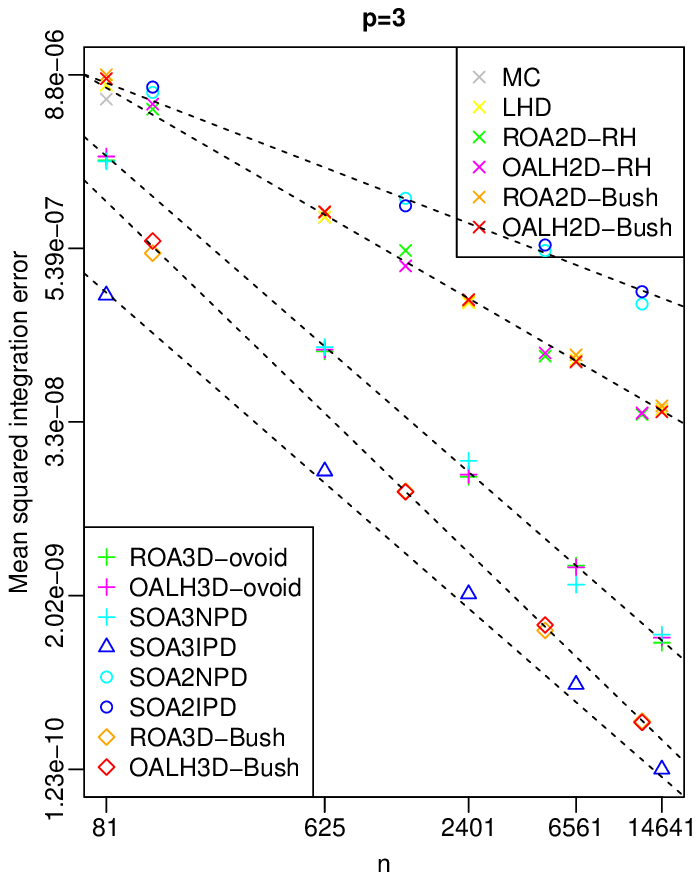}
\includegraphics[width = 0.49\textwidth]{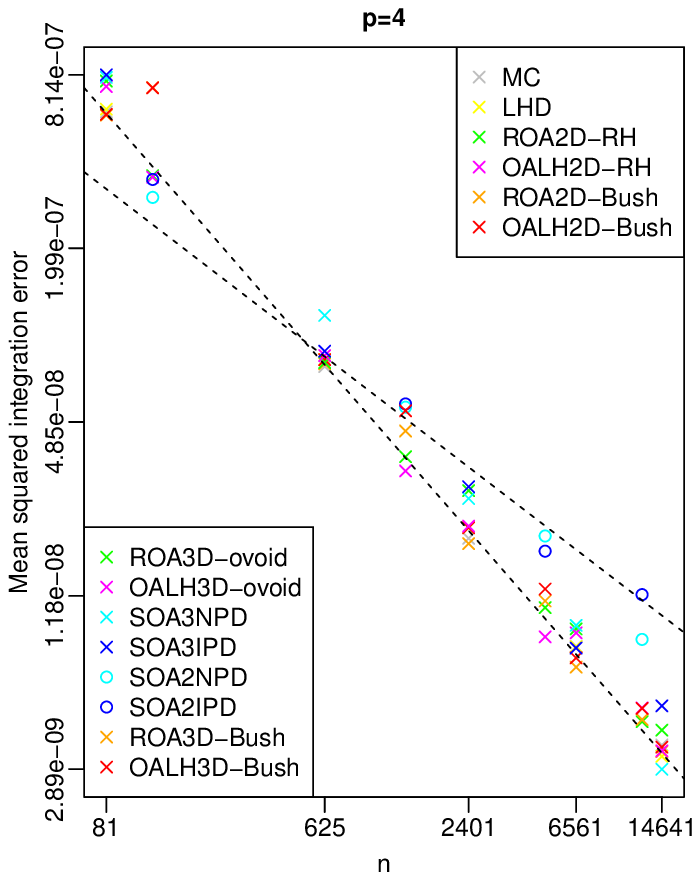}
\caption{Mean squared integration error of various types of designs (different symbols indicate different theoretical variances) overlaid with the theoretical integration variances obtained from the leading variance components (dashed lines). 
\label{fig:conv}}
\end{figure}

The results of Theorems~\ref{thm:var:LH}--\ref{thm:var:SOAD:ovoid:IP} are simple to state, but their derivations are complex.
For this reason, we numerically verify the $\bar \rho_p$ results provided in Table~\ref{tab:barrho} using simple example functions $f^{(p)}(\cdot) = \prod_{k=1}^p (x_k-1/2)$ with $p=1,2,3,4$. 
For $f^{(p)}(\cdot) $, $\mu=0$, $\bar\sigma^2_p = \sigma^2 = 12^{-p}$, and $\bar\tau^2_p = 12^{-p} p$. 
For $f^{(2)}(\cdot) $, $\bar\gamma^2_2 = 12^{-2} $ and $\bar\delta^2_2 = 12^{-2}$. 
Substituting these quantities for given $p$ and $n$ into the leading variance components given in Table~\ref{tab:barrho} and neglecting the remainder term, we obtain the theoretical integration variances. 
As an exception, we do not use $f^{(3)}(\cdot)$ for SOA3IPD because it leads to $\bar\kappa^2_3=0$ and the unrealistic scenario in which the leading term for $\bar\rho_3$ is zero. 
To examine the nonzero leading variance term,
we therefore use $\tilde f^{(3)}(\cdot) = (x_1-1/2)(x_2-1/2)\{(x_3-1/2)^2-1/12\}$ for SOA3IPD with $p=3$, which yields $\mu=0$ and $\bar\kappa^2_3 = 12^{-3} /3$. 
For each design type and run size $n$, we independently generate 1000 designs and average their squared integration errors $(\hat\mu-\mu)^2$. 
Figure~\ref{fig:conv} compares these empirical variances with the theoretical variances. 
In the figure, we apply logarithmic transformations to both integration variance and $n$ so that their relationship becomes linear for fixed $p$. 
As can be seen, for relatively large $n$, all empirical integration variances are close to their corresponding theoretical variances. 
This not only corroborates the results given in Table~\ref{tab:barrho} but also gives empirical rankings of designs in the four extreme scenarios in which $\bar\sigma^2_1$, $\bar\sigma^2_2$, $\bar\sigma^2_3$, and $\bar\sigma^2_4$, respectively, dominate $\sigma^2$.

For each pair consisting of a ROAD and an OALHD based on the same orthogonal array, the OALHD has the leading component $n^{-3}\bar\tau_1^2$ for $\bar\rho_1$, which is dramatically faster than that for the ROAD, while both designs have the same leading variance components for $p>1$. 
This demonstrates the benefit of using OALHDs instead of ROADs. 
SOADs, also possessing $n$ univariate stratification, have the same \(n^{-3} \bar \tau_1^2\) leading component for $\bar \rho_1$ as LHDs and OALHDs. 

\begin{figure}[!t]
\centering
\resizebox{.98\textwidth}{!}{%
\begin{tikzpicture}[
    method/.style={draw,rectangle,fill=white,inner xsep=6pt,inner ysep=5pt,font=\large},
    arrow/.style={-{Stealth[length=2.5mm,width=1.8mm]},thick}]

\node[method] (lhd)       at (0,-2.2)       {LHD};

\node[method] (soa2ipd)   at (3,2.2)   {SOA2IPD};
\node[method] (oa2rh)      at (5,0)     {OALH2D-RH};
\node[method] (soa3ipd)   at (3,-4.4)  {SOA3IPD};

\node[method] (oa2bush)   at (10,0)      {OALH2D-Bush};
\node[method] (oa3ovoid)  at (8,-4.4)   {OALH3D-ovoid};

\node[method] (soa2npd)   at (10,2.2)  {SOA2NPD};
\node[method] (oa3bush)   at (12,-2.2)    {OALH3D-Bush};
\node[method] (soa3npd)   at (14,-4.4) {SOA3NPD};

\draw[arrow] (lhd) -- (oa2rh);
\draw[arrow] (lhd) -- (soa3ipd);

\draw[arrow] (soa2ipd) -- (soa2npd);
\draw[arrow] (soa2ipd) -- (oa2bush);

\draw[arrow] (oa2rh) -- (oa2bush);

\draw[arrow]
    (oa2rh)  --  (oa3bush);

\draw[arrow] (soa3ipd) -- (oa3ovoid);
\draw[arrow] (oa3ovoid) -- (soa3npd);
\draw[arrow] (oa3ovoid) -- (oa3bush);

\end{tikzpicture}%
}
\caption{Ranking of methods according to our new theory. An arrow from method A to method B
means that A is inferior to B.}
\label{fig:ranking}
\end{figure}
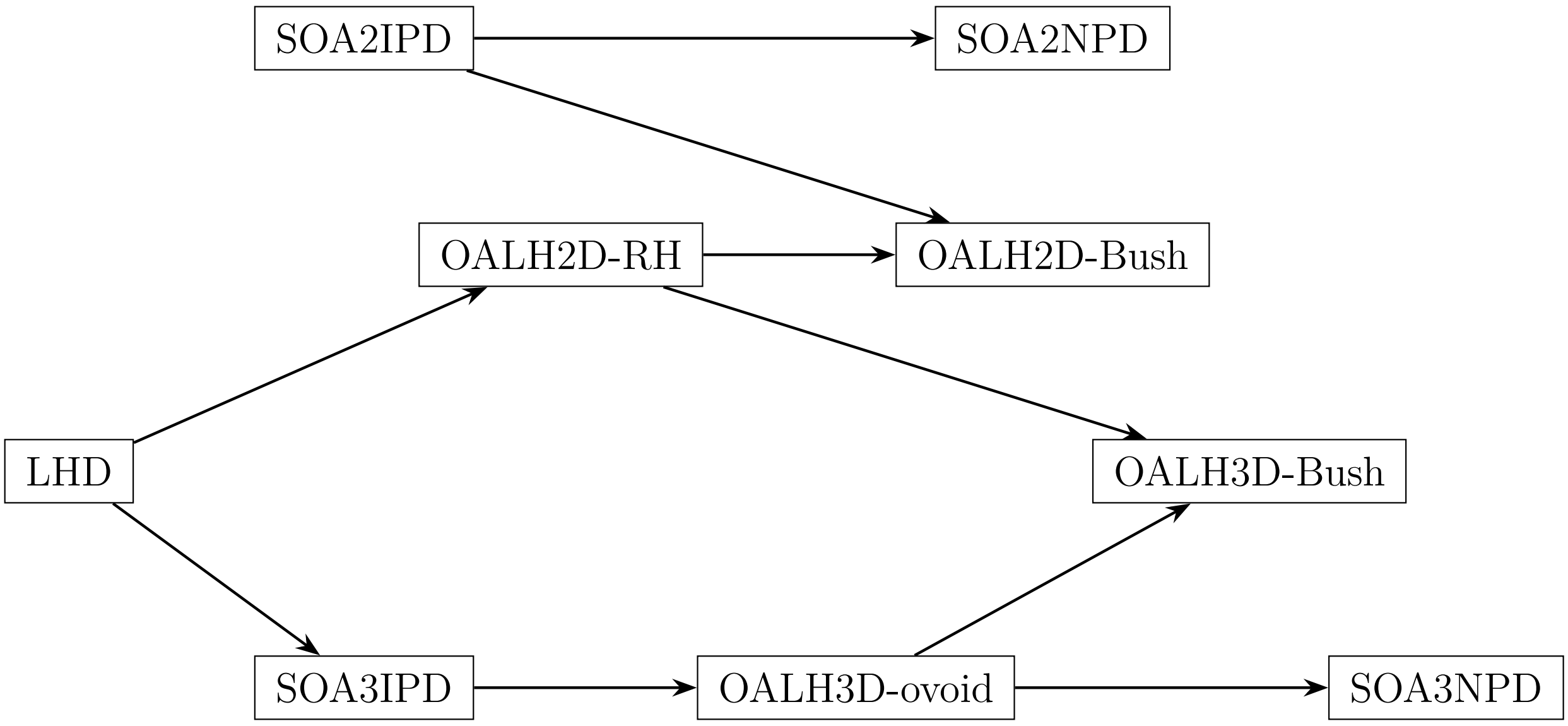

Among the 9 types of designs that possess $n$ univariate stratification, Figure~\ref{fig:ranking} summarizes the partial order relationships implied by Table~\ref{tab:barrho}, 
in which one type of design is said to be superior to another if the rates in $n$ of the leading variance components from the former type are uniformly no higher than those for the latter type and the former type has a faster rate for at least one $p$. 
Our ordering is likely to be valid for practical problems of numerically integrating smooth integrands because the convergence rate would play the most critical role. 

\begin{figure}[!ht]
\centering
\includegraphics[width = 0.98\textwidth]{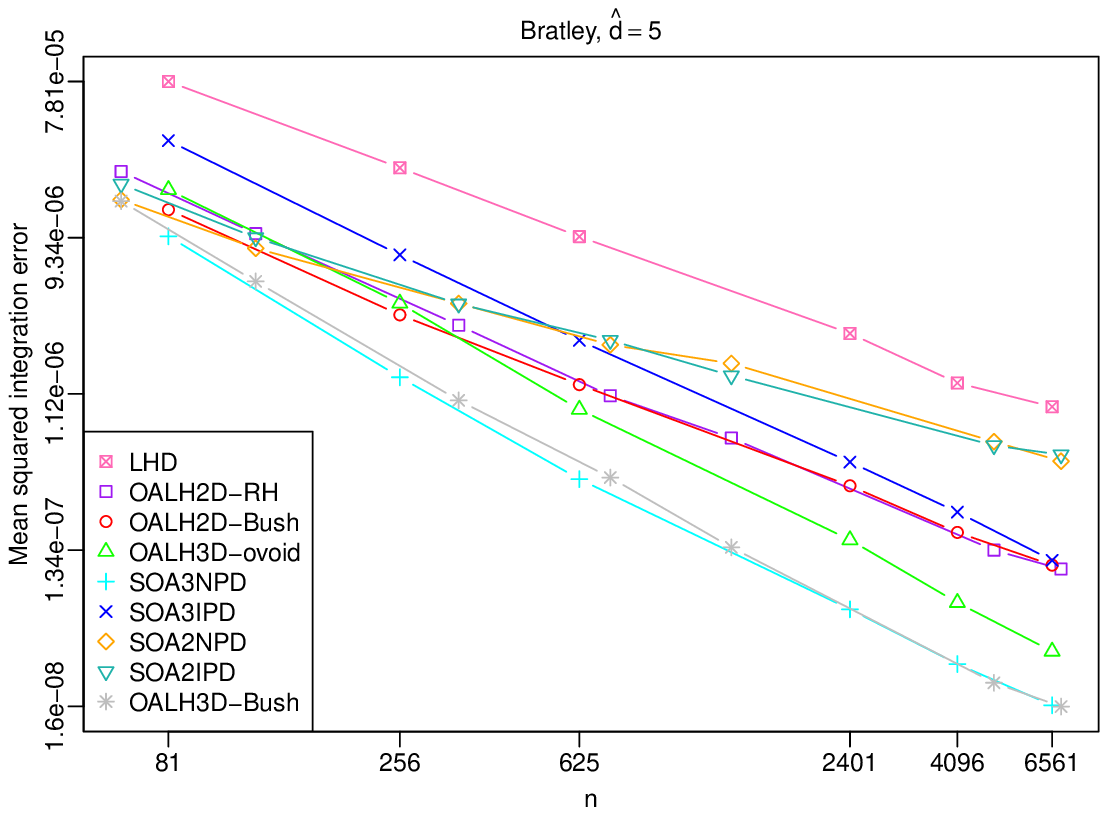}
\caption{Mean squared integration error of various types of designs for the five-dimensional Bratley function. 
\label{fig:comp:5}}
\end{figure}

\begin{figure}[!ht]
\centering
\includegraphics[width = 0.98\textwidth]{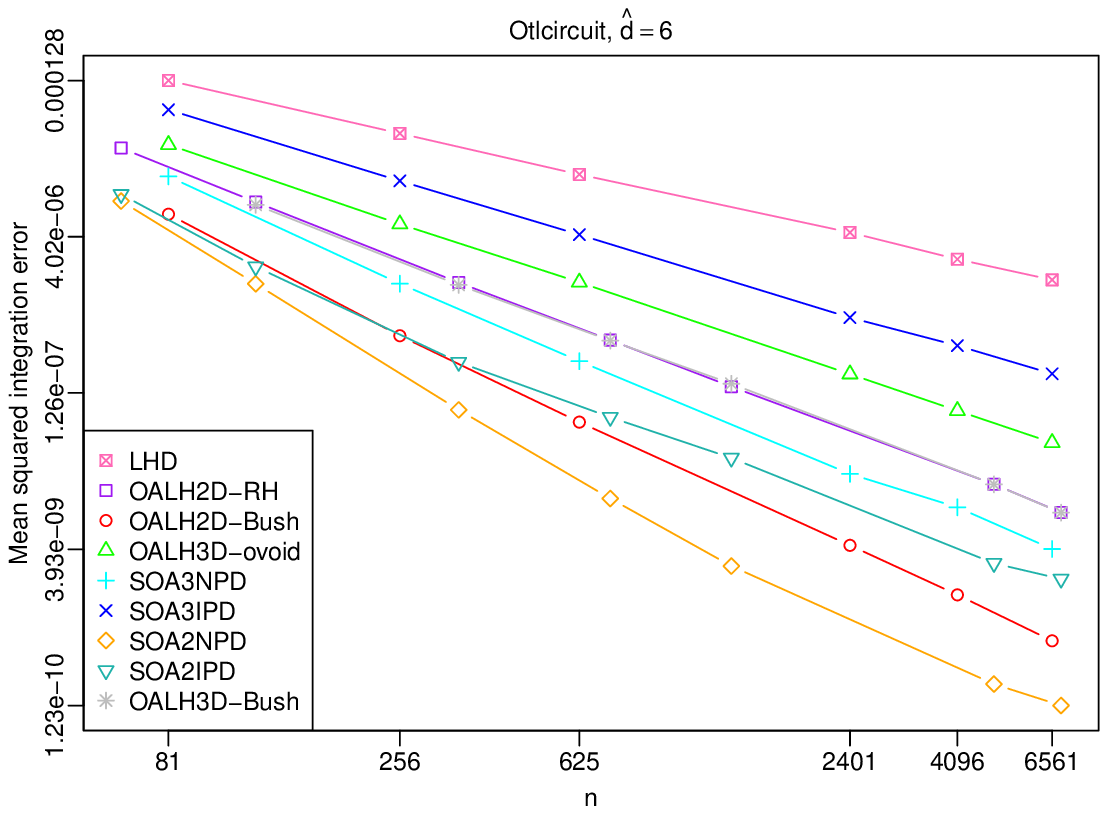}
\caption{Mean squared integration error of various types of designs for the six-dimensional Otlcircuit function. 
\label{fig:comp:6}}
\end{figure}

\begin{figure}[!ht]
\centering
\includegraphics[width = 0.98\textwidth]{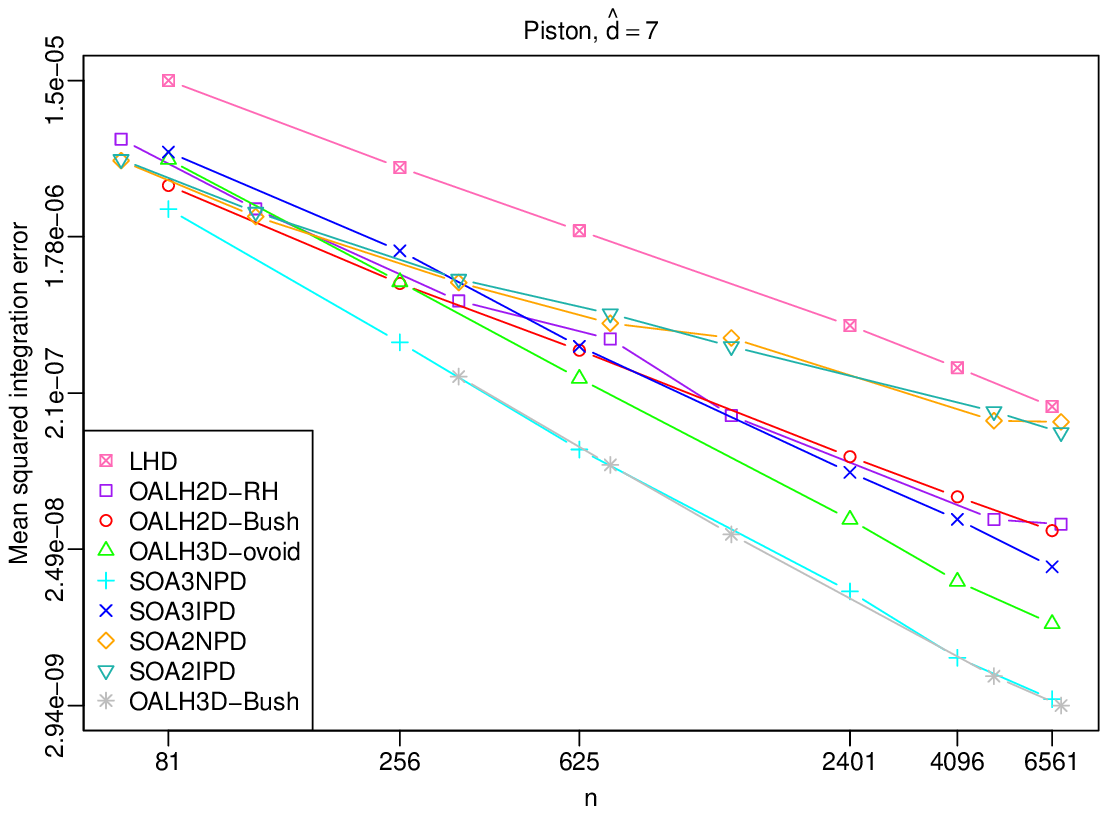}
\caption{Mean squared integration error of various types of designs for the seven-dimensional Piston function. 
\label{fig:comp:7}}
\end{figure}

\begin{figure}[!ht]
\centering
\includegraphics[width = 0.98\textwidth]{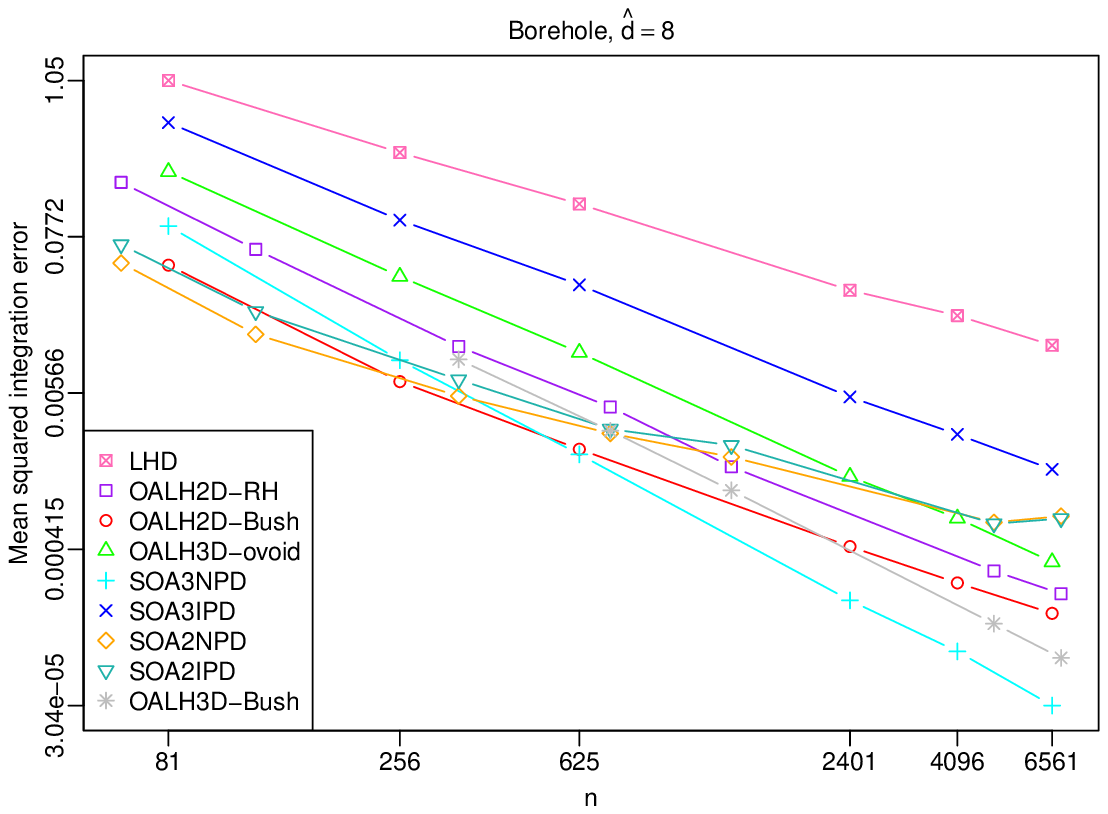}
\caption{Mean squared integration error of various types of designs for the eight-dimensional Borehole function. 
\label{fig:comp:8}}
\end{figure}

To corroborate the ranking given in Figure~\ref{fig:ranking} for practical problems, we compare the mean squared integration error of the 9 designs using the five-dimensional Bratley function, six-dimensional Otlcircuit function, seven-dimensional Piston function, and eight-dimensional Borehole function~\citep{Bingham:library} in Figures~\ref{fig:comp:5}--\ref{fig:comp:8}. 
Again, each mean squared integration error is obtained by averaging $(\hat\mu-\mu)^2$ over 1000 independently generated designs of the same type and run size $n$. 
When $n$ is not very small, none of the pairwise comparisons in Figures~\ref{fig:comp:5}--\ref{fig:comp:8} violates the ordering in Figure~\ref{fig:ranking}. 

Besides the dominance of OALHDs over their ROAD counterparts, we draw three notable conclusions from Table~\ref{tab:barrho} and Figures~\ref{fig:conv}--\ref{fig:comp:8}.  
First, SOADs with independent permutations are poorer not only than their nested permutation counterparts but also than some OALHDs. 
Specifically, SOA2IPD is inferior to OALH2D-Bush and OALH3D-Bush, while SOA3IPD is inferior to OALH3D-ovoid and OALH3D-Bush. 

\begin{figure}[p]
\centering
\includegraphics[width = 0.49\textwidth, height = 0.29\textheight, keepaspectratio]{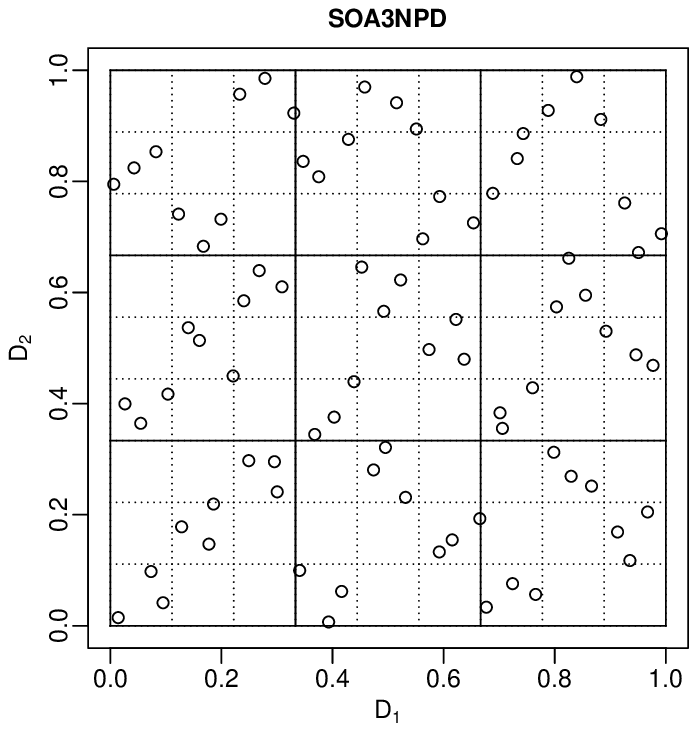}
\includegraphics[width = 0.49\textwidth, height = 0.29\textheight, keepaspectratio]{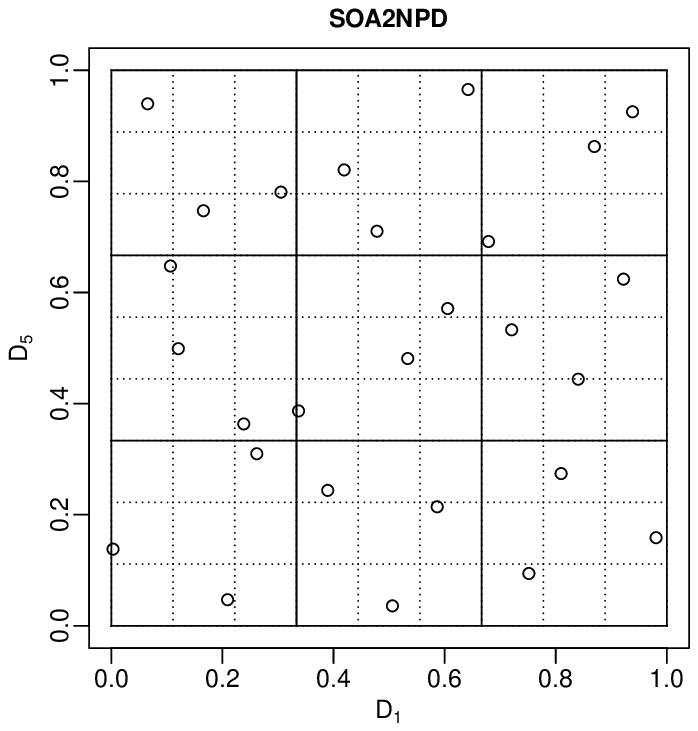}

\includegraphics[width = 0.49\textwidth, height = 0.29\textheight, keepaspectratio]{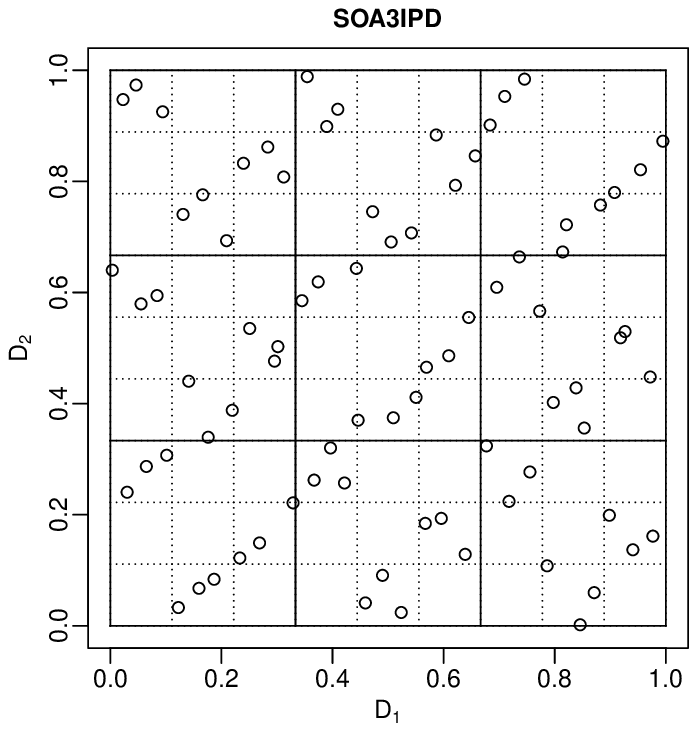}
\includegraphics[width = 0.49\textwidth, height = 0.29\textheight, keepaspectratio]{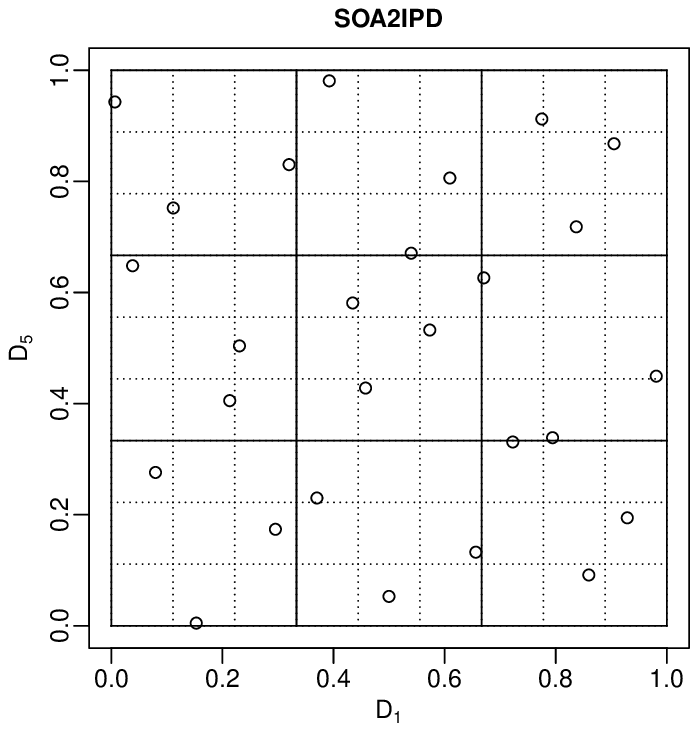}

\includegraphics[width = 0.49\textwidth, height = 0.29\textheight, keepaspectratio]{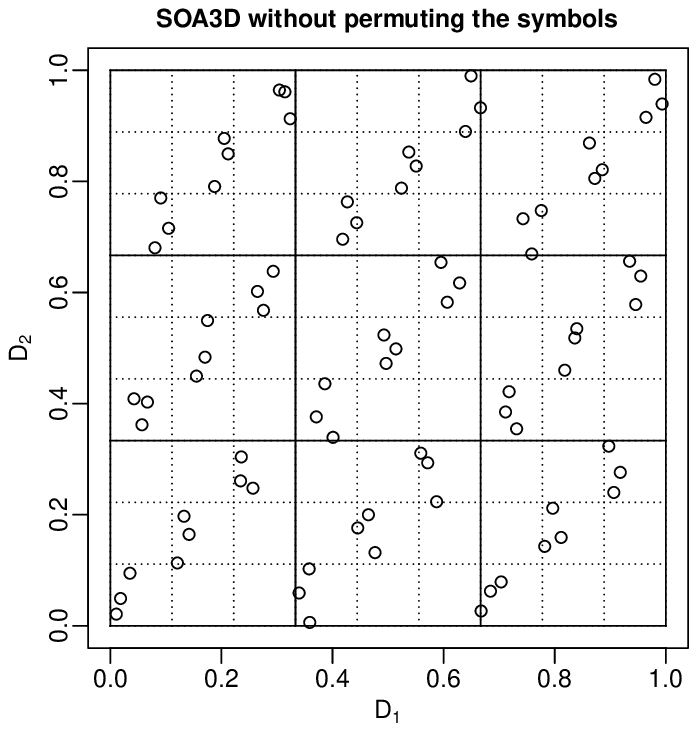}
\includegraphics[width = 0.49\textwidth, height = 0.29\textheight, keepaspectratio]{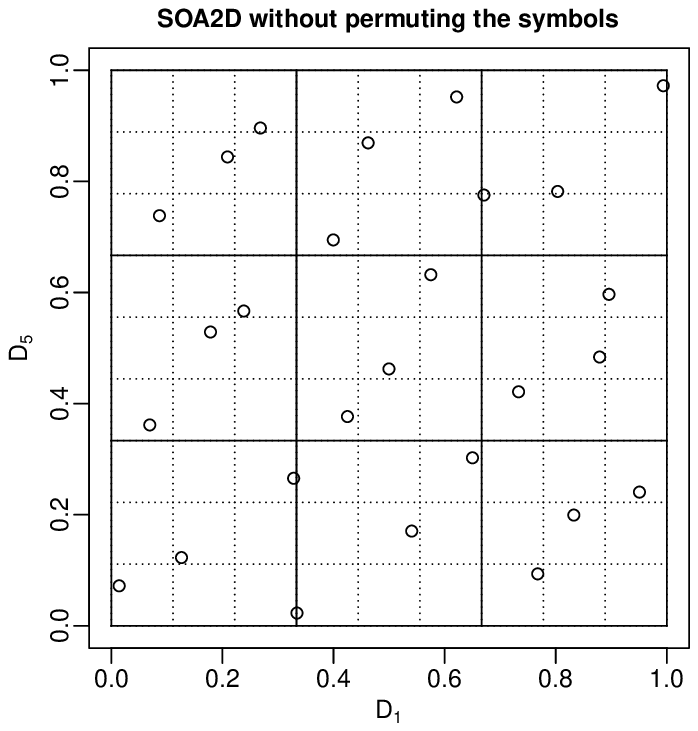}
\caption{Bivariate projections of SOA3Ds (left, $n=81$) and SOA2Ds
(right, $n=27$) with $s=3$, using nested permutations (top),
independent permutations (middle), and no symbol permutations
(bottom).
The SOA2D projection uses columns 1 and 5, whose corresponding
columns in $\tilde X$ are identical.
Solid and dotted grid lines indicate the coarse cells and their
sub-cells, respectively.
\label{fig:Illu}}
\end{figure}

The slow convergence rates of $\bar\rho_2$ for SOA2IPD and SOA3IPD
stem from the interaction between their strong $s^2$-level coincidence
and the randomization rule.
Figure~\ref{fig:Illu} shows bivariate projections of six SOADs with $s=3$.
All these designs possess $s^2 \times s$ stratification:
each of the $s^2$ $s\times s$ cells contains exactly $n/s^2$ design
points, and each of the $2s^3$ cells corresponding to the
$s^2 \times s$ and $s \times s^2$ partitions contains exactly
$n/s^3$ points.

However, SOA3Ds exhibit systematic coincidence at the
$s^2 \times s^2$ resolution.
When each of the $s^2$ $s\times s$ cells is divided into $s^2$
sub-cells, exactly $s$ sub-cells contain $s$ points each,
while the remaining $s^2-s$ sub-cells are empty.
Under independent permutations, the occupied sub-cells have the same
relative positions in all $s^2$ coarse cells.
In Figure~\ref{fig:Illu}, these are the top-left, middle-right,
and bottom-center sub-cells.
This repeated occupancy pattern leads to slow convergence of
$\bar\rho_2$.
Under nested permutations, the relative positions of the occupied
sub-cells vary randomly across the $s^2$ coarse cells, mitigating
the coincidence problem.
Without permuting the symbols $x_{i,k}$'s, $x_{i,s^2+1}$'s,
and $x_{i,\tilde k}$'s, the occupied sub-cells are always the
$s$ diagonal sub-cells.
In this case, the $D_i$'s are not uniformly distributed on
$[0,1)^d$, and $\hat\mu$ can be biased.

A similar phenomenon occurs in an asymptotic fraction of one half of the bivariate
projections of SOA2Ds.
Figure~\ref{fig:Illu} illustrates one such projection.
Under independent permutations, the occupied sub-cells have the same
relative positions in all $s^2$ coarse cells.
Without permuting the symbols $x_{i,k}$'s and $\tilde x_{i,k}$'s,
only the $s$ diagonal sub-cells contain points.
Under nested permutations, the relative positions of the occupied
sub-cells vary randomly across coarse cells.
This implies that we should use nested permutations rather than independent permutations or no permutation.

Second, surprisingly, SOA2NPD and SOA2IPD are not guaranteed to be better than any other types of designs, even MC, owing to their $n^{-2/3}$ rate for $p\geq 3$. 
This is due to strong coincidence of $X$ for SOA2 as $\tilde\eta_p=2^{1-p}s+O(1)$ for $p\geq 3$ given in Lemma~\ref{lem:eta:RH}. 
Note that the Rao--Hamming array has much weaker coincidence as $\bar\eta_3=1+O(s^{-1})$ and $\bar\eta_4=O(s^{-1})$. 
In some sense, as a subarray of the Rao--Hamming array, $X$ for SOA2 largely comprises a small fraction of highly linearly dependent
columns, which is undesirable. 

Third, the nondominated types of designs are SOA2NPD, OALH2D-Bush, SOA3NPD, and OALH3D-Bush. 
They have the same leading variance component for $\bar\rho_1$, as all of them are Latin hypercube designs. 
For $\bar\rho_2$, SOA2NPD is the best, followed in order by OALH2D-Bush, SOA3NPD, and OALH3D-Bush. 
Therefore, theoretically, if $\bar\sigma^2_2 = \sigma^2 - \bar\sigma^2_1 >0$, i.e., main and second-order interaction effects dominate the variance of $f(\cdot)$, then SOA2NPD will lead to the lowest integration variance, followed by OALH2D-Bush, SOA3NPD, and OALH3D-Bush in order. 
Empirically, we do observe this ordering in Figure~\ref{fig:conv} for $p=2$, in Figure~\ref{fig:comp:6}, and in Figure~\ref{fig:comp:8} for small $n$. 
By contrast, for $\bar\rho_3$, the ordering is reversed. 
Also, the convergence rates for $\bar\rho_2$ of these designs are no slower than those for $\bar\rho_p$ with $p\geq 3$. 
Therefore, if $\bar\sigma^2_3$ accounts for a major part of the variance, OALH3D-Bush should be the best for sufficiently large $n$, followed by SOA3NPD, OALH2D-Bush, and SOA2NPD in order. 
Empirically, in Figures~\ref{fig:comp:5} and~\ref{fig:comp:7} and in Figure~\ref{fig:comp:8} with large $n$, we do observe that OALH3D-Bush and SOA3NPD are the best, followed by OALH2D-Bush and SOA2NPD in order. 
Between OALH3D-Bush and SOA3NPD, while SOA3NPD is better than OALH3D-Bush in most scenarios, OALH3D-Bush is slightly better in Figures~\ref{fig:comp:5} and~\ref{fig:comp:7} for large $n$. 
These numerical results are consistent with the theory.
The best type of design depends on the function and $n$. 

\subsection{Comparison to \eqref{eqn:fanova} and the four stratification criteria}

The variance formula given in \eqref{eqn:fanova} shows that, among designs without coincidence defect, those with higher strength have lower asymptotic variance and those of the same strength have the same asymptotic variance. 
This does not imply that in practice we should choose a design with the highest possible strength that satisfies the constraints on $n$ and $d$. 
Neither does this imply that we should always choose a design without coincidence defect. 
By contrast, according to our ranking, OADs and SOADs with lower strength can be better than those with higher strength, which is corroborated in particular by the $p=2$ case in Figure~\ref{fig:conv} and Figure~\ref{fig:comp:6}. 
Furthermore, while \eqref{eqn:fanova} applies only to designs without coincidence defect, our results cover multiple types of designs that have coincidence defect. 
We find that SOA2NPD and SOA2IPD have the undesirable $\bar\rho_p = n^{-2/3} \bar\sigma^2_p 2^{1-p}$ rate due to their severe coincidence. 
Meanwhile, we find that most designs with coincidence defect have $\bar\rho_p = n^{-1} \bar\sigma^2_p$ for $p$ greater than the strength $t$, the same as for those without coincidence defect, because their coincidence is weak. 
These designs should be categorized in the same group as coincidence-free designs. 
Moreover, our ranking further distinguishes some designs of the same strength 
and gives the exact rate when $\hat d$, the dimension of the function, does not exceed the strength of the OA, while \eqref{eqn:fanova} cannot. 

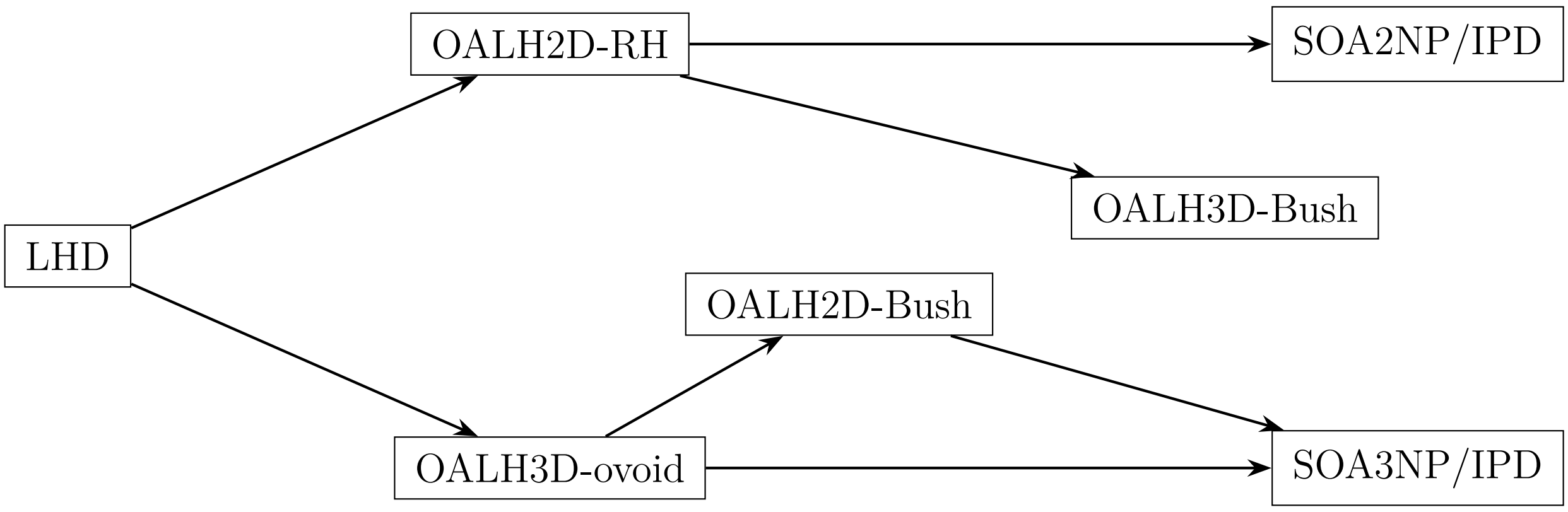
\begin{figure}[!t]
\centering
\resizebox{.98\textwidth}{!}{%
\begin{tikzpicture}[
    method/.style={draw,rectangle,fill=white,inner xsep=6pt,inner ysep=5pt,font=\large},
    arrow/.style={-{Stealth[length=2.5mm,width=1.8mm]},thick}]

\node[method] (lhd)       at (0,0)       {LHD};

\node[method] (oa2rh)      at (5,2.2)     {OALH2D-RH};
\node[method] (soa2npd)   at (14,2.2)  {SOA2NP/IPD};
\node[method] (oa3bush)   at (12,0.5)    {OALH3D-Bush};

\node[method] (oa2bush)   at (8,-0.5)      {OALH2D-Bush};
\node[method] (oa3ovoid)  at (5,-2.2)   {OALH3D-ovoid};
\node[method] (soa3npd)   at (14,-2.2) {SOA3NP/IPD};

\draw[arrow] (lhd) -- (oa2rh);
\draw[arrow] (lhd) -- (oa3ovoid);

\draw[arrow] (oa2rh) -- (soa2npd);
\draw[arrow] (oa2rh) -- (oa3bush);

\draw[arrow] (oa3ovoid) -- (soa3npd);
\draw[arrow] (oa3ovoid) -- (oa2bush);
\draw[arrow] (oa2bush) -- (soa3npd);

\end{tikzpicture}%
}
\caption{Ranking of methods according to the projection space-filling criterion proposed in~\citet{Shi:2024}. An arrow from method A to method B
means that A is inferior to B.}
\label{fig:ranking:Shi}
\end{figure}

The four stratification criteria have been important for ranking OADs and SOADs. 
Figure~\ref{fig:ranking:Shi} gives the ranking according to the projection space-filling criterion proposed in~\citet{Shi:2024}. 
The other three criteria are more complex, as the ranking of methods depends on their parameters. 
Nevertheless, according to all of them, 
OALH3D-ovoid is inferior to SOA3NPD and SOA3IPD, while the last two are treated as equal because they have the same stratification properties. 
Similarly, SOA2NPD and SOA2IPD are treated as the same. 

%
%
%
%
%
%
%
%

Our rankings in Figure~\ref{fig:ranking} do not match those from the four stratification criteria in several ways. 
First, we rank NP designs as better than the corresponding IP designs. 
Second, our ranking supports neither the ordering that OALH3D-ovoid is inferior to OALH2D-Bush nor the ordering that OALH2D-Bush is inferior to SOA3D.
Third, our ranking supports the conclusions that OALH3D-ovoid is inferior to OALH3D-Bush and OALH2D-RH is inferior to OALH2D-Bush, while the four stratification criteria do not support these orderings because they cannot compare designs with $n=s^4$ to designs with $n=s^3$ unless $n^{1/12}$ is an integer. 
Numerical results given in this section are in line with our ranking.  

In Appendix~\ref{app:comparison}, we also show that our new ranking is more informative than the WD and CD criteria in some circumstances.

\section{Conclusions and discussion}\label{sec:conclusion}

In this paper, we derive dimension-specific formulas for the numerical integration variance of various orthogonal array-based designs. 
Our results show that stratification properties alone do not determine
the asymptotic integration variance. In the constructions studied here,
nested and independent permutations can produce designs with the same prescribed stratification properties but different convergence rates. The resulting
comparisons provide partial asymptotic rankings of design families
and clarify how design choice depends on the integrand and the run size.

Nevertheless, our results have certain limitations. 
First, our theory is only applicable to (strong) orthogonal array-based designs, which excludes designs obtained by numerically optimizing a criterion. 
Second, our theory only gives a partial order of designs. It is impossible to give a uniform ordering over the four nondominated types of designs, namely, OALH2D-Bush, OALH3D-Bush, SOA2NPD, and SOA3NPD, because we have shown that their relative efficiency depends on the function to be integrated, in particular on the ratio $\bar\sigma^2_2 / (\sigma^2 - \bar\sigma^2_1)$, and $n$. 
Consequently, the practical problem of design selection remains only partially resolved. 
Third, our theory focuses on the numerical integration problem and may not extend to other important problems such as surrogate modeling. 
Fourth, our theory relies on the assumption that the function is smooth. 
As a result, our theory does not apply to the problem of estimating the probability that the function outcome $f(\cdot)$ exceeds a given critical value $z$, because, when this is phrased as a numerical integration problem, the indicator function $I(f(x)>z)$ is a discontinuous function.

\section*{Declaration of AI use}
We have used ChatGPT to verify the proofs and improve the writing. 
We have checked all modifications and take full responsibility for all the claims in the paper.


\clearpage
\appendix
\small
\numberwithin{equation}{section}
\counterwithin{figure}{section}
\counterwithin{table}{section}
\renewcommand{\theHequation}{\thesection.\arabic{equation}}
\renewcommand{\theHfigure}{\thesection.\arabic{figure}}
\renewcommand{\theHtable}{\thesection.\arabic{table}}

\section{Comparison of our new ranking with the WD and CD criteria}\label{app:comparison}

\begin{figure}[!ht]
\centering
\includegraphics[width = 0.49\textwidth]{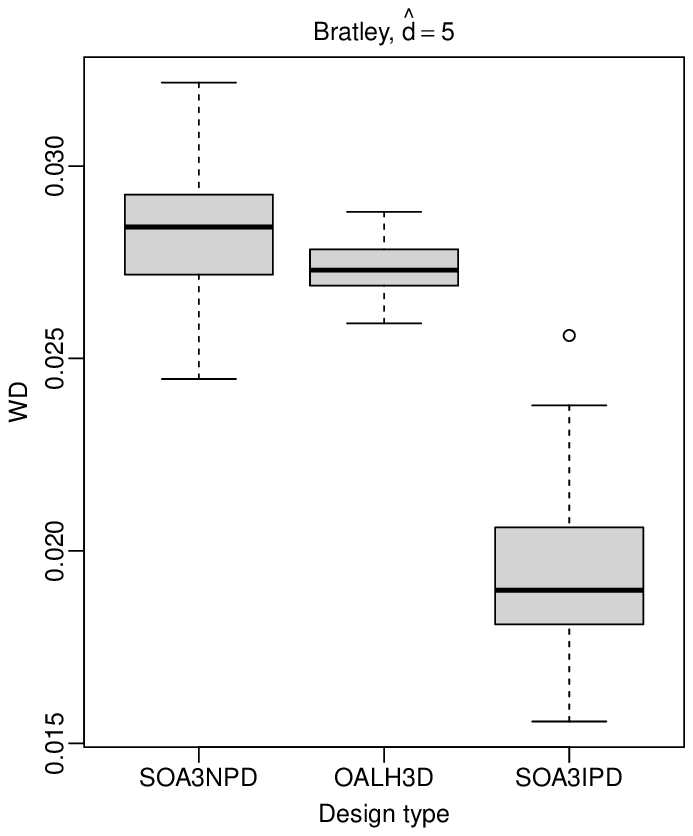}
\includegraphics[width = 0.49\textwidth]{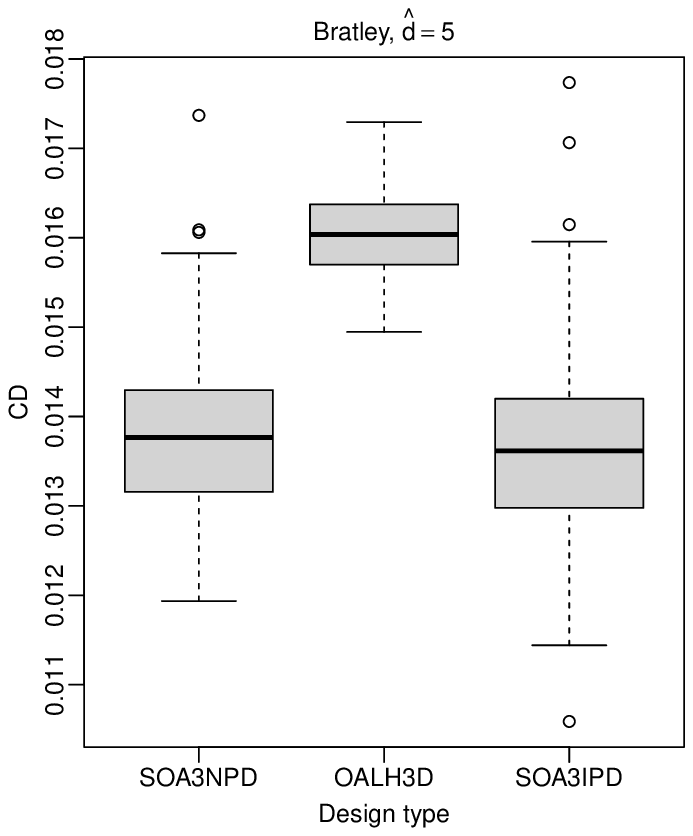}

\includegraphics[width = 0.49\textwidth]{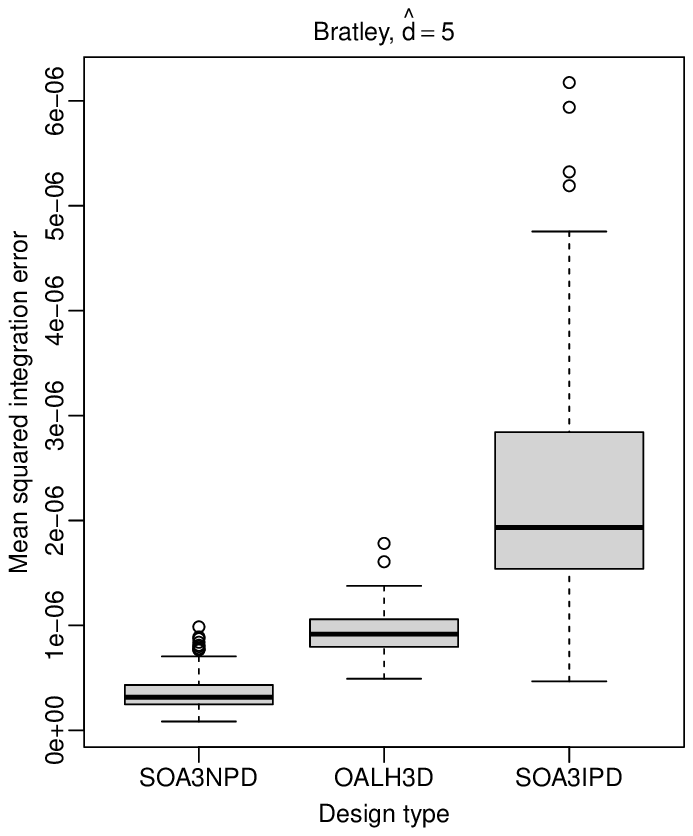}
\includegraphics[width = 0.49\textwidth]{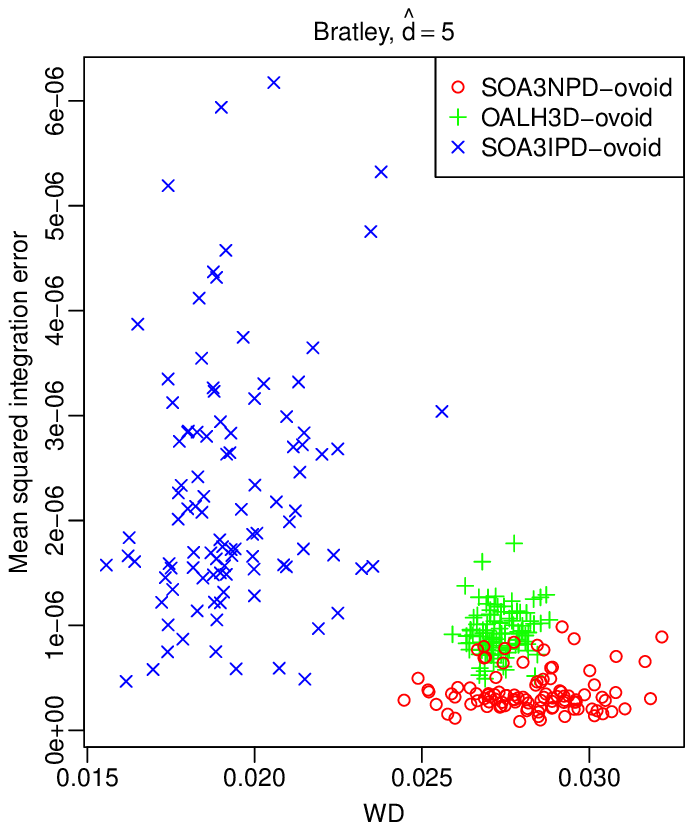}
\caption{Relationship between mean squared integration error, WD, CD, and design type for the five-dimensional Bratley function, showing the boxplot for WD vs. design type (top-left), CD vs. design type (top-right), mean squared integration error vs. design type (bottom-left) and the plot for mean squared integration error vs. WD (bottom-right). 
\label{fig:WD:5}}
\end{figure}

\begin{figure}[!ht]
\centering
\includegraphics[width = 0.49\textwidth]{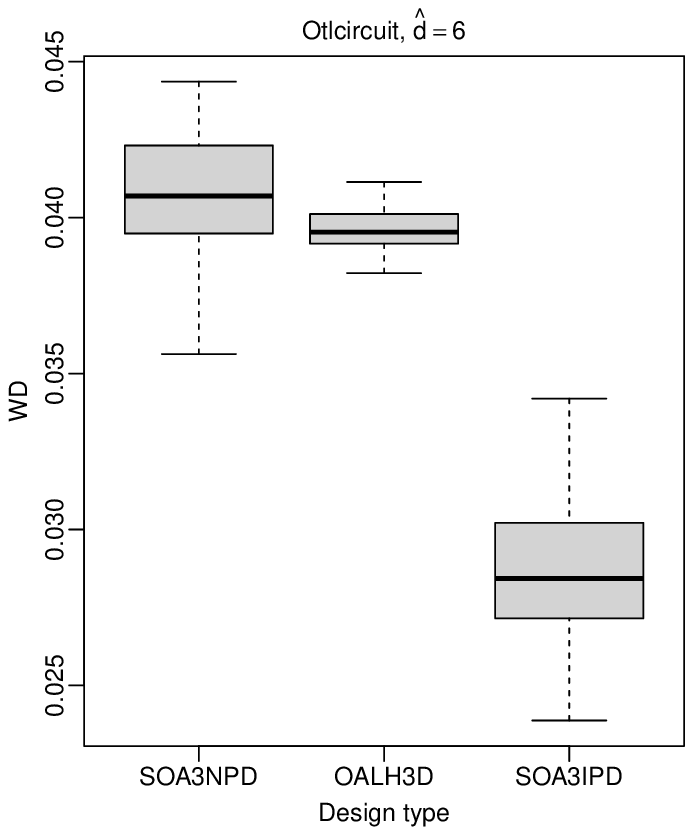}
\includegraphics[width = 0.49\textwidth]{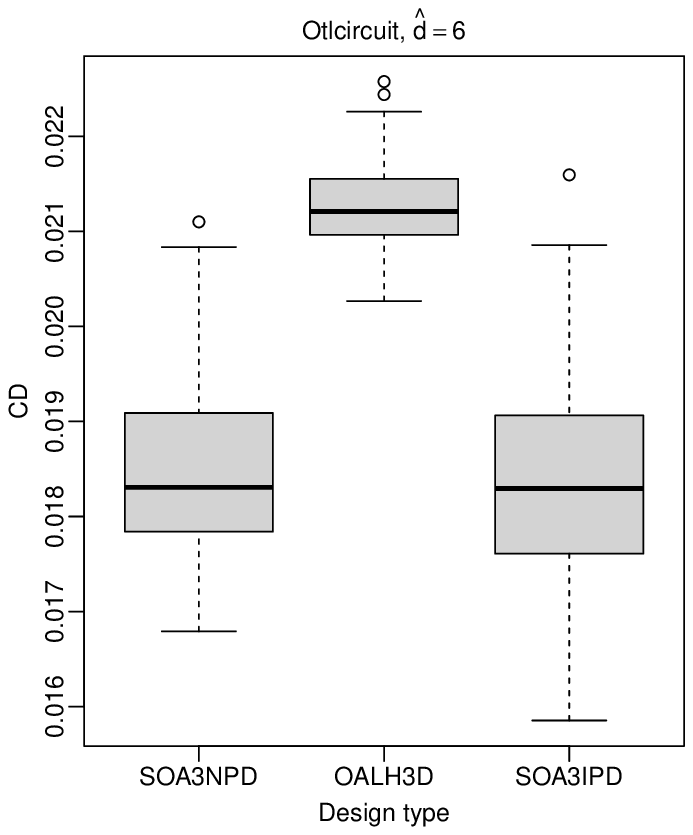}

\includegraphics[width = 0.49\textwidth]{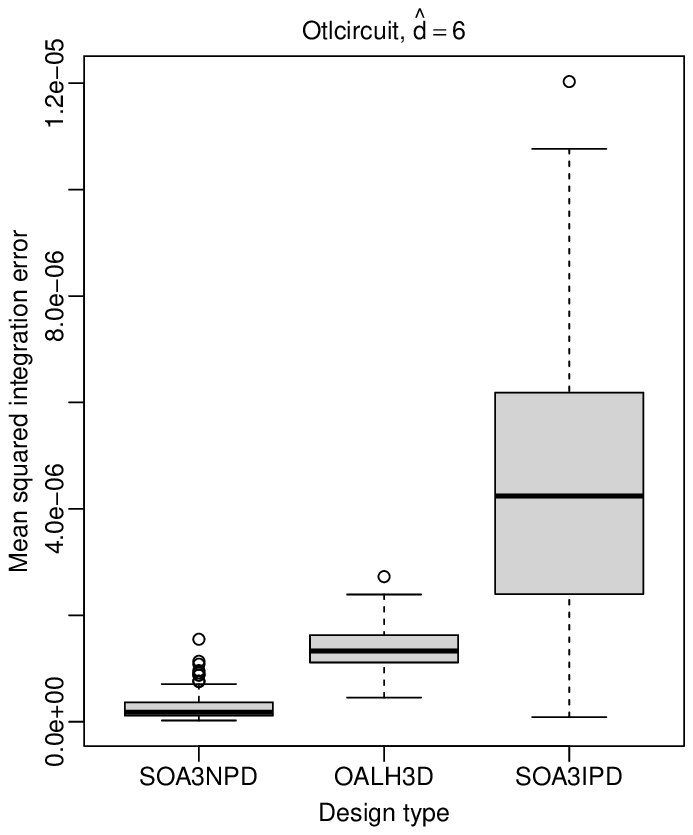}
\includegraphics[width = 0.49\textwidth]{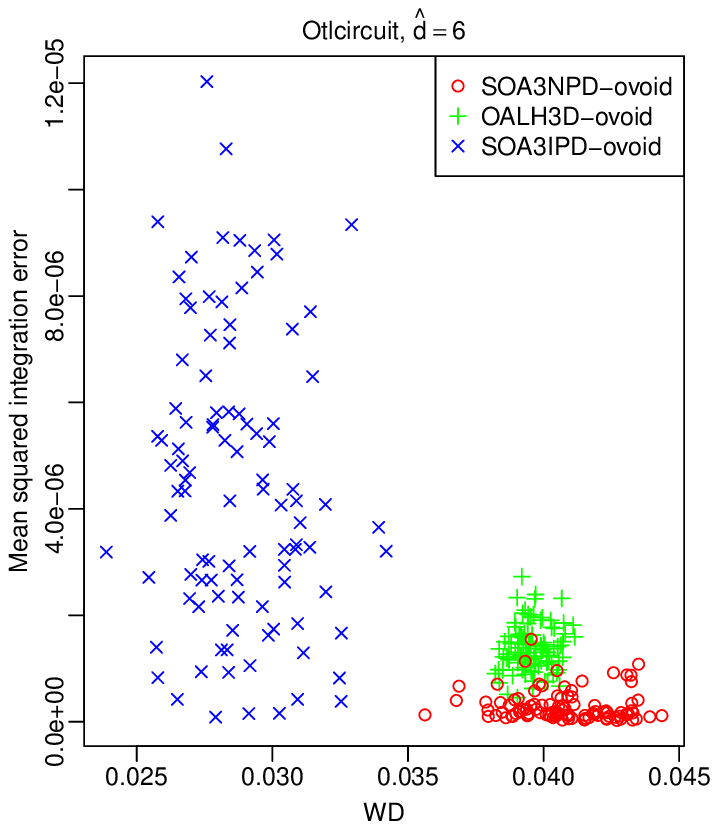}
\caption{Relationship between mean squared integration error, WD, CD, and design type for the six-dimensional Otlcircuit function, showing the boxplot for WD vs. design type (top-left), CD vs. design type (top-right), mean squared integration error vs. design type (bottom-left) and the plot for mean squared integration error vs. WD (bottom-right). 
\label{fig:WD:6}}
\end{figure}

\begin{figure}[!ht]
\centering
\includegraphics[width = 0.49\textwidth]{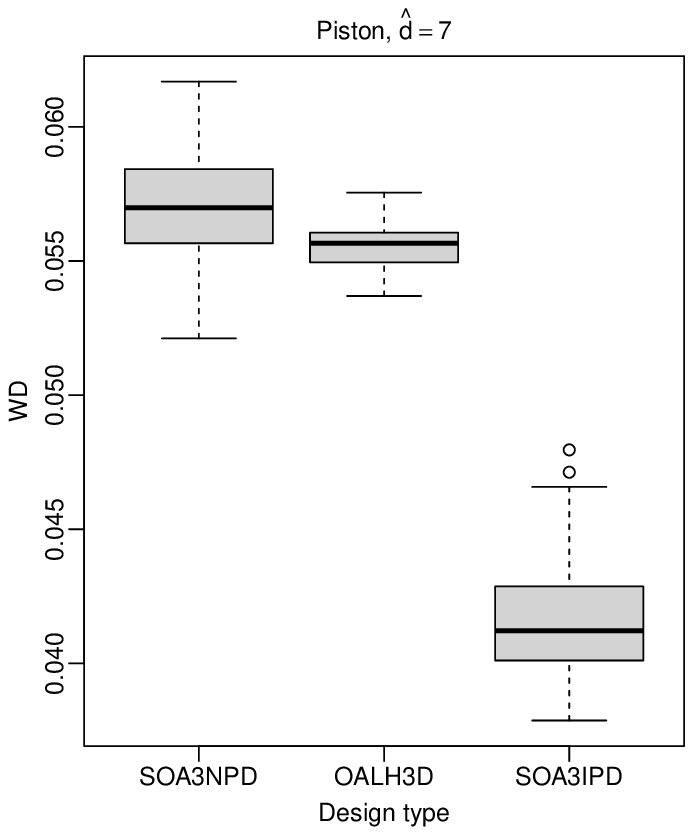}
\includegraphics[width = 0.49\textwidth]{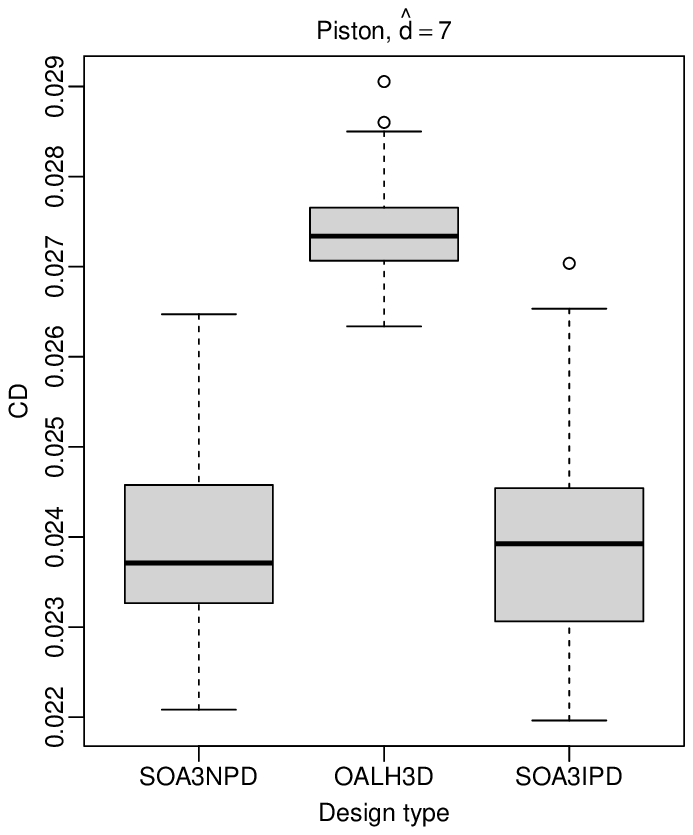}

\includegraphics[width = 0.49\textwidth]{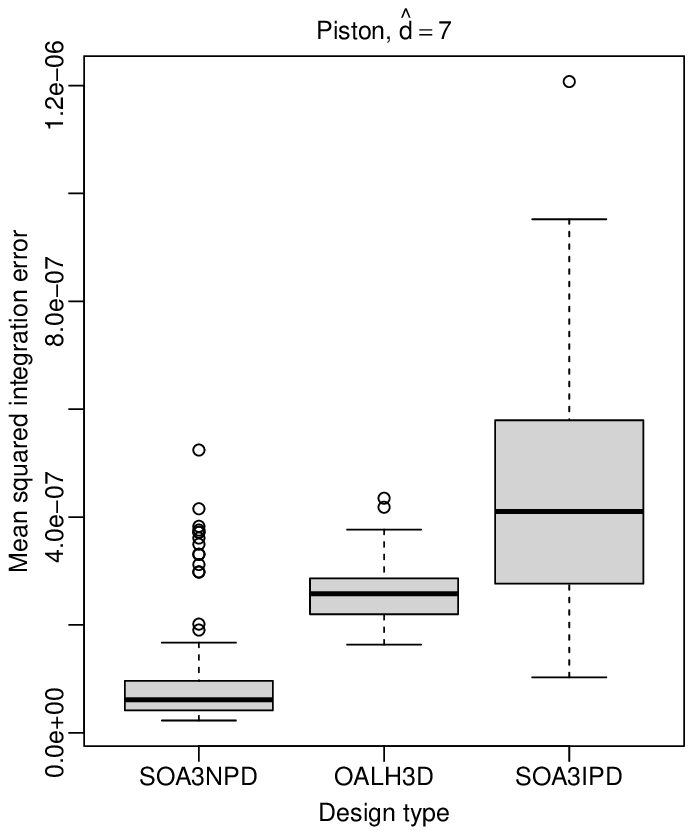}
\includegraphics[width = 0.49\textwidth]{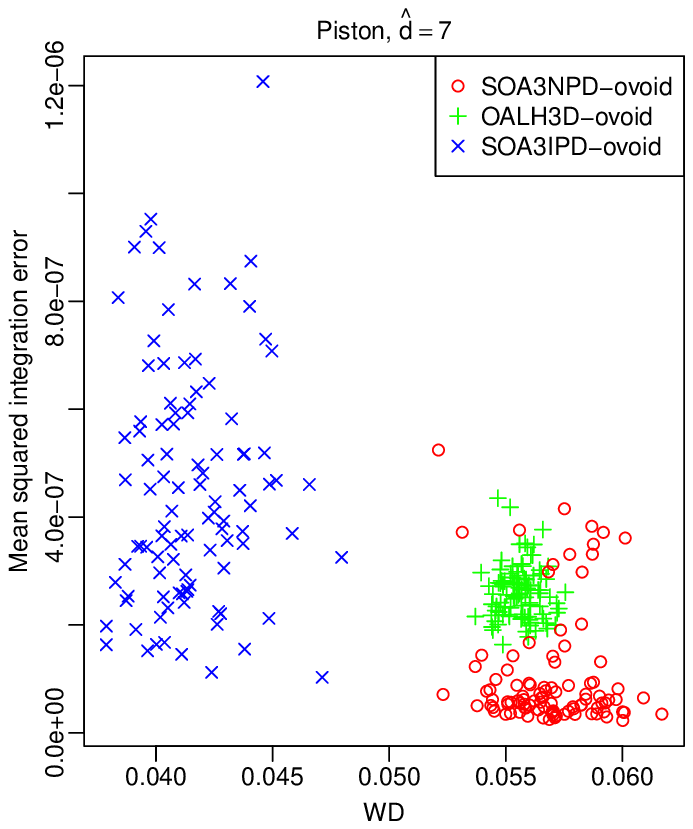}
\caption{Relationship between mean squared integration error, WD, CD, and design type for the seven-dimensional Piston function, showing the boxplot for WD vs. design type (top-left), CD vs. design type (top-right), mean squared integration error vs. design type (bottom-left) and the plot for mean squared integration error vs. WD (bottom-right). 
\label{fig:WD:7}}
\end{figure}

\begin{figure}[!ht]
\centering
\includegraphics[width = 0.49\textwidth]{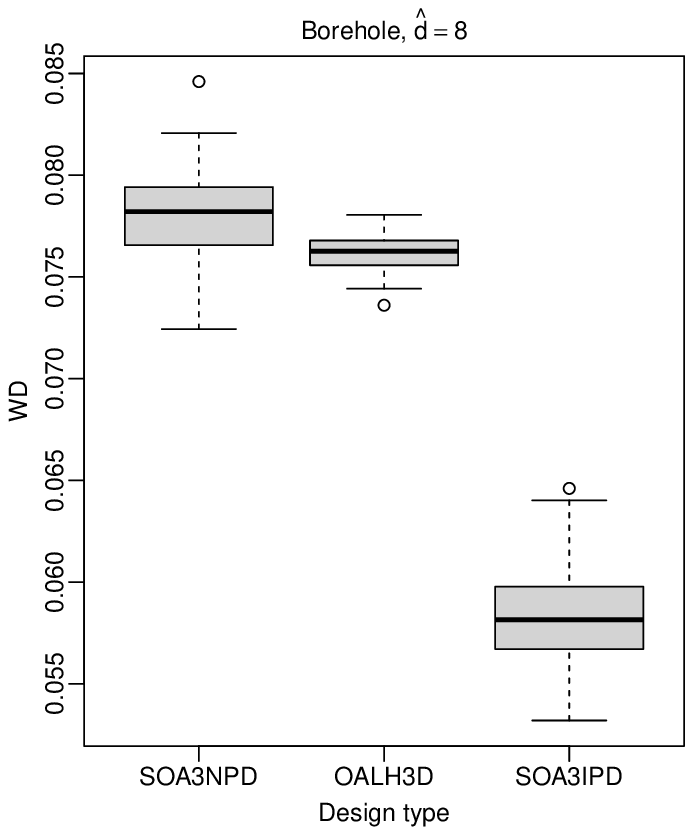}
\includegraphics[width = 0.49\textwidth]{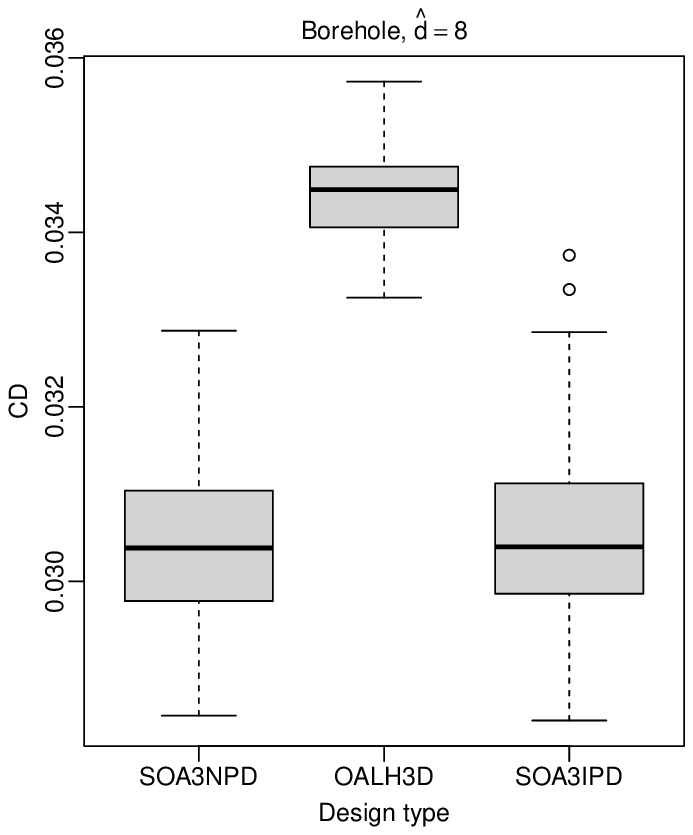}

\includegraphics[width = 0.49\textwidth]{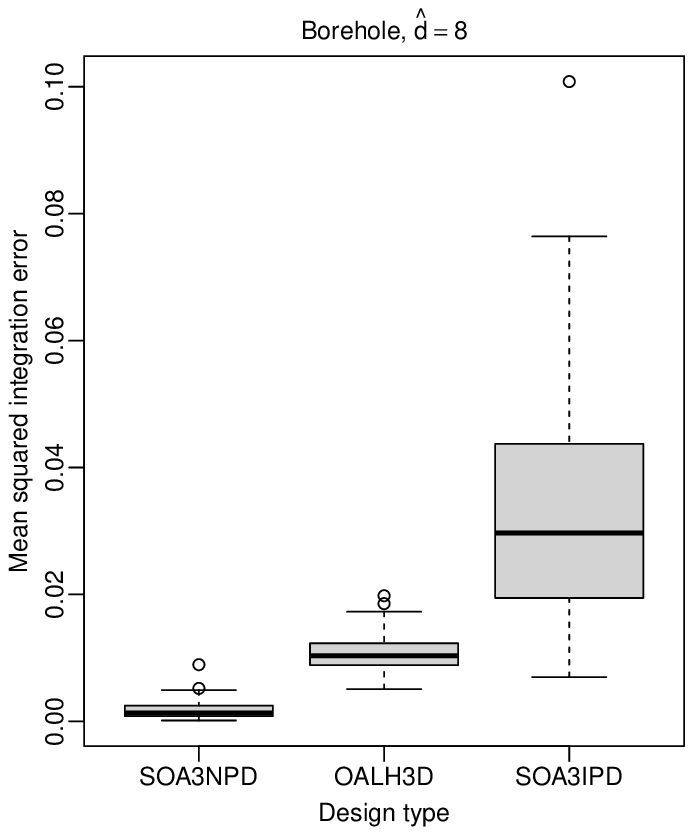}
\includegraphics[width = 0.49\textwidth]{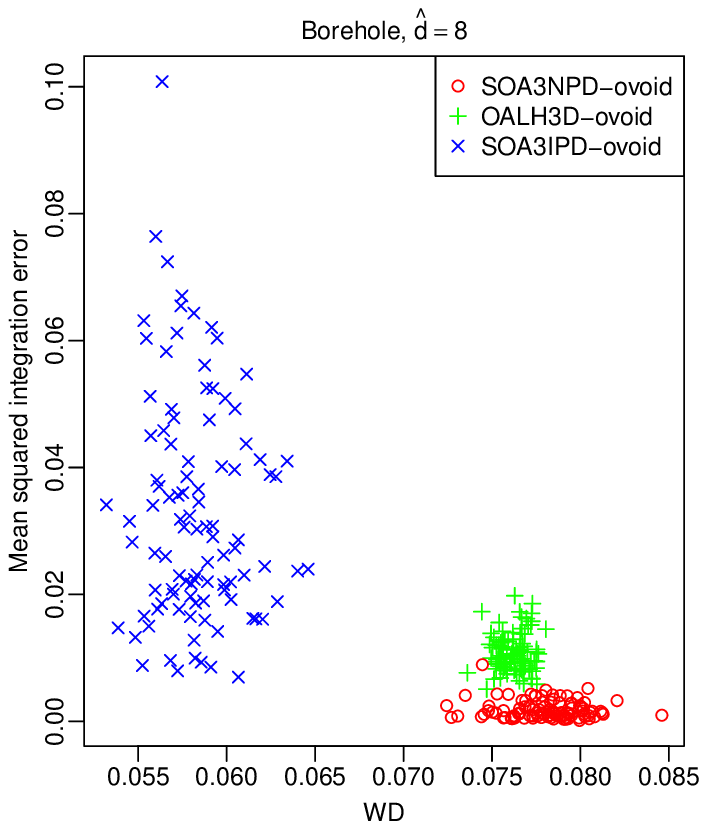}
\caption{Relationship between mean squared integration error, WD, CD, and design type for the eight-dimensional Borehole function, showing the boxplot for WD vs. design type (top-left), CD vs. design type (top-right), mean squared integration error vs. design type (bottom-left), and the plot for mean squared integration error vs. WD (bottom-right). 
\label{fig:WD:8}}
\end{figure}

Besides the four stratification criteria, WD is widely used to distinguish space-filling designs. 
To compare the ability of our ranking and the WD criterion to distinguish OADs and SOADs for the purpose of numerical integration, we independently construct 100 SOA3NPDs, 100 SOA3IPDs, and 100 OALH3D-ovoids with $n=5^4$, rank them using both methods, and quantify their performance in numerical integration. 
We note that, because of high variability, the performance of a particular design cannot be quantified without repetition. 
As the designs are fixed, we independently translate and reflect each design to generate 1000 variants using the following two steps: 
First, for $k=1,\ldots,d$, use $D_k + z_k/s - \lfloor D_k + z_k/s \rfloor$ to replace $D_k$, the $k$th dimension of the design, where the $z_k$'s are independently sampled from $\{0,\ldots,s-1\}$. 
Second, for $k=1,\ldots,d$, with probability one half we use $1-D_k$ to replace $D_k$. 
We then use the 1000 variants to estimate the mean outcome of four test functions. 
Because the WD criterion is invariant under translation and reflection, the two steps will not alter its WD value,
and because the 1000 variants can be viewed as reshufflings of the coarse levels of the design, 
a design is ranked the same as all its variants. 
We therefore measure the performance of each design by the mean squared integration error across its 1000 variants. 
Averaging over these variants reduces variability and permits a more stable comparison between designs.
Figures~\ref{fig:WD:5}--\ref{fig:WD:8} show the relationships between mean squared integration error, WD, CD, and design type for the 300 designs. 

According to our new ranking, the 100 SOA3NPDs are the best, followed by the 100 OALH3D-ovoids, and the 100 SOA3IPDs are the worst. 
From the bottom-left panels of the figures, we observe that most of the best 100 designs that have the smallest mean squared integration errors are SOA3NPDs, while most of the worst 100 designs are SOA3IPDs. 
This shows that using our ranking leads to the selection of relatively good designs. 
By contrast, as shown in the top-left panels, under the WD criterion, the 100 SOA3IPDs are preferred to the remaining 200 designs, 
indicating that we are likely to select a poor design when using the WD criterion. 
From the top-right panels, the CD criterion favors both SOA3NPDs and SOA3IPDs. 
Consequently, if we use the CD criterion to select designs, there is roughly a one-half probability that we will select a poor design. 
We thus conclude that, among the three types of designs, our new ranking is more informative than the WD and CD criteria. 
As shown in the bottom-right panels, within a given type of design, the WD criterion is not informative about which specific design is best, either.

\clearpage
\section{Proofs}\label{app:proofs}

\begin{proof}[Proof of Proposition~\ref{prop:decom}.]
Because \(E(f(D_i)) = \mu\) for any \(i\), \( E \hat\mu = \sum_{i=1}^n (\mu/n) = \mu \). 

For any \(U \neq V\), if $U \setminus V \neq \emptyset$, let $k$ be an arbitrary element of $U \setminus V$. 
Integrating over the $k$th dimension shows that \(E( f_U(D_i) f_V(D_j) ) = 0\). 
Otherwise, there is a $k \in V \setminus U$, and integrating over the $k$th dimension gives \(E( f_U(D_i) f_V(D_j) ) = 0\). 
Therefore, 
\begin{eqnarray*} 
  \text{var}(\hat\mu) 
&=& E \left( ( \hat\mu - \mu )^2 \right) \\
&=& E \left\{ \left( \sum_{i=1}^n \sum_{|U|>0} f_U(D_i) /n \right)^2 \right\} \\
&=& E \left\{ \sum_{|U|>0} \sum_{|V|>0} \sum_{i=1}^n \sum_{j=1}^n f_U(D_i) f_V(D_j) /n^2 \right\} \\
&=& E \left\{ \sum_{|U|>0} \sum_{i=1}^n \sum_{j=1}^n f_U(D_i) f_U(D_j) /n^2 \right\} \\
&=& \sum_{|U|>0} \rho_U .
\end{eqnarray*} 
By the definition of \(\bar\rho_p\), 
\[ \text{var}(\hat\mu) = \sum_{p>0} \bar \rho_p , \]
which completes the proof.  
\end{proof}

\begin{proof}[Proof of Lemma~\ref{lem:tilde:4}.]
Let $h_z(x)=(\lfloor xz\rfloor+1/2)/z$ for $x\in[0,1)$.
By symmetry about the cell midpoint and direct integration, we have 
\[ s_k \int_{\lfloor x_k s_k \rfloor/s_k}^{(\lfloor x_k s_k \rfloor+1)/s_k}
(y_k-h_{s_k}(x_k))^t dy_k = 0 \]
for $t=1$ and $t=3$, and 
\begin{eqnarray*}
s_k \int_{\lfloor x_k s_k \rfloor/s_k}^{(\lfloor x_k s_k \rfloor+1)/s_k} (y_k-h_{s_k}(x_k))^2 dy_k
&=& s_k^{-2}/12, \\
s_k \int_{\lfloor x_k s_k \rfloor/s_k}^{(\lfloor x_k s_k \rfloor+1)/s_k} (y_k-h_{s_k}(x_k))^4 dy_k
&=& s_k^{-4}/80.
\end{eqnarray*}

Because the fourth derivatives of \(f\) are bounded, Taylor expansion of \(f_U(y)\) about \((h_{s_1}(x_1),\ldots,h_{s_d}(x_d))\) gives 
\begin{eqnarray*}
&& \tilde \sigma_{U,s_1,\ldots,s_d}^2 \\
&=& \sigma_U^2 - \int_{[0,1]^d} \left\{ \prod_{k=1}^d s_k \int_{\lfloor x_k s_k \rfloor = \lfloor y_k s_k \rfloor, k=1,\ldots,d} f_U(y)^2 dy \right. \\
&& \left. - \left( \prod_{k=1}^d s_k \int_{\lfloor x_k s_k \rfloor = \lfloor y_k s_k \rfloor, k=1,\ldots,d} f_U(y) dy \right)^2 \right\} dx \\
&=& \sigma_U^2 
- \sum_{k \in U} \frac{s_k^{-2}}{12} \int_{[0,1]^d} f_{U,k}^{\prime}(h_{s_1}(x_1),\ldots,h_{s_d}(x_d))^2 dx \\
&& - \sum_{k \in U} s_k^{-4} \int_{[0,1]^d} \left\{ \frac{1}{720} f_{U,k,k}^{\prime\prime}(h_{s_1}(x_1),\ldots,h_{s_d}(x_d))^2 \right. \\
&& \left. + \frac{1}{240} f_{U,k}^{\prime}(h_{s_1}(x_1),\ldots,h_{s_d}(x_d)) f_{U,k,k,k}^{\prime\prime\prime}(h_{s_1}(x_1),\ldots,h_{s_d}(x_d)) \right\} dx \\
&& - \sum_{k,l \in U, k<l} \frac{s_k^{-2}s_l^{-2}}{144} \int_{[0,1]^d} \left\{ f_{U,k,l}^{\prime\prime}(h_{s_1}(x_1),\ldots,h_{s_d}(x_d))^2 \right. \\
&& \quad + f_{U,k}^{\prime}(h_{s_1}(x_1),\ldots,h_{s_d}(x_d)) f_{U,k,l,l}^{\prime\prime\prime}(h_{s_1}(x_1),\ldots,h_{s_d}(x_d)) \\
&& \quad \left. + f_{U,l}^{\prime}(h_{s_1}(x_1),\ldots,h_{s_d}(x_d)) f_{U,k,k,l}^{\prime\prime\prime}(h_{s_1}(x_1),\ldots,h_{s_d}(x_d))
\right\} dx \\
&& + o\left(\left(\min_{k \in U}s_k\right)^{-4}\right).
\end{eqnarray*}

To express these terms as integrals of derivatives evaluated at \(x\),
we again use Taylor expansion within each cell.
For any \(k \in U\),
\begin{eqnarray*}
&& \int_{[0,1]^d} f_{U,k}^{\prime}(x)^2 dx \\
&=& \int_{[0,1]^d}
f_{U,k}^{\prime}(h_{s_1}(x_1),\ldots,h_{s_d}(x_d))^2 dx \\
&& + \sum_{l \in U} \frac{s_l^{-2}}{12}
\int_{[0,1]^d}
\left\{
f_{U,k,l}^{\prime\prime}(h_{s_1}(x_1),\ldots,h_{s_d}(x_d))^2
\right. \\
&& \quad \left.
+ f_{U,k}^{\prime}(h_{s_1}(x_1),\ldots,h_{s_d}(x_d))
f_{U,k,l,l}^{\prime\prime\prime}(h_{s_1}(x_1),\ldots,h_{s_d}(x_d))
\right\} dx \\
&& + o\left(\left(\min_{l \in U}s_l\right)^{-2}\right).
\end{eqnarray*}
Consequently,
\begin{eqnarray*}
&& \int_{[0,1]^d}
f_{U,k}^{\prime}(h_{s_1}(x_1),\ldots,h_{s_d}(x_d))^2 dx \\
&=& \int_{[0,1]^d} f_{U,k}^{\prime}(x)^2 dx - \sum_{l \in U} \frac{s_l^{-2}}{12}
\int_{[0,1]^d}
\left\{
f_{U,k,l}^{\prime\prime}(x)^2
+ f_{U,k}^{\prime}(x) f_{U,k,l,l}^{\prime\prime\prime}(x)
\right\} dx  + o\left(\left(\min_{l \in U}s_l\right)^{-2}\right).
\end{eqnarray*}
Substituting this formula, we have 
\begin{eqnarray*}
&& \tilde \sigma_{U,s_1,\ldots,s_d}^2 \\
&=& \sigma_U^2
- \sum_{k \in U} \frac{s_k^{-2}}{12}
\int_{[0,1]^d} f_{U,k}^{\prime}(x)^2 dx \\
&& + \sum_{k,l \in U} \frac{s_k^{-2}s_l^{-2}}{144}
\int_{[0,1]^d}
\left\{
f_{U,k,l}^{\prime\prime}(x)^2
+ f_{U,k}^{\prime}(x) f_{U,k,l,l}^{\prime\prime\prime}(x)
\right\} dx \\
&& - \sum_{k \in U} s_k^{-4}
\int_{[0,1]^d}
\left\{
\frac{1}{720} f_{U,k,k}^{\prime\prime}(x)^2
+ \frac{1}{240} f_{U,k}^{\prime}(x) f_{U,k,k,k}^{\prime\prime\prime}(x)
\right\} dx \\
&& - \sum_{k,l \in U, k<l} \frac{s_k^{-2}s_l^{-2}}{144}
\int_{[0,1]^d}
\left\{
f_{U,k,l}^{\prime\prime}(x)^2
+ f_{U,k}^{\prime}(x) f_{U,k,l,l}^{\prime\prime\prime}(x)
+ f_{U,l}^{\prime}(x) f_{U,k,k,l}^{\prime\prime\prime}(x)
\right\} dx \\
&& + o\left(\left(\min_{k \in U}s_k\right)^{-4}\right) \\
&=& \sigma_U^2
- \sum_{k \in U} \frac{s_k^{-2}}{12}
\int_{[0,1]^d} f_{U,k}^{\prime}(x)^2 dx \\
&& + \sum_{k \in U} s_k^{-4}
\left\{
\frac{1}{180} \int_{[0,1]^d} f_{U,k,k}^{\prime\prime}(x)^2 dx
+ \frac{1}{360} \int_{[0,1]^d}
f_{U,k}^{\prime}(x) f_{U,k,k,k}^{\prime\prime\prime}(x) dx
\right\} \\
&& + \sum_{k,l \in U, k<l} \frac{s_k^{-2}s_l^{-2}}{144}
\int_{[0,1]^d} f_{U,k,l}^{\prime\prime}(x)^2 dx 
 + o\left(\left(\min_{k \in U}s_k\right)^{-4}\right) \\
&=& \sigma_U^2
- \sum_{k \in U} s_k^{-2} \tau^2_{U,k} \\
&& + \sum_{k \in U} s_k^{-4}
\left\{
\frac{1}{180} \int_{[0,1]^d} f_{U,k,k}^{\prime\prime}(x)^2 dx
+ \frac{1}{360} \int_{[0,1]^d}
f_{U,k}^{\prime}(x) f_{U,k,k,k}^{\prime\prime\prime}(x) dx
\right\} \\
&& + \sum_{k,l \in U, k<l} s_k^{-2}s_l^{-2} \gamma^2_{U,k,l}
+ o\left(\left(\min_{k \in U}s_k\right)^{-4}\right),
\end{eqnarray*}
which completes the proof.
\end{proof}

\begin{proof}[Proof of Lemma~\ref{lem:inte}.]
When $j\neq i$, because the columns have been randomly shuffled, the conditional density of $D_{j,U}$ given $D_{i,U}$ is 
\( c_p(\bm{a})  /\{n(n-1)\} \prod_{k \in U} (m_{z_k}^{-1} - m_{z_k+1}^{-1})^{-1} \)
in the region \( \lfloor D_{i,k} m_{z_k} \rfloor = \lfloor D_{j,k} m_{z_k} \rfloor \) and \( \lfloor D_{i,k} m_{z_k+1} \rfloor \neq \lfloor D_{j,k} m_{z_k+1} \rfloor \) 
for any $k \in U$ such that $z_k \neq g$
and \( \lfloor D_{i,k} m_{z_k} \rfloor = \lfloor D_{j,k} m_{z_k} \rfloor \)
for any $k \in U$ such that $z_k = g$. 
Therefore, for $U \neq \emptyset$, 
\begin{eqnarray*}
&& E(f_U(D_i)f_U(D_j)) \\
&=& \sum_{0 \leq z_k \leq g \text{ for } k \in U, \, z_k = 0 \text{ for } k \notin U} c_p(\bm{a}) 
\{n(n-1)\}^{-1} 
\prod_{r=0}^g (m_{r}^{-1} - m_{r+1}^{-1})^{-a_r(\bm{z})} \\
&& \sum_{y_k \in \{0,1\}, \, y_k = 0 \text{ for } k \notin U \text{ or } z_k=g} (-1)^{\sum_{k \in U} y_k} \left( \prod_{k \in U} m_{z_k+y_k} \right)^{-1} \tilde \sigma^2_{U,m_{z_1+y_1},\ldots,m_{z_d+y_d}} . 
\end{eqnarray*}
Therefore, 
\begin{eqnarray*}
\rho_U &=& E \sum_{i} f_U(D_i) \sum_{j} f_U(D_j) /n^2 \\
&=& \sigma^2_U/n + \sum_{i\neq j} E(f_U(D_i)f_U(D_j)) /n^2 \\
&=& \sigma^2_U/n + \sum_{0 \leq z_k \leq g \text{ for } k \in U, \, z_k = 0 \text{ for } k \notin U} c_p(\bm{a})  \prod_{r=0}^g (m_{r}^{-1} - m_{r+1}^{-1})^{-a_r(\bm{z})} \\
&& \sum_{y_k \in \{0,1\}, \, y_k = 0 \text{ for } k \notin U \text{ or } z_k=g} (-1)^{\sum_{k \in U} y_k} \left( \prod_{k \in U} m_{z_k+y_k} \right)^{-1} \tilde \sigma^2_{U,m_{z_1+y_1},\ldots,m_{z_d+y_d}} /n^2, 
\end{eqnarray*}
which completes the proof.   
\end{proof}

\begin{proof}[Proof of Theorem~\ref{thm:var:LH}.]
We have $g=1$ and $m_1=n$.
When $|U|=1$, we have $c_1(0) = n(n-1)$ and $c_1(1) = 0$.  
Then 
\begin{eqnarray*} 
\rho_{U} &=& \sigma^2_{U}/n + n(n-1) (1-1/n)^{-1} (-1) n^{-1} \tilde \sigma^2_{U,n} /n^2 \\
&=& \sigma^2_{U}/n - \tilde \sigma^2_{U,n} /n \\
&=& n^{-3} \tau^2_{U} + O(n^{-5}) 
\end{eqnarray*} 
and thus \(\bar \rho_1 = n^{-3} \bar \tau^2_1 + O(n^{-5})\). 

When $|U|=p>1$, we have $c_p(0) = n(n-1)$ and all other $c_p(\cdot)$'s are zero.  
Therefore, 
\begin{eqnarray*}
\rho_{U} &=& \sigma^2_{U}/n + n(n-1) (1-1/n)^{-p} (-1)^p n^{-p} \tilde \sigma^2_{U,n,\ldots,n} /n^2 \\
&=& \sigma^2_{U}/n + \tilde \sigma^2_{U,n,\ldots,n} O(n^{-p}) \\
&=& n^{-1} \sigma^2_{U} + O(n^{-p}) 
\end{eqnarray*}
and thus \(\bar \rho_p = n^{-1} \bar \sigma^2_p + O(n^{-p})\). 
\end{proof}

\begin{proof}[Proof of Theorem~\ref{thm:var:OA:nc}.]
We have $g=1$ and $m_1=s$. 
When $|U|=p \leq t$, we have $c_p(p) = n(n/s^p-1)$ 
and $c_p(q) = n^2/s^q (1-1/s)^{p - q}$ if $q < p$. 
Therefore, 
\begin{eqnarray*}
\rho_{U} &=& \sigma^2_{U}/n + \sum_{z_k\in\{0,1\}\text{ for }k\in U,\,z_k=0\text{ for }k\notin U} n^2/s^{a_1} (1-1/s)^{p - a_1} (1-1/s)^{-p+a_1}  (1/s)^{-a_1} \\&& (-1)^{p-a_1} s^{-p} \tilde \sigma^2_{U,s,\ldots,s} /n^2 
- n (1/s)^{-p} s^{-p}  \tilde \sigma^2_{U, s,\ldots,s}  /n^2 \\
&=& \sigma^2_{U}/n 
+ \sum_{z_k\in\{0,1\}\text{ for }k\in U,\,z_k=0\text{ for }k\notin U} (-1)^{p-a_1} s^{-p} \tilde \sigma^2_{U,s,\ldots,s}  
- \tilde \sigma^2_{U,s,\ldots,s} /n \\
&=& \sigma^2_{U}/n - \tilde \sigma^2_{U,s,\ldots,s} /n \\
&=& \sum_{k \in U} s^{-2} n^{-1} \tau^2_{U,k}
+ O(s^{-4}n^{-1}) 
\end{eqnarray*}
and thus \(\bar \rho_p = s^{-2} n^{-1} \bar \tau^2_p + O(s^{-4}n^{-1}) \). 

When $|U|=p > t$, we have $c_p(q) = 0$ if $q > t$ 
and $c_p(q) = O( n^2/s^q ) $ if $q \leq t$. 
Therefore, 
\begin{eqnarray*}
\rho_{U} &=& \sigma^2_{U}/n 
+ \sum_{z_k\in\{0,1\}\text{ for }k\in U,\,z_k=0\text{ for }k\notin U, \, q=a_1(\bm{z})\leq t} O( n^2/s^q ) \\
&&  (1-1/s)^{-p+q} (1/s)^{-q} (-1)^{p-q} s^{-p} \tilde \sigma^2_{U,s,\ldots,s} /n^2 \\
&=& \sigma^2_{U}/n + O(s^{t-p}n^{-1}) \\
&=& \sigma^2_{U}/n + O(s^{-1}n^{-1})
\end{eqnarray*}
and thus \(\bar \rho_p = n^{-1} \bar \sigma^2_p + O(s^{-1}n^{-1}) \). 
\end{proof}

\begin{proof}[Proof of Theorem~\ref{thm:var:OALH:nc}.]
We have $g=2$, $m_1=s$, and $m_2=n$. 
When $|U|=1$, we have $c_1(0,0) = n(n-n/s)$, $c_1(1,0) = n(n/s-1)$, and $c_1(0,1) = 0$.  
Therefore, 
\begin{eqnarray*}
\rho_{U} 
&=& \sigma^2_{U}/n + n(n-n/s) (1-1/s)^{-1} (-1) s^{-1} \tilde \sigma^2_{U,s} /n^2 \\
&& + n(n/s-1) (1/s-1/n)^{-1} \left( s^{-1} \tilde \sigma^2_{U,s} - n^{-1} \tilde \sigma^2_{U,n} \right) /n^2 \\
&=& \sigma^2_{U}/n - \tilde \sigma^2_{U,n} /n \\
&=& n^{-3} \tau^2_{U} + O(n^{-5}) 
\end{eqnarray*}
and thus \(\bar \rho_1 = n^{-3} \bar \tau^2_1 + O(n^{-5})\). 

When $|U|=p$ with $2 \leq p \leq t$, we have $c_p(p,0) = n(n/s^p-1)$,  
$c_p(q,0) = n^2/s^q (1-1/s)^{p - q}$ if $q < p$, 
and $c_p(q,r) = 0$ if $r>0$. 
Therefore, 
\begin{eqnarray*}
&& \rho_{U} \\
&=& \sigma^2_{U}/n 
+ \sum_{z_k\in\{0,1\}\text{ for }k\in U,\,z_k=0\text{ for }k\notin U} n^2/s^{a_1} (1-1/s)^{p - a_1} (1-1/s)^{-p+a_1}  (1/s-1/n)^{-a_1} \\
&& \sum_{y_k \in \{0,1\} \text{ for } z_k = 1, \, y_k=0 \text{ for } z_k=0} (-1)^{p-a_1-\sum_{z_k=1} y_k} s^{-p+\sum_{z_k=1} y_k} n^{-\sum_{z_k=1} y_k}  \tilde \sigma^2_{U,m_{1+y_1},\ldots,m_{1+y_d}} /n^2 \\
&& -n(1/s-1/n)^{-p} \sum_{y\in\{0,1\}^d,\,y_k=0\text{ for }k\notin U} (-1)^{|y|}s^{-p+|y|}n^{-|y|}  \tilde\sigma^2_{U,m_{1+y_1},\ldots,m_{1+y_d}}/n^2 \\
&=& \sigma^2_{U}/n 
+ \sum_{z_k\in\{0,1\}\text{ for }k\in U,\,z_k=0\text{ for }k\notin U} (-1)^{p-a_1} s^{-p} \tilde \sigma^2_{U,s,\ldots,s}  
+ O(s^{-p+1}n^{-1}) \\ 
&& \sum_{z_k\in\{0,1\}\text{ for }k\in U,\,z_k=0\text{ for }k\notin U} \sum_{y_k \in \{0,1\} \text{ for } z_k = 1, \, y_k=0 \text{ for } z_k=0} \left( \tilde \sigma^2_{U,m_{1+y_1},\ldots,m_{1+y_d}} - \tilde \sigma^2_{U,s,\ldots,s} \right) \\
&& - \tilde \sigma^2_{U,s,\ldots,s} /n \\
&=& \sigma^2_{U}/n + O(s^{-3}n^{-1}) - \tilde \sigma^2_{U,s,\ldots,s} /n \\
&=& \sum_{k \in U} s^{-2} n^{-1} \tau^2_{U,k}
+ O(s^{-3}n^{-1}) 
\end{eqnarray*}
and thus \(\bar \rho_p = s^{-2} n^{-1} \bar \tau^2_p + O(s^{-3}n^{-1}) \). 

When $|U|=p > t$, we have $c_p(q,r) = 0$ if $q > t$ or $r>0$
and $c_p(q,0) = O( n^2/s^q ) $ if $q \leq t$. 
Therefore, 
\begin{eqnarray*}
&& \rho_{U} \\
&=& \sigma^2_{U}/n 
+ \sum_{z_k\in\{0,1\}\text{ for }k\in U,\,z_k=0\text{ for }k\notin U, \, q=a_1(\bm{z})\leq t} O( n^2/s^q )
 (1-1/s)^{-p+q} (1/s-1/n)^{-q} \\
&& \sum_{y_k \in \{0,1\} \text{ for } z_k = 1, \, y_k=0 \text{ for } z_k=0} (-1)^{p-q-\sum_{z_k=1} y_k} s^{-p+\sum_{z_k=1} y_k} n^{-\sum_{z_k=1} y_k}  \tilde \sigma^2_{U,m_{1+y_1},\ldots,m_{1+y_d}} /n^2 \\
&=& \sigma^2_{U}/n + O(s^{t-p}n^{-1}) \\
&=& \sigma^2_{U}/n + O(s^{-1}n^{-1})
\end{eqnarray*}
and thus \(\bar \rho_p = n^{-1} \bar \sigma^2_p + O(s^{-1}n^{-1}) \). 
\end{proof}

\begin{proof}[Proof of Theorem~\ref{thm:var:OA:wc}.]
We have $g=1$ and $m_1=s$. 
When $|U|=p \leq t$, we have $c_p(p) = n(n/s^p-1)$ 
and $c_p(q) = n^2/s^q (1-1/s)^{p - q}$ if $q < p$. 
Therefore, 
\begin{eqnarray*}
&& \rho_{U} \\
&=& \sigma^2_{U}/n 
 + \sum_{z_k\in\{0,1\}\text{ for }k\in U,\,z_k=0\text{ for }k\notin U} n^2/s^{a_1} (1-1/s)^{p - a_1} (1-1/s)^{-p+a_1} \\
&&   (1/s)^{-a_1} (-1)^{p-a_1} s^{-p}\tilde \sigma^2_{U,s,\ldots,s} /n^2 
- n (1/s)^{-p} s^{-p} \tilde \sigma^2_{U, s,\ldots,s}  /n^2 \\
&=& \sigma^2_{U}/n 
+ \sum_{z_k\in\{0,1\}\text{ for }k\in U,\,z_k=0\text{ for }k\notin U} (-1)^{p-a_1} s^{-p} \tilde \sigma^2_{U,s,\ldots,s}  
- \tilde \sigma^2_{U,s,\ldots,s} /n \\
&=& \sigma^2_{U}/n - \tilde \sigma^2_{U,s,\ldots,s} /n \\
&=& \sum_{k \in U} s^{-2} n^{-1} \tau^2_{U,k}
+ O(s^{-3}n^{-1}) 
\end{eqnarray*}
and thus \(\bar \rho_p = s^{-2} n^{-1} \bar \tau^2_p + O(s^{-3}n^{-1})  \). 

When $|U|=p > t$, we have 
$c_p(q) = n^2/s^{q} + O(n^2/s^{q+1}) $ if $q \leq t$, 
$c_p(t+1) = n + o(n)$, 
and $c_p(q) = o(n)$ if $q \geq t+2$. 
Therefore, 
\begin{eqnarray*}
&& \rho_{U}  \\
&=& \sigma^2_{U}/n \\
&& + \sum_{z_k\in\{0,1\}\text{ for }k\in U,\,z_k=0\text{ for }k\notin U, \, q=a_1(\bm{z})\leq t} \{ n^2/s^{q} + O(n^2/s^{q+1}) \}
 (1-1/s)^{-p+q} (1/s)^{-q} (-1)^{p-q} \\ 
&& \{ s^{-p} \tilde \sigma^2_{U,s,\ldots,s} + O(s^{-p-1}) \} /n^2 \\
&& + \sum_{z_k\in\{0,1\}\text{ for }k\in U,\,z_k=0\text{ for }k\notin U, \, q=a_1(\bm{z})=t+1} \{ n + o(n) \}
 (1-1/s)^{-p+q} (1/s)^{-q}  (-1)^{p-q}  \\
&& \{ s^{-p} \tilde \sigma^2_{U,s,\ldots,s} + O(s^{-p-1}) \} /n^2 \\
&& + \sum_{z_k\in\{0,1\}\text{ for }k\in U,\,z_k=0\text{ for }k\notin U, \, q=a_1(\bm{z})\geq t+2} \{ o(n) \}
 (1-1/s)^{-p+q} (1/s)^{-q}  (-1)^{p-q} O(s^{-p}) /n^2 \\
&=& \sigma^2_{U}/n + o(n^{-1})
\end{eqnarray*}
and thus 
\(\bar \rho_p = n^{-1} \bar \sigma^2_p + o(n^{-1}) \). 
\end{proof}

\begin{proof}[Proof of Theorem~\ref{thm:var:OALH:wc}.]
We have $g=2$, $m_1=s$, and $m_2=n$. 
When $|U|=1$, we have $c_1(0,0) = n(n-n/s)$, $c_1(1,0) = n(n/s-1)$, and $c_1(0,1) = 0$.  
Therefore, 
\begin{eqnarray*}
\rho_{U} 
&=& \sigma^2_{U}/n + n(n-n/s) (1-1/s)^{-1} (-1) s^{-1} \tilde \sigma^2_{U,s} /n^2 \\
&& + n(n/s-1) (1/s-1/n)^{-1} ( s^{-1} \tilde \sigma^2_{U,s} - n^{-1} \tilde \sigma^2_{U,n} ) /n^2 \\
&=& \sigma^2_{U}/n - \tilde \sigma^2_{U,n} /n \\
&=& n^{-3} \tau^2_{U} + O(n^{-5}) 
\end{eqnarray*}
and thus \(\bar \rho_1 = n^{-3} \bar \tau^2_1 + O(n^{-5})\). 

When $|U|=p$ with $2 \leq p \leq t$, we have $c_p(p,0) = n(n/s^p-1)$,  
$c_p(q,0) = n^2/s^q (1-1/s)^{p - q}$ if $q < p$, 
and $c_p(q,r) = 0$ if $r>0$. 
Therefore, 
\begin{eqnarray*}
&& \rho_{U} \\
&=& \sigma^2_{U}/n \\
&& +  \sum_{z_k\in\{0,1\}\text{ for }k\in U,\,z_k=0\text{ for }k\notin U} n^2/s^{a_1} (1-1/s)^{p - a_1} (1-1/s)^{-p+a_1}  (1/s-1/n)^{-a_1} \\
&& \sum_{y_k \in \{0,1\} \text{ for } z_k = 1, \, y_k=0 \text{ for } z_k=0} (-1)^{p-a_1-\sum_{z_k=1} y_k} s^{-p+\sum_{z_k=1} y_k} n^{-\sum_{z_k=1} y_k}  \tilde \sigma^2_{U,m_{1+y_1},\ldots,m_{1+y_d}} /n^2 \\
&& -n(1/s-1/n)^{-p} \sum_{y\in\{0,1\}^d,\,y_k=0\text{ for }k\notin U}  (-1)^{|y|}s^{-p+|y|}n^{-|y|}  \tilde\sigma^2_{U,m_{1+y_1},\ldots,m_{1+y_d}}/n^2 \\
&=& \sigma^2_{U}/n 
+  \sum_{z_k\in\{0,1\}\text{ for }k\in U,\,z_k=0\text{ for }k\notin U} (-1)^{p-a_1} s^{-p} \tilde \sigma^2_{U,s,\ldots,s} 
+ O(s^{-p+1}n^{-1}) \\
&&  \sum_{z_k\in\{0,1\}\text{ for }k\in U,\,z_k=0\text{ for }k\notin U}  \sum_{y_k \in \{0,1\} \text{ for } z_k = 1, \, y_k=0 \text{ for } z_k=0} \left( \tilde \sigma^2_{U,m_{1+y_1},\ldots,m_{1+y_d}} - \tilde \sigma^2_{U,s,\ldots,s} \right) \\
&& - \tilde \sigma^2_{U,s,\ldots,s} /n \\
&=& \sigma^2_{U}/n + O(s^{-3}n^{-1}) - \tilde \sigma^2_{U,s,\ldots,s} /n \\
&=& \sum_{k \in U} s^{-2} n^{-1} \tau^2_{U,k}
+ O(s^{-3}n^{-1}) 
\end{eqnarray*}
and thus \(\bar \rho_p = s^{-2} n^{-1} \bar \tau^2_p + O(s^{-3}n^{-1}) \). 

When $|U|=p > t$, we have $c_p(q,r) = 0$ if $r>0$, 
$c_p(q,0) = n^2/s^{q} + O(n^2/s^{q+1}) $ if $q \leq t$, 
$c_p(t+1,0) = n + o(n)$, 
and $c_p(q,0) = o(n)$ if $q \geq t+2$. 
Therefore, 
\begin{eqnarray*}
&& \rho_{U} \\
&=& \sigma^2_{U}/n \\
&& + \sum_{z_k\in\{0,1\}\text{ for }k\in U,\,z_k=0\text{ for }k\notin U, \, q=a_1(\bm{z})\leq t}  \{ n^2/s^q + O(n^2/s^{q+1}) \} \\
&&
 (1-1/s)^{-p+q} (1/s-1/n)^{-q} (-1)^{p-q} s^{-p} \tilde \sigma^2_{U,s,\ldots,s} /n^2 \\
&& +  \sum_{z_k\in\{0,1\}\text{ for }k\in U,\,z_k=0\text{ for }k\notin U, \, q=a_1(\bm{z})= t+1} \{ n + o(n) \} \\
&&  (1-1/s)^{-p+q} (1/s-1/n)^{-q} (-1)^{p-q} s^{-p} \tilde \sigma^2_{U,s,\ldots,s} /n^2 \\
&& +  \sum_{z_k\in\{0,1\}\text{ for }k\in U,\,z_k=0\text{ for }k\notin U, \, q=a_1(\bm{z}) \geq t+2} o(n) \\
&&  (1-1/s)^{-p+q} (1/s-1/n)^{-q}  (-1)^{p-q} s^{-p} \tilde \sigma^2_{U,s,\ldots,s} /n^2 \\
&& + O(s^{-1}n^{-1}) \\
&=& \sigma^2_{U}/n + o(n^{-1})
\end{eqnarray*}
and thus 
\(\bar \rho_p = n^{-1} \bar \sigma^2_p + o(n^{-1}) \). 
\end{proof}

\begin{proof}[Proof of Lemma~\ref{lem:eta:RH}.]
Let $A$ be the matrix such that $X = L(A)$, where $X$ is the Rao--Hamming array. 
Then the rows of the Rao--Hamming array can be expressed as 
\( X(u) = u^T A \)
using arithmetic in the finite field $\mathbb F_s$ with $u\in\mathbb F_s^3$. 
For a column set $U$, the row $X(v)$ agrees with $X(u)$ on $U$ if and only if
\( (u-v)^{\mathsf T} A_U=0 \). 
Consequently, when \(|U|=p\geq3\), $\eta_{i,U} = s-1$ if $A_U$ has rank two and $\eta_{i,U} = 0$ otherwise. 
On the other hand, for any two different columns of $A$, there are $s+1$ linear combinations of them in $A$. 
Therefore, for any two different columns of $A$, there are exactly $s-1$ other vectors that can be expressed as a linear combination of them. 
Therefore, after shuffling the columns, the probability that $\eta_{i,U} = s-1$ is 
\[ \frac{(s-1)!/(s-p+1)!/(p-2)! }{ (s^2+s-1)!/(s^2+s-p+1)!/(p-2)! } = s^{2-p} + O(s^{1-p}). \] 
Consequently, $\bar\eta_p(X)=s^{3-p}+O(s^{2-p})$ for fixed $p\geq 3$. 

Let $A$ be the matrix such that $X = L(A)$, where $X$ is the SOA2 array. 
Then the rows of the SOA2 array can be expressed as 
\( X(u) = u^T A \)
using arithmetic in the finite field $\mathbb F_s$ with $u\in\mathbb F_s^3$. 
For a column set $U$, the row $X(v)$ agrees with $X(u)$ on $U$ if and only if
\( (u-v)^{\mathsf T} A_U=0 \). 
Consequently, when \(|U|=p\geq3\), $\eta_{i,U} = s-1$ if $A_U$ has rank two and $\eta_{i,U} = 0$ otherwise. 
When $p>3$, $A_U$ has rank two if and only if either all its columns can be expressed as $(1,z,s-1)$ with $z \in \mathbb{F}_s$, or all its columns can be expressed as $(1,s-1,z)$ with $z \in \mathbb{F}_s$. 
When $p=3$, $A_U$ has rank two in the additional case where its columns can be expressed as $(1,z,s-1)$, $(1,s-1,(s-1)^2+(s-1)-(s-1)z)$, $(0,1,s-1)$ with $z \in \mathbb{F}_s$ and $z\neq s-1$. 
Therefore, the probability that $\eta_{i,U} = s-1$ is $2^{1-p} + O(s^{-1})$. 
Consequently, $\tilde\eta_p(X)=2^{1-p}s+O(1)$ for fixed $p\geq 3$. 
\end{proof}

\begin{proof}[Proof of Lemma~\ref{lem:eta:ovoid}.]
Let $A$ be the matrix such that $X = L(A)$, where $X$ is the ovoid array. 
Then the rows of the ovoid array can be expressed as 
\( X(u) = u^T A \)
using arithmetic in the finite field $\mathbb F_s$ with $u\in\mathbb F_s^4$. 
For a column set $U$, the row $X(v)$ agrees with $X(u)$ on $U$ if and only if
\( (u-v)^{\mathsf T} A_U=0 \). 
Consequently, when $|U|=p \geq 4$, $\eta_{i,U} = s-1$ if $A_U$ has rank three and $\eta_{i,U} = 0$ otherwise. 
On the other hand, three distinct ovoid points determine a plane containing \(s+1\) ovoid points~\citep[Lemma 16.1.6]{Hirschfeld1985}.
Therefore, for any three columns of $A$, there are exactly $s-2$ other columns that can be expressed as a linear combination of them. 
Consequently, after shuffling the columns, the probability that $\eta_{i,U} = s-1$ is 
\[ \frac{(s-2)!/(s-p+1)!/(p-3)! }{ (s^2-2)!/(s^2-p+1)!/(p-3)! } = s^{3-p} + O(s^{2-p}). \]
Consequently, $\bar\eta_p(X)=s^{4-p}+O(s^{3-p})$ for fixed $p\geq 4$. 
By similar arguments, $\tilde\eta_p(X)=\hat\eta_p(X)=s^{4-p}+O(s^{3-p})$ for fixed $p\geq 4$. 
\end{proof}

\begin{proof}[Proof of Theorem~\ref{thm:var:SOAD:RH}.]
We have $g=3$ and $m_r=s^r$ for $r=1,2,3$. 
When $|U|=1$, we have $c_1(0,0,0) = n(s^3-s^2)$, $c_1(1,0,0) = n(s^2-s)$, $c_1(0,1,0) = n(s-1)$, and $c_1(0,0,1) = 0$.  
Therefore, 
\begin{eqnarray*}
\rho_{U} &=& \sigma^2_{U}/n + \sum_{r=0}^2 n s^{2-r} (s-1) (1/s^{r}-1/s^{r+1})^{-1}  
\{ s^{-r} \tilde \sigma^2_{U,s^r} /n^2 - s^{-r-1} \tilde \sigma^2_{U,s^{r+1}} /n^2 \} \\
&=& \sigma^2_{U}/n - \tilde \sigma^2_{U,n} /n \\
&=& n^{-3} \tau^2_{U} + O(n^{-5}) 
\end{eqnarray*}
and thus \(\bar \rho_1 = n^{-3} \bar \tau^2_1 + O(n^{-5})\). 

When $|U|=2$, we have 
$c_2(a_1,a_2,a_3) = 0$ if $a_3>0$, 
$c_2(0,2,0) = c_2(1,1,0) = 0$, 
$c_2(0,1,0) = n(s-1)$, 
$c_2(2,0,0) = n(s-1)$,  
$c_2(1,0,0) = n(s^2-2s+1)$, 
and $c_2(0,0,0) = n(s^3-2s^2+s)$. 
Therefore, 
\begin{eqnarray*}
&& \rho_{U} \\
&=& \sigma^2_{U}/n 
+ n s(s-1)^2 (1-1/s)^{-2} (-1)^2 s^{-2} \tilde \sigma^2_{U,s,s} /n^2 \\
&& + \frac{n (s-1)^2}{(1-1/s)(1/s-1/s^2)} \{ - s^{-2} 2 \tilde \sigma^2_{U,s,s} + s^{-3} \tilde \sigma^2_{U,s^2,s} + s^{-3} \tilde \sigma^2_{U,s,s^2}\} /n^2 \\
&& + \frac{n (s-1)}{(1/s-1/s^2)^2} \{  s^{-2} \tilde \sigma^2_{U,s,s} - s^{-3} \tilde \sigma^2_{U,s^2,s} - s^{-3} \tilde \sigma^2_{U,s,s^2} + (-1)^2 s^{-4} \tilde \sigma^2_{U,s^2,s^2} \} /n^2 \\
&& + \frac{n (s-1)}{(1-1/s)(1/s^2-1/s^3)} \{ - s^{-3} \tilde \sigma^2_{U,s^2,s} - s^{-3} \tilde \sigma^2_{U,s,s^2}  + s^{-4} \tilde \sigma^2_{U,s^3,s} + s^{-4} \tilde \sigma^2_{U,s,s^3}\} /n^2 \\
&=& s^{-3} \sigma^2_U + (s-1)^{-1} \\
&& \{ s^{-2} \tilde\sigma^2_{U,s,s} - (s+1)s^{-3} ( \tilde\sigma^2_{U,s^2,s} + \tilde\sigma^2_{U,s,s^2} )
+ s^{-3}\tilde\sigma^2_{U,s^2,s^2} + s^{-3} (\tilde\sigma^2_{U,s^3,s}+\tilde\sigma^2_{U,s,s^3}) \} \\
&=& s^{-7} \tau^2_{U} + s^{-7} \gamma^2_{U} + o(s^{-7}) 
\end{eqnarray*}
and thus $\bar\rho_2 =n^{-7/3} (\bar\tau^2_2+\bar\gamma^2_2) + o(n^{-7/3})$. 

When $|U|=p>2$,
from the construction of SOA2NPD, 
$c_p(a_1,a_2,a_3) = 0$ if $a_3>0$ or $a_2>1$. 
Furthermore, $c_p(a_1,1,0) = 0$ if $a_1>0$.  
From Lemma~3, $\rho_U$ equals $\sigma^2_U/n$ plus a sum over $\bm{z}$ such that $z_k\in\{0,1,2\}$ for $k\in U$ and $z_k=0$ for $k\notin U$. 
For $\bm{z}$ such that $a_2=a_3=0$, $\prod_{r=0}^g (m_r^{-1}-m_{r+1}^{-1})^{-a_r} = s^{a_1} + O(s^{a_1-1})$ and 
\begin{eqnarray*}
&& \sum_{y_k \in \{0,1\}, \, y_k = 0 \text{ for } k \notin U \text{ or } z_k=g} (-1)^{\sum_{k \in U} y_k} \left( \prod_{k \in U} m_{z_k+y_k} \right)^{-1} \tilde \sigma^2_{U,m_{z_1+y_1},\ldots,m_{z_d+y_d}} \\
& =& (-1)^{p-a_1} \tilde\sigma^2_{U,s,\ldots,s} s^{-p} + O(s^{-p-1}). 
\end{eqnarray*}
From the construction of SOA2NPD and the fact that $\tilde\eta_p(X) = 2^{1-p}s +O(1)$ for $p \geq 3$, 
the summation for the term $(a_1,0,0)$ is $O(n^{-1})$ for $a_1 < p$ and $(2^{1-p} s^{-2} + O(n^{-1}) ) \tilde\sigma^2_{U,s,\ldots,s}$ for $a_1=p$. 
From the construction of SOA2NPD, $c_p(0,1,0) = n(s-1)$. 
Therefore, the summation for the term $(0,1,0)$ is 
\[ n (s-1) (1-1/s)^{-p+1}(1/s^2-1/s^3)^{-1} O(s^{-p-1}) /n^2 
= O(s^{-4}). \]
Consequently, 
\[ \rho_U = \sigma^2_U/n + (2^{1-p} s^{-2} + O(n^{-1}) ) \tilde\sigma^2_{U,s,\ldots,s} = 2^{1-p} \sigma^2_U s^{-2} + O(n^{-1}) \] 
and thus \(\bar \rho_p = s^{-2} 2^{1-p} \bar\sigma^2_p  + O(n^{-1}) \) for $p\geq 3$. 
\end{proof}

\begin{proof}[Proof of Theorem~\ref{thm:var:SOAD:ovoid}.]
We have $g=4$ and $m_r=s^r$ for $r=1,2,3,4$. 
When $|U|=1$, we have $c_1(0,0,0,0) = n(s^4-s^3)$, $c_1(1,0,0,0) = n(s^3-s^2)$, $c_1(0,1,0,0) = n(s^2-s)$, $c_1(0,0,1,0) = n(s-1)$, and $c_1(0,0,0,1) = 0$.  
Therefore, 
\begin{eqnarray*}
\rho_{U} 
&=& \sigma^2_{U}/n + \sum_{r=0}^3 n s^{3-r} (s-1) (1/s^{r}-1/s^{r+1})^{-1}  
\{ s^{-r} \tilde \sigma^2_{U,s^r} /n^2 - s^{-r-1} \tilde \sigma^2_{U,s^{r+1}} /n^2 \} \\
&=& \sigma^2_{U}/n - \tilde \sigma^2_{U,n} /n \\
&=& n^{-3} \tau^2_{U} + O(n^{-5}) 
\end{eqnarray*}
and thus \(\bar \rho_1 = n^{-3} \bar \tau^2_1 + O(n^{-5})\). 

When $|U|=2$, we have 
\[ c_2(a_1,a_2,a_3,a_4) = 0 \] if $a_4>0$, 
\[ c_2(0,2,0,0)+2c_2(0,1,1,0)+c_2(0,0,2,0) = n(s-1), \]
\[ c_2(1,1,0,0) = c_2(1,0,1,0) = 0, \]
\[ c_2(0,1,0,0)+c_2(0,0,1,0) = n(s^2-s), \]
\[ c_2(2,0,0,0) = n(s^2-s), \]
\[ c_2(1,0,0,0) = n(s^3-2s^2+s), \]
\[ c_2(0,0,0,0) = n(s^4-2s^3+s^2), \]
\[ c_2(0,0,1,0) \leq n(s-1), \]
\[ c_2(0,1,1,0)+c_2(0,0,2,0)=O(n). \]

Therefore, 
\begin{eqnarray*}
&& \rho_{U} \\
&=& \sigma^2_{U}/n 
+ \frac{n(s^4-2s^3+s^2)}{(1-1/s)^2} s^{-2} \tilde \sigma^2_{U,s,s} /n^2 \\
&& + \frac{n(s^3-2s^2+s)}{(1-1/s)(1/s-1/s^2)} \left( - 2s^{-2} \tilde \sigma^2_{U,s,s} + s^{-3} \tilde \sigma^2_{U,s^2,s} + s^{-3} \tilde \sigma^2_{U,s,s^2} \right) /n^2 \\
&& + \frac{n(s^2-s)}{(1/s-1/s^2)^2} \left(  s^{-2} \tilde \sigma^2_{U,s,s} - s^{-3} \tilde \sigma^2_{U,s^2,s} - s^{-3} \tilde \sigma^2_{U,s,s^2} + s^{-4} \tilde \sigma^2_{U,s^2,s^2} \right) /n^2 \\
&& + \frac{n(s^2-s)}{(1-1/s)(1/s^2-1/s^3)} \left( - s^{-3} \tilde \sigma^2_{U,s^2,s} + s^{-4} \tilde \sigma^2_{U,s^3,s}\right) /n^2 \\
&& + \frac{c_2(0,0,1,0)} {(1-1/s)(1/s^3-1/s^4)} \left( - s^{-4} \tilde \sigma^2_{U,s^3,s} + s^{-5} \tilde \sigma^2_{U,s^4,s}\right) /n^2 \\
&& - \frac{c_2(0,0,1,0)} {(1-1/s)(1/s^2-1/s^3)} \left( - s^{-3} \tilde \sigma^2_{U,s^2,s} + s^{-4} \tilde \sigma^2_{U,s^3,s}\right) /n^2 \\
&& + \frac{n (s^2-s)} {(1-1/s)(1/s^2-1/s^3)} \left( - s^{-3} \tilde \sigma^2_{U,s,s^2} + s^{-4} \tilde \sigma^2_{U,s,s^3}\right) /n^2 \\
&& + \frac{c_2(0,0,1,0)} {(1-1/s)(1/s^3-1/s^4)} \left( - s^{-4} \tilde \sigma^2_{U,s,s^3} + s^{-5} \tilde \sigma^2_{U,s,s^4}\right) /n^2 \\
&& - \frac{c_2(0,0,1,0)} {(1-1/s)(1/s^2-1/s^3)} \left( - s^{-3} \tilde \sigma^2_{U,s,s^2} + s^{-4} \tilde \sigma^2_{U,s,s^3}\right) /n^2  \\
&& + \frac{n (s-1)} {(1/s^2-1/s^3)^2} \left( s^{-4} \tilde \sigma^2_{U,s^2,s^2} - s^{-5} \tilde \sigma^2_{U,s^3,s^2} - s^{-5} \tilde \sigma^2_{U,s^2,s^3} + s^{-6} \tilde \sigma^2_{U,s^3,s^3}\right) /n^2 \\
&& + \frac{c_2(0,1,1,0)} {(1/s^2-1/s^3)(1/s^3-1/s^4)} \left( s^{-5} \tilde \sigma^2_{U,s^3,s^2} - s^{-6} \tilde \sigma^2_{U,s^4,s^2} - s^{-6} \tilde \sigma^2_{U,s^3,s^3} + s^{-7} \tilde \sigma^2_{U,s^4,s^3}\right) /n^2 \\
&&  - \frac{c_2(0,1,1,0)} {(1/s^2-1/s^3)^2} \left( s^{-4} \tilde \sigma^2_{U,s^2,s^2} - s^{-5} \tilde \sigma^2_{U,s^3,s^2} - s^{-5} \tilde \sigma^2_{U,s^2,s^3} + s^{-6} \tilde \sigma^2_{U,s^3,s^3}\right) /n^2 \\
&& + \frac{c_2(0,1,1,0)} {(1/s^2-1/s^3)(1/s^3-1/s^4)} \left( s^{-5} \tilde \sigma^2_{U,s^2,s^3} - s^{-6} \tilde \sigma^2_{U,s^3,s^3} - s^{-6} \tilde \sigma^2_{U,s^2,s^4} + s^{-7} \tilde \sigma^2_{U,s^3,s^4}\right) /n^2 \\
&& - \frac{c_2(0,1,1,0)} {(1/s^2-1/s^3)^2} \left( s^{-4} \tilde \sigma^2_{U,s^2,s^2} - s^{-5} \tilde \sigma^2_{U,s^3,s^2} - s^{-5} \tilde \sigma^2_{U,s^2,s^3} + s^{-6} \tilde \sigma^2_{U,s^3,s^3}\right) /n^2 \\
&& + \frac{c_2(0,0,2,0)} {(1/s^3-1/s^4)^2} \left( s^{-6} \tilde \sigma^2_{U,s^3,s^3} - s^{-7} \tilde \sigma^2_{U,s^4,s^3} - s^{-7} \tilde \sigma^2_{U,s^3,s^4} + s^{-8} \tilde \sigma^2_{U,s^4,s^4}\right) /n^2 \\
&&  - \frac{c_2(0,0,2,0)} {(1/s^2-1/s^3)^2} \left( s^{-4} \tilde \sigma^2_{U,s^2,s^2} - s^{-5} \tilde \sigma^2_{U,s^3,s^2} - s^{-5} \tilde \sigma^2_{U,s^2,s^3} + s^{-6} \tilde \sigma^2_{U,s^3,s^3}\right) /n^2 \\
&=& \sigma_{U}^2/n +\frac{s^{-2}}{s-1} \tilde\sigma_{U,s,s}^2 -\frac{s^{-2}+s^{-3}}{s-1}(\tilde\sigma_{U,s^2,s}^2+\tilde\sigma_{U,s,s^2}^2) +\frac{s^{-3}}{s-1}(\tilde\sigma_{U,s^3,s}^2+\tilde\sigma_{U,s,s^3}^2) \\ 
&& +\frac{s^{-2}+s^{-3}}{s-1}\tilde\sigma_{U,s^2,s^2}^2 -\frac{s^{-3}}{s-1}(\tilde\sigma_{U,s^3,s^2}^2+\tilde\sigma_{U,s^2,s^3}^2) +\frac{s^{-4}}{s-1}\tilde\sigma_{U,s^3,s^3}^2+O(s^{-8}) \\
&=& s^{-2}(s-1)^{-1} ( \tilde \sigma^2_{U,s,s} - \tilde \sigma^2_{U,s^2,s} - \tilde \sigma^2_{U,s,s^2} + \tilde \sigma^2_{U,s^2,s^2})
+ O(s^{-8}) \\
&=& s^{-7} \gamma^2_{U} + o(s^{-7}).
\end{eqnarray*}
Therefore, \(\bar \rho_2 = s^{-7} \bar\gamma^2_2 + o(s^{-7}) \).

When $|U|=3$, from the construction of SOA3NPD and the assumption, we have 
\[ c_3(a_1,a_2,a_3,a_4) = 0 \] if $a_4>0$, 
\[ c_3(a_1,a_2,a_3,0) = 0 \] if $a_1>0$ and $a_2+a_3>0$, 
\[ c_3(0,3,0,0)+3c_3(0,2,1,0)+3c_3(0,1,2,0)+c_3(0,0,3,0) = n \tilde\eta_4, \]
\[ c_3(0,2,0,0)+2c_3(0,1,1,0)+c_3(0,0,2,0) = n(s-1-\tilde \eta_4), \]
\[ c_3(0,1,0,0)+c_3(0,0,1,0) = n(s^2-2s+1+\tilde \eta_4), \]
\[ c_3(3,0,0,0) = n(s-1-\tilde \eta_4), \]  
\[ c_3(2,0,0,0) = n(s^2-2s+1+\tilde \eta_4), \]
\[ c_3(1,0,0,0) = n(s^3-3s^2+3s-1-\tilde \eta_4), \]
\[ c_3(0,0,0,0) = n(s^4-3s^3+3s^2-s), \]
\[ c_3(0,0,1,0) = O(ns), \] 
\[ 2c_3(0,1,1,0) + c_3(0,0,2,0) = O(n). \]

Therefore, 
\begin{eqnarray*}
&& \rho_U \\
&=& \sigma^2_{U}/n \\
&& + \frac{n s(s-1)^3}{(1-1/s)^3}/n^2 
(-1) s^{-3} \tilde\sigma^2_{U,s,s,s} \\
&& + \frac{n\{(s-1)^3-\tilde\eta_4\}}{(1-1/s)^2(1/s-1/s^2)} /n^2 
\left( 3 s^{-3} \tilde\sigma^2_{U,s,s,s} - s^{-4} \tilde\sigma^2_{U,s^2,s,s} - s^{-4} \tilde\sigma^2_{U,s,s^2,s} - s^{-4} \tilde\sigma^2_{U,s,s,s^2} \right) \\
&& + \frac{n\{(s-1)^2+\tilde\eta_4\}}{(1-1/s)(1/s-1/s^2)^2}/n^2 
\left( -3 s^{-3} \tilde\sigma^2_{U,s,s,s} + 2 s^{-4} \tilde\sigma^2_{U,s^2,s,s} + 2 s^{-4} \tilde\sigma^2_{U,s,s^2,s} \right. \\
&& \left. + 2 s^{-4} \tilde\sigma^2_{U,s,s,s^2} - s^{-5} \tilde\sigma^2_{U,s^2,s^2,s} - s^{-5} \tilde\sigma^2_{U,s^2,s,s^2} - s^{-5} \tilde\sigma^2_{U,s,s^2,s^2} \right) \\
&& + \frac{n\{(s-1)-\tilde\eta_4\}} {(1/s-1/s^2)^3}/n^2 
\left( s^{-3} \tilde\sigma^2_{U,s,s,s} - s^{-4} \tilde\sigma^2_{U,s^2,s,s} - s^{-4} \tilde\sigma^2_{U,s,s^2,s} - s^{-4} \tilde\sigma^2_{U,s,s,s^2} \right. \\ 
&& \left. + s^{-5} \tilde\sigma^2_{U,s^2,s^2,s} + s^{-5} \tilde\sigma^2_{U,s^2,s,s^2} + s^{-5} \tilde\sigma^2_{U,s,s^2,s^2} - s^{-6} \tilde\sigma^2_{U,s^2,s^2,s^2} \right) \\
&& + \frac{n \{(s-1)^2+\tilde\eta_4\}} {(1-1/s)^2 (1/s^2-1/s^3)} /n^2 \left( s^{-4} \tilde\sigma^2_{U,s^2,s,s} + s^{-4} \tilde\sigma^2_{U,s,s^2,s} + s^{-4} \tilde\sigma^2_{U,s,s,s^2} \right. \\
&& \left. - s^{-5} \tilde\sigma^2_{U,s^3,s,s} - s^{-5} \tilde\sigma^2_{U,s,s^3,s} - s^{-5} \tilde\sigma^2_{U,s,s,s^3} \right) \\
&& + O(ns)/n^2 \left[ s^{2} \left( s^{-4} \tilde\sigma^2_{U,s^2,s,s} + s^{-4} \tilde\sigma^2_{U,s,s^2,s} + s^{-4} \tilde\sigma^2_{U,s,s,s^2} - s^{-5} \tilde\sigma^2_{U,s^3,s,s} \right. \right. \\ 
&& \left. - s^{-5} \tilde\sigma^2_{U,s,s^3,s} - s^{-5} \tilde\sigma^2_{U,s,s,s^3} \right) - s^{3} \left( s^{-5} \tilde\sigma^2_{U,s^3,s,s} + s^{-5} \tilde\sigma^2_{U,s,s^3,s} \right. \\
&& \left. \left. + s^{-5} \tilde\sigma^2_{U,s,s,s^3} - s^{-6} \tilde\sigma^2_{U,s^4,s,s} - s^{-6} \tilde\sigma^2_{U,s,s^4,s} - s^{-6} \tilde\sigma^2_{U,s,s,s^4} \right) \right] \\
&& + \frac{n \{(s-1)-\tilde\eta_4\}} {(1-1/s) (1/s^2-1/s^3)^2} /n^2 \left( - s^{-5} \tilde\sigma^2_{U,s^2,s^2,s}  - s^{-5} \tilde\sigma^2_{U,s^2,s,s^2} - s^{-5} \tilde\sigma^2_{U,s,s^2,s^2} \right. \\
&& + s^{-6} \tilde\sigma^2_{U,s^3,s^2,s}  + s^{-6} \tilde\sigma^2_{U,s^3,s,s^2} + s^{-6} \tilde\sigma^2_{U,s,s^3,s^2} + s^{-6} \tilde\sigma^2_{U,s^2,s^3,s}  +  s^{-6} \tilde\sigma^2_{U,s^2,s,s^3} \\
&& \left. +  s^{-6} \tilde\sigma^2_{U,s,s^2,s^3} - s^{-7} \tilde\sigma^2_{U,s^3,s^3,s}  - s^{-7} \tilde\sigma^2_{U,s^3,s,s^3} - s^{-7} \tilde\sigma^2_{U,s,s^3,s^3} \right) \\
&& + O(n)/n^2 O(s^{-3}) \\
&& + n \tilde\eta_4 (1/s^2-1/s^3)^{-3} /n^2 \left( s^{-6} \tilde\sigma^2_{U,s^2,s^2,s^2} - s^{-7} \tilde\sigma^2_{U,s^3,s^2,s^2} - s^{-7} \tilde\sigma^2_{U,s^2,s^3,s^2}\right. \\
&& \left.  - s^{-7} \tilde\sigma^2_{U,s^2,s^2,s^3} + s^{-8} \tilde\sigma^2_{U,s^3,s^3,s^2} +  s^{-8} \tilde\sigma^2_{U,s^3,s^2,s^3} +  s^{-8} \tilde\sigma^2_{U,s^2,s^3,s^3} - s^{-9} \tilde\sigma^2_{U,s^3,s^3,s^3} \right) \\
&& + O(n)/n^2 O(s^{-4}). 
\end{eqnarray*}
Therefore, 
\begin{eqnarray*}
&& \rho_U \\
&=& \sigma^2_{U}/n \\
&& + \{ -s^3+3s^2-2s + (-s^3-3s^2-3s)\tilde\eta_4 \} (s-1)^{-3} n^{-1} \tilde\sigma^2_{U,s,s,s} \\
&& + \{ s^3-2s^2+1 + (s^2+3s+1)\tilde\eta_4 \} (s-1)^{-3} n^{-1} (\tilde\sigma^2_{U,s^2,s,s}+\tilde\sigma^2_{U,s,s^2,s}+\tilde\sigma^2_{U,s,s,s^2}) \\
&& + \{ -s^3+s^2+s-1 + (s^2-s-1)\tilde\eta_4 \} (s-1)^{-3} n^{-1} (\tilde\sigma^2_{U,s^2,s^2,s}+\tilde\sigma^2_{U,s^2,s,s^2}+\tilde\sigma^2_{U,s,s^2,s^2}) \\
&& + \{ 1-s + (s^3+1)\tilde\eta_4 \} (s-1)^{-3} n^{-1} \tilde\sigma^2_{U,s^2,s^2,s^2} \\
&& + \{ -s^2+2s-1 -\tilde\eta_4 \} (s-1)^{-3} n^{-1} (\tilde\sigma^2_{U,s^3,s,s}+\tilde\sigma^2_{U,s,s^3,s}+\tilde\sigma^2_{U,s,s,s^3}) \\
&& + \{ s^2-s -s\tilde\eta_4 \} (s-1)^{-3} n^{-1} ( \tilde\sigma^2_{U,s^3,s^2,s}+\tilde\sigma^2_{U,s^2,s^3,s}+\tilde\sigma^2_{U,s^3,s,s^2}+\tilde\sigma^2_{U,s^2,s,s^3}+\tilde\sigma^2_{U,s,s^3,s^2} \\
&& +\tilde\sigma^2_{U,s,s^2,s^3}) \\
&& + \{1-s +\tilde\eta_4\} (s-1)^{-3} n^{-1} (\tilde\sigma^2_{U,s^3,s^3,s}+\tilde\sigma^2_{U,s^3,s,s^3}+\tilde\sigma^2_{U,s,s^3,s^3}) \\
&& + \tilde\eta_4 (s-1)^{-3} n^{-1} \{ -s^2 (\tilde\sigma^2_{U,s^3,s^2,s^2}+\tilde\sigma^2_{U,s^2,s^3,s^2}+\tilde\sigma^2_{U,s^2,s^2,s^3}) + s(\tilde\sigma^2_{U,s^3,s^3,s^2}+\tilde\sigma^2_{U,s^3,s^2,s^3} \\
&& +\tilde\sigma^2_{U,s^2,s^3,s^3}) -\tilde\sigma^2_{U,s^3,s^3,s^3} \} 
+O(s^{-7}) \\
&=& \tilde\eta_4 s^{-6} (\tau_U^2+O(s^{-1})) +O(s^{-7}) \\
&=& s^{-6} \tau^2_U + O(s^{-7}).
\end{eqnarray*}
Therefore, \(\bar \rho_3 = n^{-3/2} \bar \tau^2_3 + O(n^{-7/4})\).

When $|U|=p>3$, 
from Lemma~3, $\rho_U$ equals $\sigma^2_U/n$ plus a sum over $\bm{z}$ such that $z_k\in\{0,1,2,3\}$ for $k\in U$ and $z_k=0$ for $k\notin U$. 
For $\bm{z}$ such that $a_2=a_3=a_4=0$, $\prod_{r=0}^g (m_r^{-1}-m_{r+1}^{-1})^{-a_r} = s^{a_1} + O(s^{a_1-1})$ and 
\[ \sum_{y_k \in \{0,1\} \text{ for } k \in U, \,y_k = 0 \text{ for } k \notin U \text{ or } z_k = g} (-1)^{\sum_{k \in U} y_k} \left( \prod_{k \in U} m_{z_k+y_k} \right)^{-1} \tilde \sigma^2_{U,m_{z_1+y_1},\ldots,m_{z_d+y_d}} \] 
\[ = (-1)^{p-a_1} \tilde\sigma^2_{U,s,\ldots,s} s^{-p} + O(s^{-p-1}). \]
From the construction of SOA3NPD and the fact that $\hat\eta_{4}(X) = 1 +O(s^{-1})$ and $\hat\eta_{5}(X) = s^{-1} + O(s^{-2})$, 
$c_p(a_1,0,0,0) = n^2 s^{-a_1} + O(n^2 s^{-a_1-1}) $ if $a_1 \leq 3$, 
$c_p(4,0,0,0) = n + O(n/s)$, 
and $c_p(a_1,0,0,0) = O(n/s)$ for $5 \leq a_1 \leq p$. 
Therefore, the summation over terms such that $a_2=a_3=a_4=0$ is 
\begin{eqnarray*}
&& \sum_{a_1=0}^4 \{ n^2 s^{-a_1} + O(n^2 s^{-a_1-1}) \} \{ s^{a_1} + O(s^{a_1-1}) \} \frac{p!}{a_1! (p-a_1)!} \\
&& \{ (-1)^{p-a_1} s^{-p} \tilde\sigma^2_{U,s,\ldots,s} + O(s^{-p-1}) \} /n^2 
+ \sum_{a_1=5}^p O(n/s) \{ s^{a_1} + O(s^{a_1-1}) \} O(s^{-p}) n^{-2} \\
&=& O(s^{-5}). 
\end{eqnarray*}
For $\bm{z}$ such that $a_1=a_4=0$ and $a_2+a_3>0$, $\prod_{r=0}^g (m_r^{-1}-m_{r+1}^{-1})^{-a_r} = s^{2a_2+3a_3} + O(s^{2a_2+3a_3-1})$ and 
\begin{eqnarray*}
&& \sum_{y_k \in \{0,1\}, \, y_k = 0 \text{ for } k \notin U \text{ or } z_k=g} (-1)^{\sum_{k \in U} y_k} \left( \prod_{k \in U} m_{z_k+y_k} \right)^{-1} \tilde \sigma^2_{U,m_{z_1+y_1},\ldots,m_{z_d+y_d}}  \\
&=& O(s^{-(p-a_2-a_3)-2a_2-3a_3}) \\
&=& O(s^{-p-a_2-2a_3}) . 
\end{eqnarray*}
From the construction of SOA3NPD and the fact that $\tilde\eta_{4}(X) = 1 +O(s^{-1})$ and $\tilde\eta_{5}(X) = O(s^{-1})$, 
$c_p(0,a_2,a_3,0) = O(n^2 s^{-a_2-a_3-1})$ when $a_2+a_3< 4$ 
and $c_p(0,a_2,a_3,0) = O(s^3)$ when $a_2+a_3 \geq 4$. 
Because $a_2+a_3\leq p$, the summation over terms such that $a_1=a_4=0$ and $a_2+a_3>0$ is $O(s^{-5})$. 
Also from the construction of SOA3NPD, $c_p(a_1,a_2,a_3,a_4)=0$ if $a_4>0$ or $a_1(a_2+a_3)>0$. 
Consequently, $\rho_U = \sigma^2_U/n + O(s^{-5})$ and thus $\bar \rho_p = n^{-1} \bar\sigma^2_p + O(n^{-5/4})$ for $p\geq 4$. 
\end{proof}

\begin{proof}[Proof of Lemma~\ref{lem:omega}.]
From the construction of SOA2, $\omega_{\{k,l\}} = s^2-1$ if the $k$th and $l$th columns are identical, and $\omega_{\{k,l\}} = s-1$ otherwise. 
Meanwhile, $\tilde X$ contains $3$ columns of $(1,0,0) \in \mathbb{F}_s^3$, $s-1$ columns of $(0,1,0) \in \mathbb{F}_s^3$, and $s-2$ columns of $(0,0,1) \in \mathbb{F}_s^3$. 
Therefore, after permuting the columns, the probability that the $k$th and $l$th columns of $\tilde X$ are identical is 
\[ \{6+(s-1)(s-2)+(s-2)(s-3)\}/\{(2s)(2s-1)\} = (s^2-4s+7)/s/(2s-1). \]
Consequently, 
\[ \bar\omega_2 = (s^2-1)\frac{s^2-4s+7}{s(2s-1)} + (s-1)\left\{1-\frac{s^2-4s+7}{s(2s-1)} \right\} = \frac{(s-1)(s^2-2s+6)}{2s-1}
=\frac12s^2+O(s), \]
which completes the proof. 
\end{proof}

\begin{proof}[Proof of Theorem~\ref{thm:var:SOAD:RH:IP}.]
When $|U|=1$, for any $k$ and $i\neq j$, the joint density of $D_{i,k}$ and $D_{j,k}$ is zero when $\lfloor n D_{i,k} \rfloor = \lfloor n D_{j,k} \rfloor$ and $n/(n-1)$ in other regions. 
Therefore, \( \rho_U 
= \sigma^2_U/n - \tilde \sigma^2_{U,n} /n = n^{-3} \tau^2_{U} + O(n^{-5}) \) 
and \(\bar \rho_1 = n^{-3} \bar \tau^2_1 + O(n^{-5})\).

When $|U|=2$, assume $U = \{k,l\}$. Since 
\[ \tilde D_{i,y}
=\frac{\pi_y(x_{i,y})+1/2}{s}
+\frac{\tilde\pi_y(\tilde x_{i,y})-(s-1)/2}{s^2}
+\frac{\psi_{i,y}-(s-1)/2}{s^3}
+\frac{\epsilon_{i,y}-1/2}{s^3}, \]
\begin{eqnarray*}
&& f_U(\tilde D_i) \\
&=& f_U\left(\frac{\pi_k(x_{i,k})+1/2}{s},\frac{\pi_l(x_{i,l})+1/2}{s}\right) \nonumber\\
&&+\frac{1}{s^2}\sum_{y \in U} \left(\tilde\pi_y(\tilde x_{i,y})-\frac{s-1}{2}\right)f^{\prime}_{U,y}\left(\frac{\pi_k(x_{i,k})+1/2}{s},\frac{\pi_l(x_{i,l})+1/2}{s}\right) \nonumber\\
&&+\frac{1}{s^3}\sum_{y \in U} \left(\psi_{i,y}-\frac{s-1}{2}\right) f^{\prime}_{U,y}\left(\frac{\pi_k(x_{i,k})+1/2}{s},\frac{\pi_l(x_{i,l})+1/2}{s}\right) \nonumber\\
&&+\frac{1}{2s^4}\sum_{y,z \in U} \left(\tilde\pi_y(\tilde x_{i,y})-\frac{s-1}{2}\right)\left(\tilde\pi_z(\tilde x_{i,z})-\frac{s-1}{2}\right) \\
&& f^{\prime\prime}_{U,y,z}\left(\frac{\pi_k(x_{i,k})+1/2}{s},\frac{\pi_l(x_{i,l})+1/2}{s}\right) + O(s^{-3}). 
\end{eqnarray*}

Because $X$ has $s \times s$ stratification, 
\[ \sum_i f_U \left(\frac{\pi_k(x_{i,k})+1/2}{s},\frac{\pi_l(x_{i,l})+1/2}{s} \right) \] is deterministic. 
Because $\tilde D$ has $s^2 \times s$ stratification, for $y \in U$, 
\[ \sum_i \left\{ \tilde\pi_y(\tilde x_{i,y})-\frac{s-1}{2} \right\} f^{\prime}_{U,y} \left(\frac{\pi_k(x_{i,k})+1/2}{s},\frac{\pi_l(x_{i,l})+1/2}{s} \right) = 0, \]
\[ \sum_i \left\{\tilde\pi_y(\tilde x_{i,y})-\frac{s-1}{2}\right\}^2  f^{\prime\prime}_{U,y,y}\left(\frac{\pi_k(x_{i,k})+1/2}{s},\frac{\pi_l(x_{i,l})+1/2}{s}\right) \] 
is deterministic. 
Furthermore, let 
\begin{eqnarray*}
 g_{U} &=& \sum_{a,b=0}^{s-1} f^{\prime\prime}_{U,k,l}\left(\frac{a+1/2}{s},\frac{b+1/2}{s}\right) /s^2 , \\
 g_{U,k}(x_k) &=& \sum_{b=0}^{s-1}  f^{\prime\prime}_{U,k,l}\left(\frac{\pi_k(x_k)+1/2}{s},\frac{b+1/2}{s}\right) /s - g_{U}, \\
 g_{U,l}(x_l) &=& \sum_{a=0}^{s-1}  f^{\prime\prime}_{U,k,l}\left(\frac{a+1/2}{s},\frac{\pi_l(x_l)+1/2}{s}\right) /s - g_{U}, \\
 g_{U,k,l}(x_k,x_l) &=& f^{\prime\prime}_{U,k,l}\left(\frac{\pi_k(x_k)+1/2}{s},\frac{\pi_l(x_l)+1/2}{s}\right) - g_{U,k}(x_k) - g_{U,l}(x_l) - g_{U}. 
\end{eqnarray*}
Then $ g_U = 12 \delta_U + O(s^{-2})$ and 
\[ f^{\prime\prime}_{U,k,l}\left(\frac{\pi_k(x_{i,k})+1/2}{s},\frac{\pi_l(x_{i,l})+1/2}{s}\right) 
= g_U + g_{U,k}(x_{i,k}) + g_{U,l}(x_{i,l}) + g_{U,k,l}(x_{i,k},x_{i,l}). \]

Therefore, 
\begin{eqnarray*}
&& \text{var} \left\{ \sum_{i} f_U(\tilde D_i) /n \right\} \\
&=& \text{var} \left[ \sum_i \left\{ \frac{1}{s^3}\sum_{y \in U}\left(\psi_{i,y}-\frac{s-1}{2}\right) f^{\prime}_{U,y}\left(\frac{\pi_k(x_{i,k})+1/2}{s},\frac{\pi_l(x_{i,l})+1/2}{s}\right) \right. \right. \\
&& +\frac{1}{s^4} \left(\tilde\pi_k(\tilde x_{i,k})-\frac{s-1}{2}\right)\left(\tilde\pi_l(\tilde x_{i,l})-\frac{s-1}{2}\right) g_U \\
&& +\frac{1}{s^4} \left(\tilde\pi_k(\tilde x_{i,k})-\frac{s-1}{2}\right)\left(\tilde\pi_l(\tilde x_{i,l})-\frac{s-1}{2}\right) g_{U,k}(x_{i,k}) \\
&& +\frac{1}{s^4} \left(\tilde\pi_k(\tilde x_{i,k})-\frac{s-1}{2}\right)\left(\tilde\pi_l(\tilde x_{i,l})-\frac{s-1}{2}\right) g_{U,l}(x_{i,l}) \\
&& +\frac{1}{s^4} \left(\tilde\pi_k(\tilde x_{i,k})-\frac{s-1}{2}\right)\left(\tilde\pi_l(\tilde x_{i,l})-\frac{s-1}{2}\right) g_{U,k,l}(x_{i,k},x_{i,l}) \\
&& \left. \left. + O(s^{-3}) \right\} / n \right].
\end{eqnarray*}

Because the $\psi_{i,y}$'s are independent of the $\pi_y$'s, 
conditional on $X$, \[ \left(\psi_{i,y}-\frac{s-1}{2}\right)\left(\psi_{j,z}-\frac{s-1}{2}\right)\] is independent of \[f^{\prime}_{U,y}\left(\frac{\pi_k(x_{i,k})+1/2}{s},\frac{\pi_l(x_{i,l})+1/2}{s}\right)  f^{\prime}_{U,z}\left(\frac{\pi_k(x_{j,k})+1/2}{s},\frac{\pi_l(x_{j,l})+1/2}{s}\right) .\] 
Because 
\begin{eqnarray*}
&& E \sum_{i\neq j, x_{i,y} = x_{j,y}} \left\{ \left(\psi_{i,y}-\frac{s-1}{2}\right)\left(\psi_{j,y}-\frac{s-1}{2}\right) | X \right\} \\
&=& E \sum_{i\neq j, x_{i,y} = x_{j,y}, \tilde x_{i,y} = \tilde x_{j,y}} \left\{ \left(\psi_{i,y}-\frac{s-1}{2}\right)\left(\psi_{j,y}-\frac{s-1}{2}\right) | X \right\} \\
&=& - n(s-1) E \left\{ \left(\psi_{i,y}-\frac{s-1}{2}\right)^2 \right\} /(s-1) \\
&=& O(s^5),
\end{eqnarray*}
\[ E \sum_{x_{i,y} \neq x_{j,y}} \left\{ \left(\psi_{i,y}-\frac{s-1}{2}\right)\left(\psi_{j,y}-\frac{s-1}{2}\right) | X \right\} = 0, \]
we have that 
\[ \text{var} \left[ \sum_{i} \frac{1}{s^3} \sum_{y \in U} \left( \psi_{i,y}-\frac{s-1}{2}\right ) f^{\prime}_{U,y}\left(\frac{\pi_k(x_{i,k})+1/2}{s},\frac{\pi_l(x_{i,l})+1/2}{s}\right) /n \right] = O(s^{-7}). \]

Meanwhile, 
\begin{eqnarray*}
&& \text{var} \left\{ \sum_i \frac{1}{s^4} \left(\tilde\pi_k(\tilde x_{i,k})-\frac{s-1}{2}\right)\left(\tilde\pi_l(\tilde x_{i,l})-\frac{s-1}{2}\right) g_{U} /n \right\} \\
&=& s^{-8} (144 \delta_U^2 + O(s^{-1})) \\
&& \left[ \left(\sum_i \omega_{i,U}/n+1\right) / s^3  E\left\{ \left(\tilde\pi_k(\tilde x_{i,k})-\frac{s-1}{2}\right)^2 \left(\tilde\pi_l(\tilde x_{i,l})-\frac{s-1}{2}\right)^2 \right\} \right. \\ 
&& + 2 \frac{s^2 - \left(\sum_i \omega_{i,U}/n+1\right) } { s^3 } (-(s-1))^{-1} E\left\{ \left(\tilde\pi_k(\tilde x_{i,k})-\frac{s-1}{2}\right)^2 \left(\tilde\pi_l(\tilde x_{i,l})-\frac{s-1}{2}\right)^2 \right\} \\ 
&& \left. + \frac{ s^3 - 2s^2 + \left(\sum_i \omega_{i,U}/n+1\right)} { s^3}  (-(s-1))^{-2} E\left\{ \left(\tilde\pi_k(\tilde x_{i,k})-\frac{s-1}{2}\right)^2 \left(\tilde\pi_l(\tilde x_{i,l})-\frac{s-1}{2}\right)^2 \right\} \right] \\ 
&=& s^{-8} (144 \delta_U^2 + O(s^{-1})) \frac{(s+1)^2}{s} \left(\sum_i \omega_{i,U}/n+1-s\right) / 144, 
\end{eqnarray*}
which is $O(s^{-5})$ since $\sum_i \omega_{i,U}/n = O(s^2)$. 

Because $\tilde D$ has $s^2 \times s$ stratification, for each $i$, there are no more than $s$ rows such that $\tilde x_{j,k} = \tilde x_{i,k}$, $\tilde x_{j,l} = \tilde x_{i,l}$, and $x_{j,k} = x_{i,k}$. 
Because $X$ and $\tilde X$ have $s$ stratification, for each $i$, there are no more than $s^2$ rows such that exactly two specified conditions of the three conditions that $\tilde x_{j,k} = \tilde x_{i,k}$, $\tilde x_{j,l} = \tilde x_{i,l}$, and $x_{j,k} = x_{i,k}$ hold. 
Consequently, \[ \text{var} \left\{ \sum_i \frac{1}{s^4} \left(\tilde\pi_k(\tilde x_{i,k})-\frac{s-1}{2}\right)\left(\tilde\pi_l(\tilde x_{i,l})-\frac{s-1}{2}\right) g_{U,k}(x_{i,k}) /n \right\} = O(s^{-6}). \]
Similarly,  \[ \text{var} \left\{ \sum_i \frac{1}{s^4} \left(\tilde\pi_k(\tilde x_{i,k})-\frac{s-1}{2}\right)\left(\tilde\pi_l(\tilde x_{i,l})-\frac{s-1}{2}\right) g_{U,l}(x_{i,l}) /n \right\} = O(s^{-6}). \]

Because $\tilde D$ has $s^2 \times s$ stratification, for each $i$, there is at most one row such that $\tilde x_{j,k} = \tilde x_{i,k}$, $\tilde x_{j,l} = \tilde x_{i,l}$, $x_{j,k} = x_{i,k}$, and $x_{j,l} = x_{i,l}$;
for each $i$, there are no more than $s$ rows such that exactly three specified conditions of the four conditions that $\tilde x_{j,k} = \tilde x_{i,k}$, $\tilde x_{j,l} = \tilde x_{i,l}$, $x_{j,k} = x_{i,k}$, and $x_{j,l} = x_{i,l}$ hold; 
for each $i$, there are no more than $s^2$ rows such that exactly two specified conditions of the four conditions that $\tilde x_{j,k} = \tilde x_{i,k}$, $\tilde x_{j,l} = \tilde x_{i,l}$, $x_{j,k} = x_{i,k}$, and $x_{j,l} = x_{i,l}$ hold. 
Consequently, \[ \text{var} \left\{ \sum_i \frac{1}{s^4} \left(\tilde\pi_k(\tilde x_{i,k})-\frac{s-1}{2}\right)\left(\tilde\pi_l(\tilde x_{i,l})-\frac{s-1}{2}\right) g_{U,k,l}(x_{i,k},x_{i,l}) /n \right\} = O(s^{-7}). \]

By the Cauchy--Schwarz theorem,  
\[ \text{var} \left\{ \sum_{i} f_U(\tilde D_i) /n \right\} = s^{-7} \delta^2_U \left( \sum_i \omega_{i,U}/n+1-s \right)  + O(s^{-11/2}). \]
Because $\bar\omega_2 = s^2/2 + O(s)$, 
we have $\bar\rho_2 = s^{-5} \bar\delta^2_2 /2 + O(s^{-11/2}) $.

When $|U| = p \geq 3$,  
for $k \in U$, let 
\[ P_k(f_U(x)) = s \int_{\lfloor s x_k \rfloor/s}^{(\lfloor s x_k \rfloor+1)/s} f_U(x) dx_k \]
be an averaging operation on $f_U(x)$ that makes it constant within each $s$-level cell in dimension $k$,
and 
\[ g_{U,V}(x) = \sum_{W\subseteq V} (-1)^{|V|-|W|} \prod_{k \in U \setminus W} P_k ( f_U(x) ). \]
Then 
\( f_U(\cdot) = \sum_{V \subseteq U} g_{U,V}(\cdot), \)
\( \int_{[0,1]} g_{U,V}(x) dx_k = 0 \) 
if $k \in V$.  
Because $\tilde D_{j,k} - \lfloor \tilde D_{j,k} s \rfloor / s$ is uniformly distributed in $[0,1/s)$ given any $\lfloor \tilde D s \rfloor$ and $\tilde D_{U \setminus \{k\}}$ for all $k \in U$, 
\( E g_{U,V}(\tilde D_{i}) g_{U,\tilde V}(\tilde D_{j}) = 0 \) 
for any design points $\tilde D_i$ and $\tilde D_j$ if $V \neq \tilde V$. 
Therefore, 
\[ E \sum_{i,j} f_U(\tilde D_i) f_U(\tilde D_j)  
= \sum_{V \subseteq U} E \sum_{i,j} g_{U,V}(\tilde D_i) g_{U,V}(\tilde D_j) .\]

When $V \subseteq U$ and $|V|\leq 4$, 
\[ g_{U,V}(x) 
= s^{|V|} \left( \prod_{k \in U \setminus V} P_k  \right) 
\int_{\lfloor x_V s \rfloor/s}^{(\lfloor x_V s \rfloor+1)/s} \int_{u_V}^{x_V} 
f^{\prime \cdots \prime}_{U,V} (z_V,x_{U \setminus V}) \prod_{k \in V} dz_k \prod_{k \in V} du_k. 
\]
Because the fourth derivatives of $f(\cdot)$ are bounded, 
\( g_{U,V}(x) = O(s^{-|V|}) \). 
Similarly, \( g_{U,V}(x) = O(s^{-4}) \) when $|V|>4$. 
Consequently, 
\( g_{U,V}(\tilde D_i) g_{U,V}(\tilde D_j) = O(s^{-2|V|}) \)
for $|V|\leq 4$ and \( g_{U,V}(\tilde D_i) g_{U,V}(\tilde D_j) = O(s^{-8}) \) when $|V|>4$. 
Furthermore, when $|V|\leq 4$, for two design points $\tilde D_i$ and $\tilde D_j$, 
\[ | E\{ g_{U,V}(\tilde D_i) g_{U,V}(\tilde D_j) \mid X, \tilde X \} | 
= O(s^{-2|V|}) \prod_{k \in U \setminus V} \{ I(x_{i,k}=x_{j,k}) + I(x_{i,k} \neq x_{j,k})/(s-1) \}. \]

Therefore, 
\begin{eqnarray*}
&& E \sum_{i \neq j} g_{U,\emptyset}(\tilde D_i) g_{U,\emptyset}(\tilde D_j) \\
&=& n \eta_U E\{ g_{U,\emptyset}(\tilde D_i) g_{U,\emptyset}(\tilde D_j) \mid X_{i,U}=X_{j,U} \} + O(n) \\
&=& n \eta_U \tilde\sigma^2_{U,s,\ldots,s} + O(n), 
\end{eqnarray*}
\begin{eqnarray*}
&& E \sum_{i \neq j} g_{U,\{k\}}(\tilde D_i) g_{U,\{k\}}(\tilde D_j) \\
&=& n(s^2-1) E\{ g_{U,\{k\}}(\tilde D_i) g_{U,\{k\}}(\tilde D_j) \mid x_{i,l}=x_{j,l}, X, \tilde X \} \\
&& + n(s^3-s^2) E\{ g_{U,\{k\}}(\tilde D_i) g_{U,\{k\}}(\tilde D_j) \mid x_{i,l} \neq x_{j,l}, X, \tilde X \} \\
&=& O(n) 
\end{eqnarray*}
for any $k\neq l$, $k,l \in U$, 
and 
\[ E \sum_{i \neq j} g_{U,V}(\tilde D_i) g_{U,V}(\tilde D_j) = O(n/s) \] for $|V|\geq 2$. 
Consequently, 
\begin{eqnarray*}
\text{var}\left\{\sum_i f_U(\tilde D_i)/n\right\} &=& \sigma^2_U/n + \sum_{V \subseteq U} E \sum_{i \neq j} g_{U,V}(\tilde D_i) g_{U,V}(\tilde D_j) /n^2 \\
&=& n^{-1} \eta_U \tilde\sigma^2_{U,s,\ldots,s} + O(n^{-1}) \\
&=& n^{-1} \eta_U \sigma^2_U + O(n^{-1}), 
\end{eqnarray*}
and thus $\bar\rho_p=n^{-1}\tilde\eta_p(X)\bar\sigma_p^2 +O(n^{-1}) = s^{-2}2^{1-p}\bar\sigma_p^2+O(n^{-1})$ for $p\geq 3$.
\end{proof}

\begin{proof}[Proof of Theorem~\ref{thm:var:SOAD:ovoid:IP}.]
When $|U|=1$, for any $k$ and $i\neq j$, the joint density of $D_{i,k}$ and $D_{j,k}$ is zero when $\lfloor n D_{i,k} \rfloor = \lfloor n D_{j,k} \rfloor$ and $n/(n-1)$ in other regions. 
Therefore, \[ \rho_{U} 
= \sigma^2_{U}/n - \tilde \sigma^2_{U,n} /n = n^{-3} \tau^2_{U} + O(n^{-5}) \] 
and thus \(\bar \rho_1 = n^{-3} \bar \tau^2_1 + O(n^{-5})\).

When $|U|=2$, assume $U=\{k,l\}$. 
Since 
\begin{eqnarray*} 
\tilde D_{i,y}
&=&\frac{\pi_y(x_{i,y})+1/2}{s}
+\frac{\tilde\pi_y(x_{i,s^2+1})-(s-1)/2}{s^2}
+\frac{\bar\pi_y(x_{i,\tilde y})-(s-1)/2}{s^3} \\
&& +\frac{\psi_{i,y}-(s-1)/2}{s^4}
+\frac{\epsilon_{i,y}-1/2}{s^4}, 
\end{eqnarray*}
\begin{eqnarray*}
&& f_U(\tilde D_i) \\
&=& f_U\left(\frac{\pi_k(x_{i,k})+1/2}{s},\frac{\pi_l(x_{i,l})+1/2}{s}\right) \nonumber\\
&&+\frac{1}{s^2} \left(\tilde\pi_k(x_{i,s^2+1})-\frac{s-1}{2}\right)f^{\prime}_{U,k}\left(\frac{\pi_k(x_{i,k})+1/2}{s},\frac{\pi_l(x_{i,l})+1/2}{s}\right) \\
&&+\frac{1}{s^2} \left(\tilde\pi_l(x_{i,s^2+1})-\frac{s-1}{2}\right)f^{\prime}_{U,l}\left(\frac{\pi_k(x_{i,k})+1/2}{s},\frac{\pi_l(x_{i,l})+1/2}{s}\right) \\
&&+\frac{1}{s^3} \left(\bar\pi_k(x_{i,\tilde k})-\frac{s-1}{2}\right) f^{\prime}_{U,k}\left(\frac{\pi_k(x_{i,k})+1/2}{s},\frac{\pi_l(x_{i,l})+1/2}{s}\right) \\
&&+\frac{1}{s^3} \left(\bar\pi_l(x_{i,\tilde l})-\frac{s-1}{2}\right) f^{\prime}_{U,l}\left(\frac{\pi_k(x_{i,k})+1/2}{s},\frac{\pi_l(x_{i,l})+1/2}{s}\right) \\
&&+\frac{1}{2s^4} \left(\tilde\pi_k(x_{i,s^2+1})-\frac{s-1}{2}\right)\left(\tilde\pi_k(x_{i,s^2+1})-\frac{s-1}{2}\right) f^{\prime\prime}_{U,k,k}\left(\frac{\pi_k(x_{i,k})+1/2}{s},\frac{\pi_l(x_{i,l})+1/2}{s}\right) \\
&&+\frac{1}{2s^4} \left(\tilde\pi_l(x_{i,s^2+1})-\frac{s-1}{2}\right)\left(\tilde\pi_l(x_{i,s^2+1})-\frac{s-1}{2}\right) f^{\prime\prime}_{U,l,l}\left(\frac{\pi_k(x_{i,k})+1/2}{s},\frac{\pi_l(x_{i,l})+1/2}{s}\right) \\
&&+\frac{1}{s^4} \left(\tilde\pi_k(x_{i,s^2+1})-\frac{s-1}{2}\right)\left(\tilde\pi_l(x_{i,s^2+1})-\frac{s-1}{2}\right) f^{\prime\prime}_{U,k,l}\left(\frac{\pi_k(x_{i,k})+1/2}{s},\frac{\pi_l(x_{i,l})+1/2}{s}\right) \\
&& + O(s^{-3}). 
\end{eqnarray*}

Because $X$ has $s \times s$ stratification, 
\[ \sum_i f_U \left(\frac{\pi_k(x_{i,k})+1/2}{s},\frac{\pi_l(x_{i,l})+1/2}{s} \right) \] is deterministic. 
Because $\tilde D$ has $s^2 \times s$ stratification, 
\[ \sum_i \left\{ \tilde\pi_k(x_{i,s^2+1})-\frac{s-1}{2} \right\} f^{\prime}_{U,k} \left(\frac{\pi_k(x_{i,k})+1/2}{s},\frac{\pi_l(x_{i,l})+1/2}{s} \right) = 0, \]
\[ \sum_i \left\{ \tilde\pi_l(x_{i,s^2+1})-\frac{s-1}{2} \right\} f^{\prime}_{U,l} \left(\frac{\pi_k(x_{i,k})+1/2}{s},\frac{\pi_l(x_{i,l})+1/2}{s} \right) = 0, \]
\[ \sum_i \left\{\tilde\pi_k(x_{i,s^2+1})-\frac{s-1}{2}\right\}^2  f^{\prime\prime}_{U,k,k}\left(\frac{\pi_k(x_{i,k})+1/2}{s},\frac{\pi_l(x_{i,l})+1/2}{s}\right) \] 
is deterministic, and 
\[ \sum_i \left\{\tilde\pi_l(x_{i,s^2+1})-\frac{s-1}{2}\right\}^2  f^{\prime\prime}_{U,l,l}\left(\frac{\pi_k(x_{i,k})+1/2}{s},\frac{\pi_l(x_{i,l})+1/2}{s}\right) \] 
is deterministic. 

Therefore, 
\begin{eqnarray*}
&& \text{var} \left\{ \sum_{i} f_U(\tilde D_i) /n \right\} \\
&=& \text{var} \left[ \sum_i \left\{ \frac{1}{s^3} \left(\bar\pi_k(x_{i,\tilde k})-\frac{s-1}{2}\right) f^{\prime}_{U,k}\left(\frac{\pi_k(x_{i,k})+1/2}{s},\frac{\pi_l(x_{i,l})+1/2}{s}\right) \right. \right. \\
&& + \frac{1}{s^3} \left(\bar\pi_l(x_{i,\tilde l})-\frac{s-1}{2}\right) f^{\prime}_{U,l}\left(\frac{\pi_k(x_{i,k})+1/2}{s},\frac{\pi_l(x_{i,l})+1/2}{s}\right) \\
&& +\frac{1}{s^4} \left(\tilde\pi_k(x_{i,s^2+1})-\frac{s-1}{2}\right)\left(\tilde\pi_l(x_{i,s^2+1})-\frac{s-1}{2}\right) f^{\prime\prime}_{U,k,l}\left(\frac{\pi_k(x_{i,k})+1/2}{s},\frac{\pi_l(x_{i,l})+1/2}{s}\right) \\
&& \left. \left. + O(s^{-3}) \right\} / n \right].
\end{eqnarray*}

When $\tilde k =l$, 
\begin{eqnarray*}
&& E \left\{ \left(\bar\pi_k(x_{i,\tilde k})-\frac{s-1}{2}\right)\left(\bar\pi_k(x_{j,\tilde k})-\frac{s-1}{2}\right) | x_{i,l} = x_{j,l}, X \right\} \\
&=& E \left\{ \left(\bar\pi_k(x_{i,\tilde k})-\frac{s-1}{2}\right)^2 \right\}  \\
&=& \frac{s^2-1}{12},
\end{eqnarray*}
\begin{eqnarray*}
&& E \left\{ \left(\bar\pi_k(x_{i,\tilde k})-\frac{s-1}{2}\right)\left(\bar\pi_k(x_{j,\tilde k})-\frac{s-1}{2}\right) | x_{i,l} \neq x_{j,l}, X \right\} \\
&=& - E \left\{ \left(\bar\pi_k(x_{i,\tilde k})-\frac{s-1}{2}\right)^2 \right\} /(s-1) \\
&=& - \frac{s^2-1}{12(s-1)}.
\end{eqnarray*}
Therefore, when $\tilde k =l$, 
\begin{eqnarray*}
&& \text{var} \left[ \sum_{i} \frac{1}{s^3} \left( \bar\pi_k(x_{i,\tilde k})-\frac{s-1}{2}\right ) f^{\prime}_{U,k}\left(\frac{\pi_k(x_{i,k})+1/2}{s},\frac{\pi_l(x_{i,l})+1/2}{s}\right) /n \right] \\
&=& s^{-6} \left( \frac{s^2-1}{12} \frac{1}{s} - \frac{s^2-1}{12(s-1)} \frac{s-1}{s} \right) O(1) \\
&& + s^{-6} \left( \frac{s^2-1}{12} \frac{1}{s} - \frac{s^2-1}{12(s-1)} (-(s-1))^{-1} \frac{s-1}{s} \right) O(1) \\
&=& O(s^{-5}). 
\end{eqnarray*}

When $\tilde k \neq l$, because $X$ has $s \times s \times s$ stratification, 
\[ \sum_{i} \frac{1}{s^3} \left( \bar\pi_k(x_{i,\tilde k})-\frac{s-1}{2}\right ) f^{\prime}_{U,k}\left(\frac{\pi_k(x_{i,k})+1/2}{s},\frac{\pi_l(x_{i,l})+1/2}{s}\right) = 0. \]

Similarly, 
\[  \text{var} \left[ \sum_{i} \frac{1}{s^3} \left( \bar\pi_l(x_{i,\tilde l})-\frac{s-1}{2}\right ) f^{\prime}_{U,l}\left(\frac{\pi_k(x_{i,k})+1/2}{s},\frac{\pi_l(x_{i,l})+1/2}{s}\right) /n \right] = O(s^{-5}) \]
when $\tilde l = k$ and 
\[ \sum_{i} \frac{1}{s^3} \left( \bar\pi_l(x_{i,\tilde l})-\frac{s-1}{2}\right ) f^{\prime}_{U,l}\left(\frac{\pi_k(x_{i,k})+1/2}{s},\frac{\pi_l(x_{i,l})+1/2}{s}\right)  = 0 \]
otherwise. 

Meanwhile, because $X$ has $s \times s \times s$ stratification, 
\begin{eqnarray*}
&& E \sum_{i,j} \left\{ \left(\tilde\pi_k(x_{i,s^2+1})-\frac{s-1}{2}\right) \left(\tilde\pi_l(x_{i,s^2+1})-\frac{s-1}{2}\right) \right. \\
&& \left. \left(\tilde\pi_k(x_{j,s^2+1})-\frac{s-1}{2}\right) \left(\tilde\pi_l(x_{j,s^2+1})-\frac{s-1}{2}\right) \mid X_{\{k,l\}} \right\} /n^2 \\
&=& E \sum_{x_{i,s^2+1} = x_{j,s^2+1}} \left\{ \left(\tilde\pi_k(x_{i,s^2+1})-\frac{s-1}{2}\right)\left(\tilde\pi_l(x_{i,s^2+1})-\frac{s-1}{2}\right) \right. \\
&& \left. \left(\tilde\pi_k(x_{j,s^2+1})-\frac{s-1}{2}\right) \left(\tilde\pi_l(x_{j,s^2+1})-\frac{s-1}{2}\right) \right\} /n^2 \\
&& + E \sum_{x_{i,s^2+1} \neq x_{j,s^2+1}} \left\{ \left(\tilde\pi_k(x_{i,s^2+1})-\frac{s-1}{2}\right)\left(\tilde\pi_l(x_{i,s^2+1})-\frac{s-1}{2}\right) \right. \\ 
&& \left. \left(\tilde\pi_k(x_{j,s^2+1})-\frac{s-1}{2}\right) \left(\tilde\pi_l(x_{j,s^2+1})-\frac{s-1}{2}\right) \right\} /n^2 \\
&=& \left\{ \frac{1}{s} + \frac{s-1}{s(s-1)^2} \right\} \left\{  E \left(\tilde\pi_k(x_{i,s^2+1})-\frac{s-1}{2}\right)^2 \right\}^2 \\
&=& \frac{(s^2-1)^2}{144(s-1)}, 
\end{eqnarray*}
\begin{eqnarray*} 
&& \text{var} \left\{ \sum_i \frac{1}{s^4}\left(\tilde\pi_k(x_{i,s^2+1})-\frac{s-1}{2}\right) \left(\tilde\pi_l(x_{i,s^2+1})-\frac{s-1}{2}\right) \right. \\
&& \left. f^{\prime\prime}_{U,k,l}\left(\frac{\pi_k(x_{i,k})+1/2}{s},\frac{\pi_l(x_{i,l})+1/2}{s}\right) /n \right\} \\
&=& s^{-8} \frac{(s^2-1)^2}{144(s-1)} \{ \delta^2_U 144 + O(s^{-2}) \} \\
&=& s^{-5} \delta^2_U + O(s^{-6}).
\end{eqnarray*}

By the Cauchy--Schwarz theorem,  
\[ \text{var} \left\{ \sum_{i} f_U(\tilde D_i) /n \right\} = O(s^{-5}) \]
when $\tilde k = l$ or $\tilde l = k$, and 
\[ \text{var} \left\{ \sum_{i} f_U(\tilde D_i) /n \right\} = s^{-5} \delta^2_U + O(s^{-11/2}) \]
when $\tilde k \neq l$ and $\tilde l \neq k$. 
Because the proportion of pairs of columns $(k,l)$ satisfying either $\tilde k = l$ or $\tilde l = k$ is $O(s^{-2})$, 
we have \[ \bar\rho_2 = O(s^{-2}) O(s^{-5}) + ( 1+O(s^{-2}) ) ( s^{-5} \bar\delta^2_2 + O(s^{-11/2}) ) = s^{-5} \bar\delta^2_2 + O(s^{-11/2}) .\]

When $|U|=3$, assume $U = \{k,l,m\}$. 
Because 
\begin{eqnarray*}
 \tilde D_{i,y}
&=& \frac{\pi_y(x_{i,y})+1/2}{s}
+\frac{\tilde\pi_y(x_{i,s^2+1})-(s-1)/2}{s^2}
+\frac{\bar\pi_y(x_{i,\tilde y})-(s-1)/2}{s^3} \\
&& +\frac{\psi_{i,y}-(s-1)/2}{s^4}
+\frac{\epsilon_{i,y}-1/2}{s^4}, 
\end{eqnarray*}
\begin{eqnarray*}
&& f_U(\tilde D_i) \\
&=& f_U\left(\frac{\pi_k(x_{i,k})+1/2}{s},\frac{\pi_l(x_{i,l})+1/2}{s},\frac{\pi_m(x_{i,m})+1/2}{s}\right) \nonumber\\
&& + \sum_{y \in U} \frac{1}{s^2} \left(\tilde\pi_y(x_{i,s^2+1})-\frac{s-1}{2}\right)f^{\prime}_{U,y}\left(\frac{\pi_k(x_{i,k})+1/2}{s},\frac{\pi_l(x_{i,l})+1/2}{s},\frac{\pi_m(x_{i,m})+1/2}{s}\right) \\
&& + \sum_{y \in U} \frac{1}{s^3} \left(\bar\pi_y(x_{i,\tilde y})-\frac{s-1}{2}\right) f^{\prime}_{U,y}\left(\frac{\pi_k(x_{i,k})+1/2}{s},\frac{\pi_l(x_{i,l})+1/2}{s},\frac{\pi_m(x_{i,m})+1/2}{s}\right) \\
&& + \sum_{y \in U} \frac{1}{s^4} \left(\psi_{i,y}-\frac{s-1}{2}\right) f^{\prime}_{U,y}\left(\frac{\pi_k(x_{i,k})+1/2}{s},\frac{\pi_l(x_{i,l})+1/2}{s},\frac{\pi_m(x_{i,m})+1/2}{s}\right) \\
&& + \sum_{y,z \in U} \frac{1}{2s^4} \left(\tilde\pi_y(x_{i,s^2+1})-\frac{s-1}{2}\right) \left(\tilde\pi_z(x_{i,s^2+1})-\frac{s-1}{2}\right) \\ && f^{\prime\prime}_{U,y,z}\left(\frac{\pi_k(x_{i,k})+1/2}{s},\frac{\pi_l(x_{i,l})+1/2}{s},\frac{\pi_m(x_{i,m})+1/2}{s}\right) \\
&& + \sum_{y,z \in U} \frac{1}{s^5} \left(\tilde\pi_y(x_{i,s^2+1})-\frac{s-1}{2}\right) \left(\bar\pi_z(x_{i,\tilde z})-\frac{s-1}{2}\right) \\ && f^{\prime\prime}_{U,y,z}\left(\frac{\pi_k(x_{i,k})+1/2}{s},\frac{\pi_l(x_{i,l})+1/2}{s},\frac{\pi_m(x_{i,m})+1/2}{s}\right) \\
&& + \sum_{y,z,w \in U} \frac{1}{6s^6} \left(\tilde\pi_y(x_{i,s^2+1})-\frac{s-1}{2}\right) \left(\tilde\pi_z(x_{i,s^2+1})-\frac{s-1}{2}\right) \left(\tilde\pi_w(x_{i,s^2+1})-\frac{s-1}{2}\right) \\ && f^{\prime\prime\prime}_{U,y,z,w}\left(\frac{\pi_k(x_{i,k})+1/2}{s},\frac{\pi_l(x_{i,l})+1/2}{s},\frac{\pi_m(x_{i,m})+1/2}{s}\right) \\
&& + O(s^{-4}). 
\end{eqnarray*}

Because $X$ has $s \times s \times s$ stratification, 
\[ \sum_i f_U \left(\frac{\pi_k(x_{i,k})+1/2}{s},\frac{\pi_l(x_{i,l})+1/2}{s},\frac{\pi_m(x_{i,m})+1/2}{s} \right) \] is deterministic.

Decompose $f^{\prime}_{U,k}$ by
\begin{eqnarray*}
&&  f^{\prime}_{U,k}\left(\frac{\pi_k(x_{i,k})+1/2}{s},\frac{\pi_l(x_{i,l})+1/2}{s},\frac{\pi_m(x_{i,m})+1/2}{s}\right) \\
&=& g_0 + g_{k}(x_{i,k}) + g_{l}(x_{i,l}) + g_{m}(x_{i,m}) + g_{k,l}(x_{i,k},x_{i,l}) \\ 
&& + g_{k,m}(x_{i,k},x_{i,m}) + g_{l,m}(x_{i,l},x_{i,m}) + g_{k,l,m}(x_{i,k},x_{i,l},x_{i,m}), 
\end{eqnarray*}
where  
\begin{eqnarray*}
g_{0} &=& \sum_{a,b,c=0}^{s-1} f^{\prime}_{U,k}\left(\frac{a+1/2}{s},\frac{b+1/2}{s},\frac{c+1/2}{s}\right) /s^3 , \\
 g_{k}(x_k) &=& \sum_{b,c=0}^{s-1}  f^{\prime}_{U,k}\left(\frac{\pi_k(x_{k})+1/2}{s},\frac{b+1/2}{s},\frac{c+1/2}{s}\right) /s^2 - g_{0}, \\
 g_{l}(x_l) &=& \sum_{a,c=0}^{s-1}  f^{\prime}_{U,k}\left(\frac{a+1/2}{s},\frac{\pi_l(x_{l})+1/2}{s},\frac{c+1/2}{s}\right) /s^2 - g_{0}, \\
 g_{m}(x_m) &=& \sum_{a,b=0}^{s-1}  f^{\prime}_{U,k}\left(\frac{a+1/2}{s},\frac{b+1/2}{s},\frac{\pi_m(x_{m})+1/2}{s}\right) /s^2 - g_{0}, \\
 g_{k,l}(x_k,x_l) &=& \sum_{c=0}^{s-1}  f^{\prime}_{U,k}\left(\frac{\pi_k(x_{k})+1/2}{s},\frac{\pi_l(x_{l})+1/2}{s},\frac{c+1/2}{s}\right) /s - g_{k}(x_k) - g_l(x_l) - g_{0}, \\
 g_{k,m}(x_k,x_m) &=& \sum_{b=0}^{s-1}  f^{\prime}_{U,k}\left(\frac{\pi_k(x_{k})+1/2}{s},\frac{b+1/2}{s},\frac{\pi_m(x_{m})+1/2}{s}\right) /s - g_{k}(x_k) - g_m(x_m) - g_{0}, \\
 g_{l,m}(x_l,x_m) &=& \sum_{a=0}^{s-1}  f^{\prime}_{U,k}\left(\frac{a+1/2}{s},\frac{\pi_l(x_{l})+1/2}{s},\frac{\pi_m(x_{m})+1/2}{s}\right) /s - g_{l}(x_l) - g_m(x_m) - g_{0}, \\
 g_{k,l,m}(x_k,x_l,x_m) &=& f^{\prime}_{U,k}\left(\frac{\pi_k(x_{k})+1/2}{s},\frac{\pi_l(x_{l})+1/2}{s},\frac{\pi_m(x_{m})+1/2}{s}\right) 
 -g_{k,l}(x_k,x_l) \\ 
&& -g_{k,m}(x_k,x_m) -g_{l,m}(x_l,x_m) - g_{k}(x_k) - g_{l}(x_l) - g_m(x_m) - g_{0}. 
\end{eqnarray*}
Because $X$ has $s \times s \times s$ stratification, 
\[ E \sum_{i,j} \left\{ \left(\tilde\pi_k(x_{i,s^2+1})-\frac{s-1}{2}\right) \left(\tilde\pi_k(x_{j,s^2+1})-\frac{s-1}{2}\right)  G \right\} /n^2 = 0 \]
for $G=g_0^2$, $G=g_k(x_{i,k}) g_k(x_{j,k})$, $G=g_l(x_{i,l}) g_l(x_{j,l})$, $G=g_m(x_{i,m}) g_m(x_{j,m})$, $G=g_{k,l}(x_{i,k},x_{i,l}) g_{k,l}(x_{j,k},x_{j,l})$, $G=g_{k,m}(x_{i,k},x_{i,m}) g_{k,m}(x_{j,m})$, and $G=g_{l,m}(x_{i,l},x_{i,m}) g_{l,m}(x_{j,l},x_{j,m})$. 
Moreover, because $X$ has $s \times s \times s$ stratification, 
\begin{eqnarray*}
&& E \sum_{i,j} \left\{ \left(\tilde\pi_k(x_{i,s^2+1})-\frac{s-1}{2}\right) \left(\tilde\pi_k(x_{j,s^2+1})-\frac{s-1}{2}\right) \right. \\
&& \left. g_{k,l,m}(x_{i,k},x_{i,l},x_{i,m}) g_{k,l,m}(x_{j,k},x_{j,l},x_{j,m}) \right\} /n^2 \\
&=& \sum_{t=0}^4 \frac{4!}{t!(4-t)!} \left\{ (s-1)^t + (-1)^t \eta_{U \cup \{s^2+1\}} \right\} (-(s-1))^{-t} \\ 
&& E \left\{ \left(\tilde\pi_k(x_{i,s^2+1})-\frac{s-1}{2}\right)^2 g_{k,l,m}(x_{i,k},x_{i,l},x_{i,m})^2 \right\}/n \\
&=& \eta_{U \cup \{s^2+1\}} (1+O(s^{-1})) \frac{s^2-1}{12} E g_{k,l,m}(x_{i,k},x_{i,l},x_{i,m})^2 /n \\
&=& ( s^{-2} + O( s^{-3} ) ) \eta_{U \cup \{s^2+1\}} \kappa^2_{U,k}.  
\end{eqnarray*}
Therefore, for any $y\in U$,  
\begin{eqnarray*} 
&& \text{var} \left\{ \sum_i \frac{1}{s^2}\left(\tilde\pi_y(x_{i,s^2+1})-\frac{s-1}{2}\right) \right. \\
&& \left. f^{\prime}_{U,y}\left(\frac{\pi_k(x_{i,k})+1/2}{s},\frac{\pi_l(x_{i,l})+1/2}{s},\frac{\pi_m(x_{i,m})+1/2}{s}\right) /n \right\} \\
&=& ( s^{-6} + O( s^{-7} ) ) \eta_{U \cup \{s^2+1\}} \kappa^2_{U,y} .
\end{eqnarray*}
On the other hand, because for any $y,z \in U$, $y \neq z$, 
\[ E \sum_{i,j} \left\{ \left(\tilde\pi_y(x_{i,s^2+1})-\frac{s-1}{2}\right) \left(\tilde\pi_z(x_{j,s^2+1})-\frac{s-1}{2}\right) | X  \right\} = 0, \]
\begin{eqnarray*} 
&& \text{var} \sum_{y \in U} \left\{ \sum_i \frac{1}{s^2}\left(\tilde\pi_y(x_{i,s^2+1})-\frac{s-1}{2}\right) \right. \\
&& \left. f^{\prime}_{U,y}\left(\frac{\pi_k(x_{i,k})+1/2}{s},\frac{\pi_l(x_{i,l})+1/2}{s},\frac{\pi_m(x_{i,m})+1/2}{s}\right) /n \right\} \\
&=& ( s^{-6} + O( s^{-7} ) ) \eta_{U \cup \{s^2+1\}} \kappa^2_{U} .
\end{eqnarray*}

When $\tilde y \in U$, 
\begin{eqnarray*}
&& E \left\{ \left(\bar\pi_y(x_{i,\tilde y})-\frac{s-1}{2}\right)\left(\bar\pi_y(x_{j,\tilde y})-\frac{s-1}{2}\right) | x_{i,\tilde y} = x_{j,\tilde y}, X \right\} \\
&=& E \left\{ \left(\bar\pi_y(x_{i,\tilde y})-\frac{s-1}{2}\right)^2 \right\}  \\
&=& \frac{s^2-1}{12},
\end{eqnarray*}
\begin{eqnarray*}
&& E \left\{ \left(\bar\pi_y(x_{i,\tilde y})-\frac{s-1}{2}\right)\left(\bar\pi_y(x_{j,\tilde y})-\frac{s-1}{2}\right) | x_{i,\tilde y} \neq x_{j,\tilde y}, X \right\} \\
&=& - E \left\{ \left(\bar\pi_y(x_{i,\tilde y})-\frac{s-1}{2}\right)^2 \right\} /(s-1) \\
&=& - \frac{s^2-1}{12(s-1)}.
\end{eqnarray*}
Therefore, when $\tilde y \in U$, 
\begin{eqnarray*}
&& \text{var} \left[ \sum_{i} \frac{1}{s^3} \left( \bar\pi_y(x_{i,\tilde y})-\frac{s-1}{2}\right ) f^{\prime}_{U,y}\left(\frac{\pi_k(x_{i,k})+1/2}{s},\frac{\pi_l(x_{i,l})+1/2}{s}, \frac{\pi_m(x_{i,m})+1/2}{s}\right) /n \right] \\
&=& s^{-6} \left( \frac{s^2-1}{12} \frac{1}{s} - \frac{s^2-1}{12(s-1)} \frac{s-1}{s} \right) O(1) \\
&& + s^{-6} \left( \frac{s^2-1}{12} \frac{1}{s} - \frac{s^2-1}{12(s-1)} (-(s-1))^{-1} \frac{s-1}{s} \right) O(1) \\
&=& O(s^{-5}). 
\end{eqnarray*}

When $\tilde y \notin U$, because $X$ has $s \times s \times s$ stratification, 
for each $i$, there are $\sum_i \eta_{i,U \cup \{\tilde y\}}/n +1$ rows such that $x_{j,k} = x_{i,k}$, $x_{j,l} = x_{i,l}$, $x_{j,m} = x_{i,m}$, and $x_{j,\tilde y} = x_{i,\tilde y}$; 
there are $s - (\sum_i \eta_{i,U \cup \{\tilde y\}}/n+1)$ rows such that exactly three specified conditions of the four conditions that $x_{j,k} = x_{i,k}$, $x_{j,l} = x_{i,l}$, $x_{j,m} = x_{i,m}$, and $x_{j,\tilde y} = x_{i,\tilde y}$ hold; 
there are $s^2 -2s + (\sum_i \eta_{i,U \cup \{\tilde y\}}/n+1)$ rows such that exactly two specified conditions of the four conditions that $x_{j,k} = x_{i,k}$, $x_{j,l} = x_{i,l}$, $x_{j,m} = x_{i,m}$, and $x_{j,\tilde y} = x_{i,\tilde y}$ hold; 
there are $s^3 -3s^2 +3s - (\sum_i \eta_{i,U \cup \{\tilde y\}}/n+1)$ rows such that exactly one specified condition of the four conditions that $x_{j,k} = x_{i,k}$, $x_{j,l} = x_{i,l}$, $x_{j,m} = x_{i,m}$, and $x_{j,\tilde y} = x_{i,\tilde y}$ holds; 
and there are $s^4 -4s^3 +6s^2 -4s + (\sum_i \eta_{i,U \cup \{\tilde y\}}/n+1)$ rows such that none of the four conditions that $x_{j,k} = x_{i,k}$, $x_{j,l} = x_{i,l}$, $x_{j,m} = x_{i,m}$, and $x_{j,\tilde y} = x_{i,\tilde y}$ holds. 
Consequently, 
\begin{eqnarray*}
&& \text{var} \left[ \sum_{i} \frac{1}{s^3} \left( \bar\pi_y(x_{i,\tilde y})-\frac{s-1}{2}\right ) f^{\prime}_{U,y}\left(\frac{\pi_k(x_{i,k})+1/2}{s},\frac{\pi_l(x_{i,l})+1/2}{s}, \frac{\pi_m(x_{i,m})+1/2}{s}\right) /n \right] \\
&\leq & \left\{ \sum_{t=0}^4 (s-1)^t \frac{4!}{t!(4-t)!} (-(s-1)^{-1})^t + \left( \sum_i \eta_{i,U \cup \{\tilde y\}}/n \right) \sum_{t=0}^4 (-1)^t \frac{4!}{t!(4-t)!} (-(s-1)^{-1})^t \right\}/n \\
&& E \left[ s^{-6} \left( \bar\pi_y(x_{i,\tilde y})-\frac{s-1}{2}\right )^2 f^{\prime}_{U,y}\left(\frac{\pi_k(x_{i,k})+1/2}{s},\frac{\pi_l(x_{i,l})+1/2}{s}, \frac{\pi_m(x_{i,m})+1/2}{s}\right)^2 \right] \\
&=&  \left( \sum_i \eta_{i,U \cup \{\tilde y\}}/n \right) O(s^{-8})  \\
&=& O(s^{-7}). 
\end{eqnarray*}

Because 
\begin{eqnarray*}
&& E \sum_{i,j} \left\{ \left(\psi_{i,k}-\frac{s-1}{2}\right)\left(\psi_{j,k}-\frac{s-1}{2}\right) | X \right\} \\
&=& E \sum_{i}\sum_{j=i} \left\{ \left(\psi_{i,k}-\frac{s-1}{2}\right)\left(\psi_{j,k}-\frac{s-1}{2}\right) | X \right\} \\
&& + E \sum_{i\neq j, x_{i,k}=x_{j,k}} \left\{ \left(\psi_{i,k}-\frac{s-1}{2}\right)\left(\psi_{j,k}-\frac{s-1}{2}\right) | X \right\} \\
&& + E \sum_{i\neq j, x_{i,k} \neq x_{j,k}} \left\{ \left(\psi_{i,k}-\frac{s-1}{2}\right)\left(\psi_{j,k}-\frac{s-1}{2}\right) | X \right\} \\
&=& n E \left\{ \left(\psi_{i,k}-\frac{s-1}{2}\right)^2 \right\} \\
&& + E \sum_{i\neq j, x_{i,k}=x_{j,k}, x_{i,s^2+1}=x_{j,s^2+1}, x_{i,\tilde k} = x_{j,\tilde k}} \left\{ \left(\psi_{i,k}-\frac{s-1}{2}\right)\left(\psi_{j,k}-\frac{s-1}{2}\right) | X \right\} \\
&=& E \left\{ \left(\psi_{i,k}-\frac{s-1}{2}\right)^2 \right\} \{ n + n(s-1) (-(s-1))^{-1} \} \\
&=& O(ns^2),
\end{eqnarray*}
we have that 
\[ \text{var} \left[ \sum_{i} \frac{1}{s^4} \sum_{y\in U} \left( \psi_{i,y}-\frac{s-1}{2}\right ) f^{\prime}_{U,y}\left(\frac{\pi_k(x_{i,k})+1/2}{s},\frac{\pi_l(x_{i,l})+1/2}{s}, \frac{\pi_m(x_{i,m})+1/2}{s} \right) /n \right] = O(s^{-10}). \]

Decompose $f^{\prime\prime}_{U,k,k}$ by
\begin{eqnarray*}
&& f^{\prime\prime}_{U,k,k}\left(\frac{\pi_k(x_{i,k})+1/2}{s},\frac{\pi_l(x_{i,l})+1/2}{s},\frac{\pi_m(x_{i,m})+1/2}{s}\right) \\
&=& g_0 + g_{k}(x_{i,k}) + g_{l}(x_{i,l}) + g_{m}(x_{i,m}) + g_{k,l}(x_{i,k},x_{i,l}) \\
&& + g_{k,m}(x_{i,k},x_{i,m}) + g_{l,m}(x_{i,l},x_{i,m}) + g_{k,l,m}(x_{i,k},x_{i,l},x_{i,m}), 
\end{eqnarray*}
where  
\begin{eqnarray*}
g_{0} &=& \sum_{a,b,c=0}^{s-1} f^{\prime\prime}_{U,k,k}\left(\frac{a+1/2}{s},\frac{b+1/2}{s},\frac{c+1/2}{s}\right) /s^3 , \\
g_{k}(x_k) &=& \sum_{b,c=0}^{s-1}  f^{\prime\prime}_{U,k,k}\left(\frac{\pi_k(x_{k})+1/2}{s},\frac{b+1/2}{s},\frac{c+1/2}{s}\right) /s^2 - g_{0}, \\
g_{l}(x_l) &=& \sum_{a,c=0}^{s-1}  f^{\prime\prime}_{U,k,k}\left(\frac{a+1/2}{s},\frac{\pi_l(x_{l})+1/2}{s},\frac{c+1/2}{s}\right) /s^2 - g_{0}, \\
g_{m}(x_m) &=& \sum_{a,b=0}^{s-1}  f^{\prime\prime}_{U,k,k}\left(\frac{a+1/2}{s},\frac{b+1/2}{s},\frac{\pi_m(x_{m})+1/2}{s}\right) /s^2 - g_{0}, \\
g_{k,l}(x_k,x_l) &=& \sum_{c=0}^{s-1}  f^{\prime\prime}_{U,k,k}\left(\frac{\pi_k(x_{k})+1/2}{s},\frac{\pi_l(x_{l})+1/2}{s},\frac{c+1/2}{s}\right) /s - g_{k}(x_k) - g_l(x_l) - g_{0}, \\
g_{k,m}(x_k,x_m) &=& \sum_{b=0}^{s-1}  f^{\prime\prime}_{U,k,k}\left(\frac{\pi_k(x_{k})+1/2}{s},\frac{b+1/2}{s},\frac{\pi_m(x_{m})+1/2}{s}\right) /s - g_{k}(x_k) - g_m(x_m) - g_{0}, \\
g_{l,m}(x_l,x_m) &=& \sum_{a=0}^{s-1}  f^{\prime\prime}_{U,k,k}\left(\frac{a+1/2}{s},\frac{\pi_l(x_{l})+1/2}{s},\frac{\pi_m(x_{m})+1/2}{s}\right) /s - g_{l}(x_l) - g_m(x_m) - g_{0}, \\
g_{k,l,m}(x_k,x_l,x_m) &=& f^{\prime\prime}_{U,k,k}\left(\frac{\pi_k(x_{k})+1/2}{s},\frac{\pi_l(x_{l})+1/2}{s},\frac{\pi_m(x_{m})+1/2}{s}\right) 
 -g_{k,l}(x_k,x_l) \\ 
&& -g_{k,m}(x_k,x_m) -g_{l,m}(x_l,x_m) - g_{k}(x_k) - g_{l}(x_l) - g_m(x_m) - g_{0}. 
\end{eqnarray*}
Then $g_0 = \int_{[0,1]^3} f^{\prime\prime}_{U,k,k}(x,y,z) dxdydz + O(s^{-2}) = O(s^{-2})$. 
Similarly, $g_{l} = O(s^{-2})$, $g_{m} = O(s^{-2})$, $g_{k} = O(s^{-2})$, $g_{k,l} = O(s^{-2})$, $g_{k,m} = O(s^{-2})$. 
Therefore,  
\begin{eqnarray*}
&& E \sum_{i,j} \left\{ \left(\tilde\pi_k(x_{i,s^2+1})-\frac{s-1}{2}\right)^2 \left(\tilde\pi_k(x_{j,s^2+1})-\frac{s-1}{2}\right)^2 \right. \\
&& ( g_0 + g_k(x_{i,k}) + g_l(x_{i,l}) + g_m(x_{i,m}) + g_{k,l}(x_{i,k},x_{i,l}) + g_{k,m}(x_{i,k},x_{i,m}) ) \\
&& \left.  ( g_0 + g_k(x_{j,k}) + g_l(x_{j,l}) + g_m(x_{j,m}) + g_{k,l}(x_{j,k},x_{j,l}) + g_{k,m}(x_{j,k},x_{j,m}) )
  \right\} /n^2 \\
&=& O(1). 
\end{eqnarray*}
On the other hand, because $X$ has $s \times s \times s$ stratification, 
\[ E \sum_{i,j} \left\{ \left(\tilde\pi_k(x_{i,s^2+1})-\frac{s-1}{2}\right)^2 \left(\tilde\pi_k(x_{j,s^2+1})-\frac{s-1}{2}\right)^2  g_{l,m}(x_{i,l},x_{i,m}) g_{l,m}(x_{j,l},x_{j,m}) \right\} /n^2 = 0. \]
Moreover, because $X$ has $s \times s \times s$ stratification, 
\begin{eqnarray*}
&& E \sum_{i,j} \left\{ \left(\tilde\pi_k(x_{i,s^2+1})-\frac{s-1}{2}\right)^2 \left(\tilde\pi_k(x_{j,s^2+1})-\frac{s-1}{2}\right)^2 \right. \\
&& \left. g_{k,l,m}(x_{i,k},x_{i,l},x_{i,m}) g_{k,l,m}(x_{j,k},x_{j,l},x_{j,m}) \right\} /n^2 \\
&=& O(s^4) \left\{ O(s^{-3}) + \sum_{t=0}^3 O(s^{-t}) O(s^{-3+t}) \right\} \\
&=& O(s).  
\end{eqnarray*}
Therefore, for any $y\in U$,  
\begin{eqnarray*} 
&& \text{var} \left\{ \sum_i \frac{1}{s^4}\left(\tilde\pi_y(x_{i,s^2+1})-\frac{s-1}{2}\right)^2 \right. \\
&& \left. f^{\prime\prime}_{U,y,y}\left(\frac{\pi_k(x_{i,k})+1/2}{s},\frac{\pi_l(x_{i,l})+1/2}{s},\frac{\pi_m(x_{i,m})+1/2}{s}\right) /n \right\} \\
&=& s^{-8} O(1) + s^{-8} O(s) \\
&=& O(s^{-7}).
\end{eqnarray*}

Decompose $f^{\prime\prime}_{U,k,l}$ by
\begin{eqnarray*}
&& f^{\prime\prime}_{U,k,l}\left(\frac{\pi_k(x_{i,k})+1/2}{s},\frac{\pi_l(x_{i,l})+1/2}{s},\frac{\pi_m(x_{i,m})+1/2}{s}\right) \\
&=& g_0 + g_{k}(x_{i,k}) + g_{l}(x_{i,l}) + g_{m}(x_{i,m}) + g_{k,l}(x_{i,k},x_{i,l}) \\
&& + g_{k,m}(x_{i,k},x_{i,m}) + g_{l,m}(x_{i,l},x_{i,m}) + g_{k,l,m}(x_{i,k},x_{i,l},x_{i,m}), 
\end{eqnarray*}
where  
\begin{eqnarray*}
g_{0} &=& \sum_{a,b,c=0}^{s-1} f^{\prime\prime}_{U,k,l}\left(\frac{a+1/2}{s},\frac{b+1/2}{s},\frac{c+1/2}{s}\right) /s^3 , \\
 g_{k}(x_k) &=& \sum_{b,c=0}^{s-1}  f^{\prime\prime}_{U,k,l}\left(\frac{\pi_k(x_{k})+1/2}{s},\frac{b+1/2}{s},\frac{c+1/2}{s}\right) /s^2 - g_{0}, \\
 g_{l}(x_l) &=& \sum_{a,c=0}^{s-1}  f^{\prime\prime}_{U,k,l}\left(\frac{a+1/2}{s},\frac{\pi_l(x_{l})+1/2}{s},\frac{c+1/2}{s}\right) /s^2 - g_{0}, \\
 g_{m}(x_m) &=& \sum_{a,b=0}^{s-1}  f^{\prime\prime}_{U,k,l}\left(\frac{a+1/2}{s},\frac{b+1/2}{s},\frac{\pi_m(x_{m})+1/2}{s}\right) /s^2 - g_{0}, \\
 g_{k,l}(x_k,x_l) &=& \sum_{c=0}^{s-1}  f^{\prime\prime}_{U,k,l}\left(\frac{\pi_k(x_{k})+1/2}{s},\frac{\pi_l(x_{l})+1/2}{s},\frac{c+1/2}{s}\right) /s - g_{k}(x_k) - g_l(x_l) - g_{0}, \\
 g_{k,m}(x_k,x_m) &=& \sum_{b=0}^{s-1}  f^{\prime\prime}_{U,k,l}\left(\frac{\pi_k(x_{k})+1/2}{s},\frac{b+1/2}{s},\frac{\pi_m(x_{m})+1/2}{s}\right) /s - g_{k}(x_k) - g_m(x_m) - g_{0}, \\
 g_{l,m}(x_l,x_m) &=& \sum_{a=0}^{s-1}  f^{\prime\prime}_{U,k,l}\left(\frac{a+1/2}{s},\frac{\pi_l(x_{l})+1/2}{s},\frac{\pi_m(x_{m})+1/2}{s}\right) /s - g_{l}(x_l) - g_m(x_m) - g_{0}, \\
 g_{k,l,m}(x_k,x_l,x_m) &=& f^{\prime\prime}_{U,k,l}\left(\frac{\pi_k(x_{k})+1/2}{s},\frac{\pi_l(x_{l})+1/2}{s},\frac{\pi_m(x_{m})+1/2}{s}\right) 
 -g_{k,l}(x_k,x_l) \\ 
&&  -g_{k,m}(x_k,x_m) -g_{l,m}(x_l,x_m) - g_{k}(x_k) - g_{l}(x_l) - g_m(x_m) - g_{0}. 
\end{eqnarray*}
Then $g_0 = \int_{[0,1]^3} f^{\prime\prime}_{U,k,l}(x,y,z) dxdydz + O(s^{-2}) = O(s^{-2})$. 
Similarly, $g_{k} = O(s^{-2})$, $g_{l} = O(s^{-2})$, and $g_{k,l} = O(s^{-2})$. 
Therefore,  
\begin{eqnarray*}
&& E \sum_{i,j} \left\{ \left(\tilde\pi_k(x_{i,s^2+1})-\frac{s-1}{2}\right) \left(\tilde\pi_l(x_{i,s^2+1})-\frac{s-1}{2}\right) \right. \\
&& \left(\tilde\pi_k(x_{j,s^2+1})-\frac{s-1}{2}\right) \left(\tilde\pi_l(x_{j,s^2+1})-\frac{s-1}{2}\right) \\ 
&& \left. ( g_0 + g_k(x_{i,k}) + g_l(x_{i,l}) + g_{k,l}(x_{i,k},x_{i,l}) ) ( g_0 + g_k(x_{j,k}) + g_l(x_{j,l}) + g_{k,l}(x_{j,k},x_{j,l}) ) \right\} /n^2 \\
&=& O(1).  
\end{eqnarray*}
On the other hand, because $X$ has $s \times s \times s$ stratification, 
\[ E \sum_{i,j} \left\{ \left(\tilde\pi_k(x_{i,s^2+1})-\frac{s-1}{2}\right) \left(\tilde\pi_l(x_{i,s^2+1})-\frac{s-1}{2}\right) \right. \]
\[ \left.  \left(\tilde\pi_k(x_{j,s^2+1})-\frac{s-1}{2}\right) \left(\tilde\pi_l(x_{j,s^2+1})-\frac{s-1}{2}\right)  G \right\} /n^2 = 0 \]
for $G=g_m(x_{i,m}) g_m(x_{j,m})$, $G=g_{k,m}(x_{i,k},x_{i,m}) g_{k,m}(x_{j,k},x_{j,m})$, and $G=g_{l,m}(x_{i,l},x_{i,m})  g_{l,m}(x_{j,l},x_{j,m})$. 
Moreover, because $X$ has $s \times s \times s$ stratification, 
\begin{eqnarray*}
&& E \sum_{i,j} \left\{ \left(\tilde\pi_k(x_{i,s^2+1})-\frac{s-1}{2}\right) \left(\tilde\pi_l(x_{i,s^2+1})-\frac{s-1}{2}\right) \left(\tilde\pi_k(x_{j,s^2+1})-\frac{s-1}{2}\right) \right. \\
&& \left. \left(\tilde\pi_l(x_{j,s^2+1})-\frac{s-1}{2}\right) g_{k,l,m}(x_{i,k},x_{i,l},x_{i,m}) g_{k,l,m}(x_{j,k},x_{j,l},x_{j,m}) \right\} /n^2 \\
&=&  E \left\{ \left(\tilde\pi_k(x_{i,s^2+1})-\frac{s-1}{2}\right)^2  \left(\tilde\pi_l(x_{i,s^2+1})-\frac{s-1}{2}\right)^2 g_{k,l,m}(x_{i,k},x_{i,l},x_{i,m})^2 \right\} \\
&& \left\{ O(s^{-3}) + \sum_{t=0}^3 O(s^{-t}) (-(s-1))^{-4+t} \right\} \\
&=& O(s).  
\end{eqnarray*}
Therefore, for any $y,z \in U$, $y\neq z$, 
\begin{eqnarray*} 
&& \text{var} \left\{ \sum_i \frac{1}{s^4}\left(\tilde\pi_y(x_{i,s^2+1})-\frac{s-1}{2}\right) \left(\tilde\pi_z(x_{i,s^2+1})-\frac{s-1}{2}\right) \right. \\
&& \left. f^{\prime\prime}_{U,y,z}\left(\frac{\pi_k(x_{i,k})+1/2}{s},\frac{\pi_l(x_{i,l})+1/2}{s},\frac{\pi_m(x_{i,m})+1/2}{s}\right) /n \right\} \\
&=& s^{-8} O(1) + s^{-8} O(s) \\
&=& O(s^{-7}).
\end{eqnarray*}

Using similar arguments, for any $y,z \in U$, 
\begin{eqnarray*} 
&& \text{var} \left\{ \sum_i \frac{1}{s^5}\left(\tilde\pi_y(x_{i,s^2+1})-\frac{s-1}{2}\right) \left(\bar\pi_z(x_{i,\tilde z})-\frac{s-1}{2}\right) \right. \\
&& \left. f^{\prime\prime}_{U,y,z}\left(\frac{\pi_k(x_{i,k})+1/2}{s},\frac{\pi_l(x_{i,l})+1/2}{s},\frac{\pi_m(x_{i,m})+1/2}{s}\right) /n \right\} \\
&=& O(s^{-7});
\end{eqnarray*}
for any $y,z,w \in U$, 
\begin{eqnarray*} 
&& \text{var} \left\{ \sum_i \frac{1}{6s^6} \left(\tilde\pi_y(x_{i,s^2+1})-\frac{s-1}{2}\right) \left(\tilde\pi_z(x_{i,s^2+1})-\frac{s-1}{2}\right) \left(\tilde\pi_w(x_{i,s^2+1})-\frac{s-1}{2}\right) \right. \\ 
&& \left. f^{\prime\prime\prime}_{U,y,z,w}\left(\frac{\pi_k(x_{i,k})+1/2}{s},\frac{\pi_l(x_{i,l})+1/2}{s},\frac{\pi_m(x_{i,m})+1/2}{s}\right) /n \right\}\\
&=& O(s^{-7}).
\end{eqnarray*}

By the Cauchy--Schwarz theorem,  
\[ \text{var} \left\{ \sum_{i} f_U(\tilde D_i) /n \right\} = O(s^{-5}) \]
when $\tilde k \in U$, or $\tilde l \in U$, or $\tilde m \in U$; and 
\[ \text{var} \left\{ \sum_{i} f_U(\tilde D_i) /n \right\} = s^{-6} \eta_{U \cup \{s^2+1\}} \kappa^2_U + O\left(\eta_{U \cup \{s^2+1\}} s^{-7} + \eta_{U \cup \{s^2+1\}}^{1/2} s^{-13/2} +s^{-7}\right) \]
when $\tilde k \notin U$, $\tilde l \notin U$, and $\tilde m \notin U$. 
Because the proportion of triples of columns $(k,l,m)$ satisfying either $\tilde k \in U$, or $\tilde l \in U$, or $\tilde m \in U$ is $O(s^{-2})$ and 
$\bar\eta_4 = 1+O(s^{-1})$, the average of $\eta_{U \cup \{s^2+1\}}$ for $U=\{k,l,m\}$ satisfying $\tilde k \notin U$, $\tilde l \notin U$, and $\tilde m \notin U$ is also $1+O(s^{-1})$. 
Also because the columns have been randomly shuffled, we have 
\[ \bar\rho_3 = O(s^{-2}) O(s^{-5}) + ( 1+O(s^{-2}) ) ( s^{-6} \bar\eta_4 \bar\kappa^2_3 + O(s^{-13/2}) ) = s^{-6} \bar\kappa^2_3 + O(s^{-13/2}) . \]

When $|U|=p \geq 4$, 
for $k \in U$, let 
\[ P_k(f_U(x)) = s \int_{\lfloor s x_k \rfloor/s}^{(\lfloor s x_k \rfloor+1)/s} f_U(x) dx_k \]
be an averaging operation on $f_U(x)$ that makes it constant within each $s$-level cell in dimension $k$,
and 
\[ g_{U,V}(x) = \sum_{W\subseteq V} (-1)^{|V|-|W|} \prod_{k \in U \setminus W} P_k ( f_U(x) ). \]
Then 
\( f_U(\cdot) = \sum_{V \subseteq U} g_{U,V}(\cdot), \)
\( \int_{[0,1]} g_{U,V}(x) dx_k = 0 \) 
if $k \in V$. 
Because $\tilde D_{j,k} - \lfloor \tilde D_{j,k} s \rfloor / s$ is uniformly distributed in $[0,1/s)$ given any $\lfloor \tilde D s \rfloor$ and $\tilde D_{U \setminus \{k\}}$ for all $k \in U$, 
\( E g_{U,V}(\tilde D_{i}) g_{U,\tilde V}(\tilde D_{j}) = 0 \) 
for any design points $\tilde D_i$ and $\tilde D_j$ if $V \neq \tilde V$. 
Therefore, 
\[ E \sum_{i,j} f_U(\tilde D_i) f_U(\tilde D_j)  
= \sum_{V \subseteq U} E \sum_{i,j} g_{U,V}(\tilde D_i) g_{U,V}(\tilde D_j) .\]

When $V \subseteq U$ and $|V|\leq 4$, 
\[ g_{U,V}(x) 
= s^{|V|} \left( \prod_{k \in U \setminus V} P_k  \right) 
\int_{\lfloor x_V s \rfloor/s}^{(\lfloor x_V s \rfloor+1)/s} \int_{u_V}^{x_V} 
f^{\prime \cdots \prime}_{U,V} (z_V,x_{U \setminus V}) \prod_{k \in V} dz_k \prod_{k \in V} du_k. 
\]
Because the fourth derivatives of $f(\cdot)$ are bounded, 
\( g_{U,V}(x) = O(s^{-|V|}) \). 
Similarly, \( g_{U,V}(x) = O(s^{-4}) \) when $|V|>4$. 
Consequently, 
\( g_{U,V}(\tilde D_i) g_{U,V}(\tilde D_j) = O(s^{-2|V|}) \)
for $|V|\leq 4$ and \( g_{U,V}(\tilde D_i) g_{U,V}(\tilde D_j) = O(s^{-8}) \) when $|V|>4$. 
Furthermore, when $|V|\leq 4$, for two design points $\tilde D_i$ and $\tilde D_j$, 
\[ | E\{ g_{U,V}(\tilde D_i) g_{U,V}(\tilde D_j) \mid X, \tilde X \} | 
= O(s^{-2|V|}) \prod_{k \in U \setminus V} \{ I(x_{i,k}=x_{j,k}) + I(x_{i,k} \neq x_{j,k})/(s-1) \}. \]

Therefore, 
\begin{eqnarray*}
&& E \sum_{i \neq j} g_{U,\emptyset}(\tilde D_i) g_{U,\emptyset}(\tilde D_j) \\
&=& \sum_{W \subseteq U, \, |W|\leq 4} n (s-1)^{4-|W|} E\{ g_{U,\emptyset}(\tilde D_i) g_{U,\emptyset}(\tilde D_j) \mid X_{i,W}=X_{j,W}, x_{i,k} \neq x_{j,k} \text{ for } k \in U \setminus W \} \\
&& +  \sum_{W \subseteq U, \, |W|> 4} O(n s^{4-|W|}) E\{ g_{U,\emptyset}(\tilde D_i) g_{U,\emptyset}(\tilde D_j) \mid X_{i,W}=X_{j,W}, x_{i,k} \neq x_{j,k} \text{ for } k \in U \setminus W \} \\
&& + O(n/s) .
\end{eqnarray*}
When $|U|=4$, 
\begin{eqnarray*}
&& \sum_{W \subseteq U, \, |W|\leq 4} n (s-1)^{4-|W|} E\{ g_{U,\emptyset}(\tilde D_i) g_{U,\emptyset}(\tilde D_j) \mid X_{i,W} = X_{j,W}, x_{i,k} \neq x_{j,k} \text{ for } k \in U \setminus W \} \\
&=& \sum_{z=0}^4 n (-1)^z \frac{4!}{z!(4-z)!} E\{ g_{U,\emptyset}(\tilde D_i) g_{U,\emptyset}(\tilde D_j) \mid X_{i,U}=X_{j,U} \} \\
&=& 0. 
\end{eqnarray*}
When $|U|>4$, 
\[ E\{ g_{U,\emptyset}(\tilde D_i) g_{U,\emptyset}(\tilde D_j) \mid X_{i,W} = X_{j,W}, x_{i,k} \neq x_{j,k} \text{ for } k \in U \setminus W\} = O(s^{-|U|+|W|}) .\]
In both cases, 
\[ E \left\{ \sum_{i \neq j} g_{U,\emptyset}(\tilde D_i) g_{U,\emptyset}(\tilde D_j) \right\}
= O(n/s) .\]

Furthermore, when $U = \{1,\ldots,|U|\}$, 
\begin{eqnarray*}
&& E \sum_{i \neq j} g_{U,\{1\}}(\tilde D_i) g_{U,\{1\}}(\tilde D_j)  \\
&=& n(s-1) E\{ g_{U,\{1\}}(\tilde D_i) g_{U,\{1\}}(\tilde D_j) \mid x_{i,2}=x_{j,2}, x_{i,3}=x_{j,3}, x_{i,4}=x_{j,4}, X, \tilde X \} \\
&& + n(s^2-s) E\{ g_{U,\{1\}}(\tilde D_i) g_{U,\{1\}}(\tilde D_j) \mid x_{i,2}=x_{j,2}, x_{i,3}=x_{j,3}, x_{i,4}\neq x_{j,4}, X, \tilde X \} \\
&& + n(s^2-s) E\{ g_{U,\{1\}}(\tilde D_i) g_{U,\{1\}}(\tilde D_j) \mid x_{i,2}=x_{j,2}, x_{i,3}\neq x_{j,3}, x_{i,4}=x_{j,4}, X, \tilde X \} \\
&& + n(s^2-s) E\{ g_{U,\{1\}}(\tilde D_i) g_{U,\{1\}}(\tilde D_j) \mid x_{i,2}\neq x_{j,2}, x_{i,3}=x_{j,3}, x_{i,4}=x_{j,4}, X, \tilde X \} \\
&& + n(s^3-2s^2+s) E\{ g_{U,\{1\}}(\tilde D_i) g_{U,\{1\}}(\tilde D_j) \mid x_{i,2}=x_{j,2}, x_{i,3}\neq x_{j,3}, x_{i,4}\neq x_{j,4}, X, \tilde X \} \\
&& + n(s^3-2s^2+s) E\{ g_{U,\{1\}}(\tilde D_i) g_{U,\{1\}}(\tilde D_j) \mid x_{i,2}\neq x_{j,2}, x_{i,3}=x_{j,3}, x_{i,4}\neq x_{j,4}, X, \tilde X \} \\
&& + n(s^3-2s^2+s) E\{ g_{U,\{1\}}(\tilde D_i) g_{U,\{1\}}(\tilde D_j) \mid x_{i,2}\neq x_{j,2}, x_{i,3}\neq x_{j,3}, x_{i,4}=x_{j,4}, X, \tilde X \} \\
&& + n(s^4-3s^3+3s^2-s) E\{ g_{U,\{1\}}(\tilde D_i) g_{U,\{1\}}(\tilde D_j) \mid x_{i,2}\neq x_{j,2}, x_{i,3}\neq x_{j,3}, x_{i,4}\neq x_{j,4}, X, \tilde X \} \\
&=& O(n/s). 
\end{eqnarray*}
Similarly, \( E \sum_{i \neq j} g_{U,V}(\tilde D_i) g_{U,V}(\tilde D_j) = O(n/s) \) for any $|U| \geq 4$ and $|V|=1$. 

Similarly, when $U = \{1,\ldots,|U|\}$, 
\begin{eqnarray*}
&& E \sum_{i \neq j} g_{U,\{1,2\}}(\tilde D_i) g_{U,\{1,2\}}(\tilde D_j)  \\
&=& n(s^2-1) E\{ g_{U,\{1,2\}}(\tilde D_i) g_{U,\{1,2\}}(\tilde D_j) \mid x_{i,3}=x_{j,3}, x_{i,4}=x_{j,4}, X, \tilde X \} \\
&& + n(s^3-s^2) E\{ g_{U,\{1,2\}}(\tilde D_i) g_{U,\{1,2\}}(\tilde D_j) \mid x_{i,3}=x_{j,3}, x_{i,4}\neq x_{j,4}, X, \tilde X \} \\
&& + n(s^3-s^2) E\{ g_{U,\{1,2\}}(\tilde D_i) g_{U,\{1,2\}}(\tilde D_j) \mid x_{i,3}\neq x_{j,3}, x_{i,4}=x_{j,4}, X, \tilde X \} \\
&& + n(s^4-2s^3+s^2) E\{ g_{U,\{1,2\}}(\tilde D_i) g_{U,\{1,2\}}(\tilde D_j) \mid x_{i,3}\neq x_{j,3}, x_{i,4}\neq x_{j,4}, X, \tilde X \} \\
&=& O(n/s^2). 
\end{eqnarray*}
Similarly, \( E \sum_{i \neq j} g_{U,V}(\tilde D_i) g_{U,V}(\tilde D_j) = O(n/s^2) \) for any $|U| \geq 4$ and $|V|=2$. 

Moreover, 
\( E \sum_{i \neq j} g_{U,V}(\tilde D_i) g_{U,V}(\tilde D_j) = O(n/s^2) \) for any $|U| \geq 4$ and $|V|\geq 3$. 

Consequently, 
\[ \text{var}\left\{\sum_i f_U(\tilde D_i)/n\right\} = \sigma^2_U/n + \sum_{V \subseteq U} E \sum_{i \neq j} g_{U,V}(\tilde D_i) g_{U,V}(\tilde D_j) /n^2
=  \sigma^2_U/n + O(n^{-5/4}), \] 
and thus 
\(\bar \rho_p = n^{-1} \bar\sigma^2_p + O(n^{-5/4}) \) for $p\geq 4$. 
\end{proof}

\end{document}